\documentclass[a4paper,fleqn]{cas-sc}

\usepackage[numbers]{natbib}

\usepackage{empheq}
\usepackage{bm}
\usepackage{booktabs}
\usepackage{multirow}
\usepackage{amsthm}
\newtheorem{remark}{Remark}

\numberwithin{equation}{section}
\numberwithin{figure}{section}
\numberwithin{table}{section}
\numberwithin{remark}{section}
\usepackage{float}

\usepackage{lastpage}

\usepackage[section]{placeins}

\def\tsc#1{\csdef{#1}{\textsc{\lowercase{#1}}\xspace}}
\tsc{WGM}
\tsc{QE}

\begin{document}

\let\WriteBookmarks\relax

\shorttitle{A Novel Nodal-Velocity Algorithm for Cell-Centered Lagrangian schemes in Simulating flows with strong Shock or detonation waves}

\shortauthors{Lin and Dang and Li and Cheng}


\title [mode = title]{A Novel Nodal-Velocity Computation Algorithm for Cell-Centered Lagrangian Schemes in Simulating Two-Dimensional Flows with Strong Shock or detonation waves}

\author[1]{Chujin Lin}
\ead{linchujin24@gscaep.ac.cn}

\author[1]{Tong-Yao Dang}
\ead{dangtongyao25@gscaep.ac.cn}

\author[1]{Li Li}
\ead{li_li@iapcm.ac.cn}

\author[1]{Jun-Bo Cheng}
\cormark[1]
\ead{cheng_junbo@iapcm.ac.cn}


\address[1]{Laboratory of Computational Physics, Institute of Applied Physics and Computational Mathematics, Beijing, China}
 
\cortext[1]{Corresponding author}

\begin{abstract}
A novel nodal-velocity computation algorithm for the two-dimensional cell-centered Lagrangian (CL) scheme is presented to simulate two-dimensional compressible flows involving strong discontinuities, such as strong shock or detonation waves.
 In conventional CL simulations, nodal velocities are typically evaluated by the simple arithmetic mean method or the least-squares method. However, when applied to the Lagrangian simulation of condensed explosive detonations, these methods tend to generate either excessively high or excessively low von Neumann (VN) peak pressures. 
To address this issue, this paper proposes a hybridized nodal-velocity algorithm that combines a quasi-one-dimensional (Q1D) Riemann solver with the conventional simple arithmetic mean method. 
The Q1D Riemann solver is specifically designed for two-dimensional flows containing strong discontinuities, such as 
shock or detonation waves.
The underlying rationale is that, along the normal direction of the discontinuity, the flow degenerates into a one-dimensional problem with the discontinuity; whereas along the tangential direction the flow remains smooth. 
On this basis, the Q1D Riemann solver is constructed as follows. The discontinuity normal direction is determined adaptively from physical gradients, and the multidimensional flow state is then projected onto the normal and tangential directions  via a nodal geometric angle weighting method. Finally, a Q1D HLLC approximate Riemann solver is employed to evaluate the nodal moving velocity. 
This approximate solver can effectively suppress non-physical pressure overshoots in detonation simulations.
In two-dimensional smooth-flow regions, 
the simple arithmetic mean method is retained to preserve high-order accuracy, and the 
second-order derivative smooth factor serves as the switching criterion between the two methods.
A series of numerical tests, covering ideal-gas dynamics with shock waves and condensed explosive detonation problems, demonstrate that the proposed algorithm performs excellently in terms of shock/detonation capturing, scheme convergence, and robustness.
\end{abstract}

%
%
%
%
%
%


\maketitle

\section{Introduction}\label{sec:1-introduction}

Condensed high explosive (CHE) detonation plays a vital role in national defense science and technology, high-energy physics, and engineering applications. Numerical simulation serves as a crucial tool for investigating the physical processes
associated with CHE detonation. Currently, mainstream numerical methods for the CHE detonation can be broadly classified into three categories:
  Eulerian methods, staggered-grid Lagrangian (SL) methods, and cell-centered Lagrangian (CL) methods.


Eulerian methods, which employ fixed grids, exhibit a strong capability in handling large deformations; however, when applied to the simulation of detonation-driven metallic structures, they face inherent difficulties in accurately tracking multi-material interfaces and strain histories. In contrast, within Lagrangian frameworks, the mesh moves in synchronization with the material, thereby naturally and accurately tracking material interfaces as well as history-dependent material properties. This feature confers a significant advantage in simulating detonation-driven solid deformations.


Early multidimensional Lagrangian numerical simulations predominantly adopted the staggered-grid (SL) architecture. This approach was originally proposed for one-dimensional flows by von Neumann and Richtmyer \cite{VonNeumann1950} and
later
extended to 
two-dimensional
problems
by Wilkins \cite{Wilkins1964}.
In SL schemes
{  discretization is typically performed on}
 the specific internal energy equation,
{with}
 velocity and momentum
defined
 at grid nodes and  thermodynamic variables (density, pressure, and specific internal energy 
   defined at cell centers,
   artificial viscosity is introduced to model the entropy increase across shock waves. In their original
  formulation
   , SL schemes are non-conservative and are prone to
   hourglass motions and spurious numerical vortices. Although subsequent studies eliminated hourglass motion and spurious vorticity
   through the introduction of
   subzonal pressures \cite{Caramana1998b} and constructed compatible discretization schemes that strictly preserve total energy conservation
  via
   support-operator methods \cite{Caramana1998a}, SL schemes still generally rely on artificial viscosity \cite{Caramana1998c, Campbell2001} and specific subgrid stabilization control mechanisms to
  achieve
   robust and accurate results in simulations involving large deformations and strong discontinuities.

To
circumvent the use of empirical artificial viscosity in staggered-grid formulations and to strictly
enforce
 total energy conservation, cell-centered Lagrangian (CL) schemes have been developed. This approach was originally introduced for one-dimensional Lagrangian gas dynamics by Godunov \cite{Godunov1979} and was subsequently
  extended to multidimensional cases by Dukowicz et al. \cite{Dukowicz1989} in the 1980s. In CL schemes, density, momentum, and total energy are all defined at cell centers, and
  the numerical fluxes across cell interfaces are typically computed by solving a one-dimensional Riemann problem along the face normal.
  Nevertheless,
  within the CL framework, determining the mesh nodal velocities uniquely and reasonably from cell-centered physical quantities has remained a primary bottleneck in
  the construction of multidimensional schemes.

In the early stages, a normal Riemann velocity projection method based on the least-squares approach was adopted \cite{Benson1992}. In this method, a one-dimensional approximate Riemann solver is first invoked independently
 on each cell edge to compute the face-normal velocity,
 and the nodal velocity is then determined by minimizing the residual between the face-normal velocities and the normal projection of the nodal velocity.
  However, this least-squares projection
 gives rise to
  an inconsistency between the interface flux evaluation and the actual motion of the grid nodes, while 
  readily inducing
  artificial mesh motion that often 
  necessitates costly remediation \cite{Dukowicz1992}.

To eliminate the inconsistency between mesh motion and interface fluxes, Despr{\'e}s and Mazeran \cite{Despres2005} proposed a conservative cell-centered Lagrangian scheme that satisfies a semi-discrete entropy condition. However, when degenerated to one-dimensional flow, the nodal velocity becomes dependent on the cell aspect ratio. To overcome this, Maire et al. \cite{maire2007cell} developed a two-dimensional nodal acoustic Riemann solver. By introducing additional pressure degrees of freedom at cell corners (each edge contains two pressures on either side), this method achieves compatible solutions between nodal motion and the geometric deformation of control volumes.
Nevertheless, subsequent studies have pointed out several inherent numerical limitations. First, to close the system at nodes, the interface pressures on both sides of each edge are not unique, resulting in discontinuous physical fluxes along the edge. Second, the nodal solver fundamentally relies on a linear acoustic approximation under weak perturbations, leading to significant numerical dissipation near strong discontinuities in its original first-order formulation \cite{maire2009high}.

\begin{figure}
    \centering
        \includegraphics[width=0.48\textwidth]{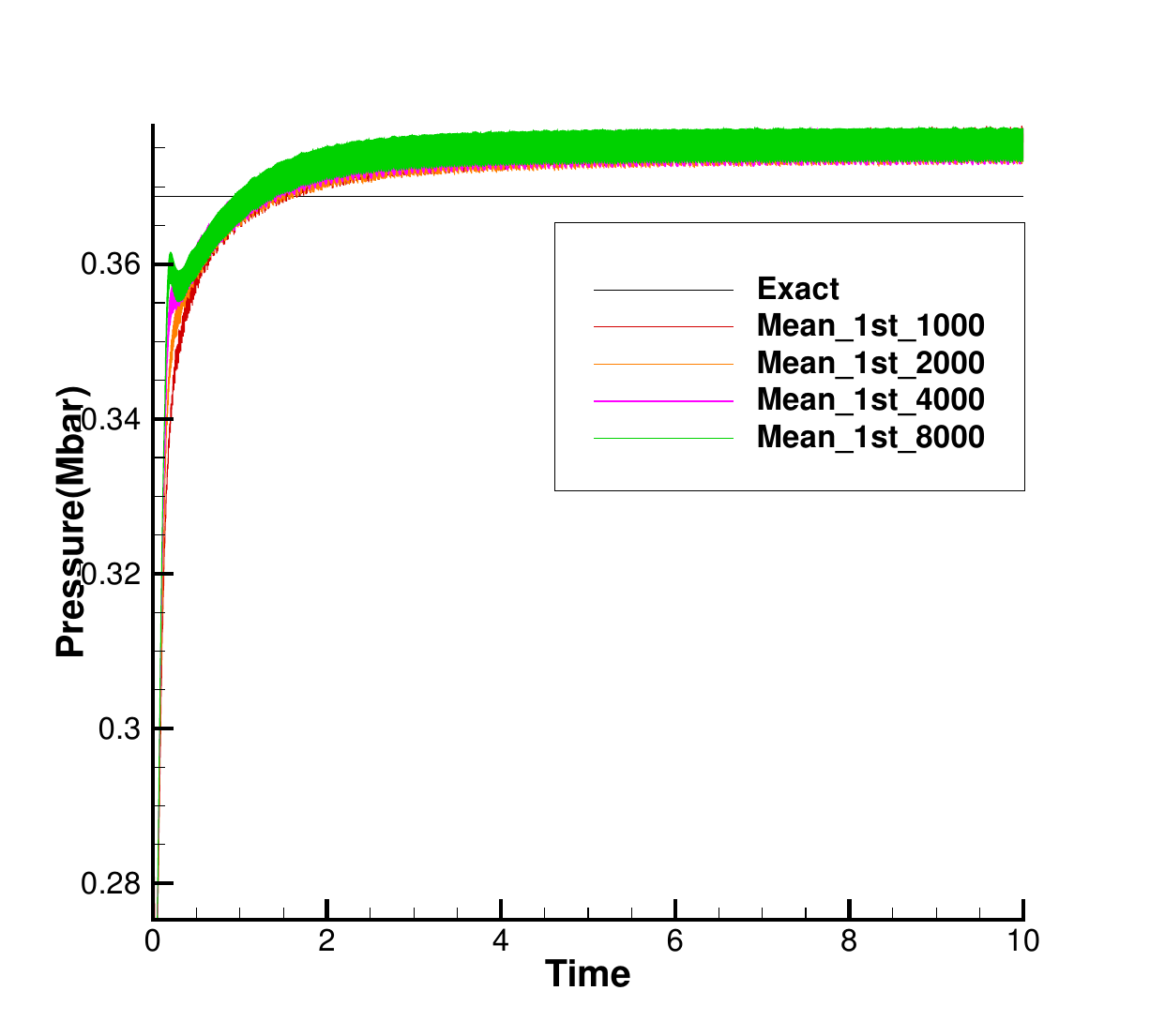}
        \includegraphics[width=0.48\textwidth]{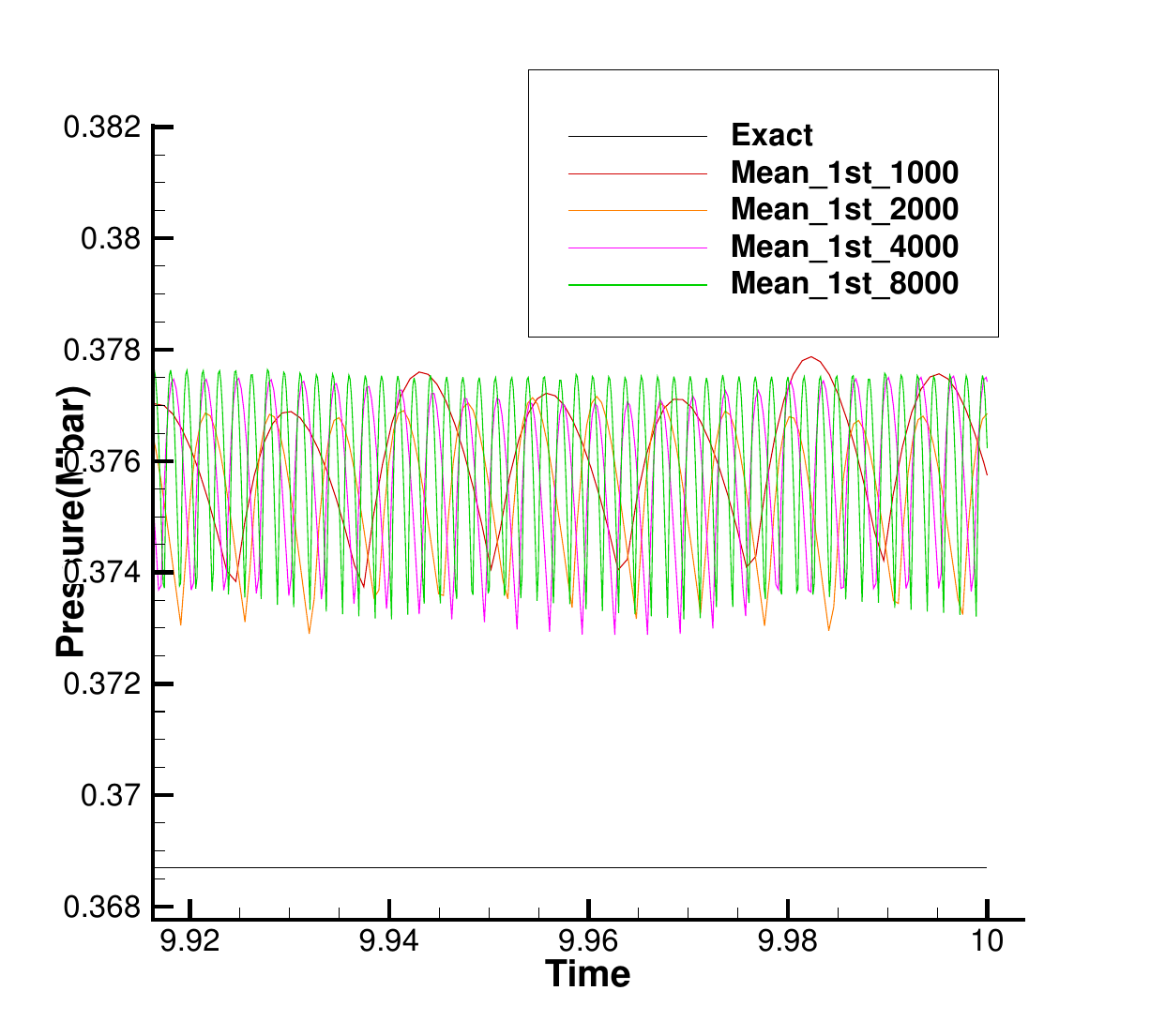}
    \caption{One-dimensional steady detonation wave problem. Time evolution of the von Neumann (VN) peak pressure calculated by the arithmetic mean nodal velocity algorithm in Cheng and Shu  \cite{cheng2007high} (four meshes: $1000 \times 8$, $2000 \times 16$, $4000 \times 32$, and $8000 \times 64$). The right panel shows a close-up view around $10\,\mu\mathrm{s}$.}
    \label{fig:1.1-1D_steady_detonation_arithmetic_mean}
\end{figure}

To ensure conservation while improving spatial reconstruction accuracy, Cheng and Shu \cite{cheng2007high} proposed a class of high-order conservative Lagrangian schemes based on essentially non-oscillatory (ENO) spatial reconstructions, which
were
subsequently extended to multi-material fluid problems \cite{cheng2014positivity}. In such schemes, the mesh nodal velocity is typically obtained
through
by taking the
  arithmetic average of one-dimensional Riemann velocities from adjacent cell edges. When dealing with flows containing strong discontinuities, such as condensed explosive detonations
 characterized by 
  extremely high pressure gradients \cite{tarver1980phenomenological}, this type of nodal velocity algorithm, based on the simple superposition of edge-normal one-dimensional wave solutions, tends to introduce numerical errors. Taking a one-dimensional steady CHE detonation problem as a representative example,
  Fig.~\ref{fig:1.1-1D_steady_detonation_arithmetic_mean}illustrates the non-physical von Neumann (VN) peak pressure overshoots and non-convergence phenomena generated by the arithmetic mean method.

Furthermore, although two-dimensional Riemann solvers have been developed for hyperbolic conservation laws in the Eulerian framework \cite{leveque1997wave, balsara2010multidimensional, balsara2012two, balsara2014multidimensional}, two-dimensional nonlinear Riemann problems theoretically involve highly complex wave interaction structures, and their algebraic construction is exceedingly cumbersome and computationally expensive. Consequently, attempts to directly solve fully two-dimensional Riemann problems at moving Lagrangian nodes remain scarce; such approaches struggle to meet the stringent demands of robustness and computational efficiency in engineering simulations of extreme flows, such as 
flow fields under strong shock loading or condensed explosive detonations.

In summary, for two-dimensional flows involving strong discontinuities, such as condensed explosive detonations, traditional least-squares projection and arithmetic mean methods struggle to accurately capture the local wave propagation physics at nodes, multidimensional nodal acoustic solvers suffer from non-unique edge fluxes, and fully multidimensional solvers are constrained by high computational complexity and robustness bottlenecks. To address these issues, this paper proposes a hybridized nodal velocity algorithm for cell-centered Lagrangian schemes based on multidimensional geometric partitioning and a quasi-one-dimensional Riemann solver. This method first adaptively determines the local propagation normal of the strong discontinuity (such as a shock or detonation front) using physical gradients. Next, through geometric angle weighting at the grid node, the local multidimensional flow state is projected into a one-dimensional HLLC Riemann problem for solution. Finally, an adaptive weighted fusion with the traditional arithmetic mean velocity is
achieved
with the aid of a shock detector. This algorithm preserves the geometric topological features of multidimensional flows while inheriting the superior shock-resolving capability of one-dimensional Riemann solutions, thereby driving the Lagrangian mesh motion more accurately and robustly.

The remainder of this paper is organized as follows. Section \ref{sec:2-governing_equations} presents the governing equations for two-dimensional compressible flows with strong discontinuities in the Lagrangian framework, taking chemical high explosive (CHE) reactive flows governed by the Lee-tarver reaction rate model as a representative physical system. Section \ref{sec:3-lagrangian_fv_discretization} details the finite volume spatial and temporal discretization procedures based on the conservative cell-centered Lagrangian formulation. Section \ref{sec:4-hybridized_nodal_velocity_algorithm}, as the core of this work, elaborates on the complete algorithmic steps of the novel hybridized nodal velocity method. Section \ref{sec:5-timestep} describes the time-step control condition. Section \ref{sec:6-Numerical tests} assesses the discontinuity-capturing accuracy, convergence, and robustness of the new algorithm through a series of numerical benchmarks, covering both ideal-gas dynamics with shock waves and condensed explosive detonation problems. Finally, Section \ref{sec:7-conclusion} concludes the paper.

\section{Governing Equations}\label{sec:2-governing_equations}

In the Lagrangian framework, the governing conservation laws for two-dimensional compressible flows can be expressed in integral form as:
\begin{equation}\label{eq:2.1-integral_governing_eqs}
    \frac{d}{dt} \int_{\Omega(t)} \mathbf{U} d\Omega + \int_{\Gamma(t)} \mathbf{F}(\mathbf{U}, \mathbf{n}) d\Gamma = 0,
\end{equation}
where $\Omega(t)$ denotes  the moving control volume enclosed by the boundary $\Gamma(t)$. The vector of conserved variables $\mathbf{U}$ and the flux vector $\mathbf{F}$ are defined as:
\begin{equation}\label{eq:2.2-U_and_F}
    \mathbf{U}=\begin{pmatrix}
    \rho \\
    \rho \mathbf{u} \\
    E
    \end{pmatrix}, \quad \mathbf{F}=\begin{pmatrix}
    \rho(\mathbf{u}-\dot{\mathbf{x}})\cdot\mathbf{n} \\
    \rho \mathbf{u}(\mathbf{u}-\dot{\mathbf{x}})\cdot\mathbf{n}+p\mathbf{n} \\
    E(\mathbf{u}-\dot{\mathbf{x}})\cdot\mathbf{n}+p\mathbf{u}\cdot\mathbf{n}
    \end{pmatrix},
\end{equation}
where $\frac{d}{d t}$ denotes the material derivative with respect to time $t$, $\rho$ is the density, $\bar{v}$ is the specific volume (satisfying $\bar{v}=\frac{1}{\rho}$), $\mathbf{u}$ is the velocity vector, $p$ is the pressure, $E=\rho e+\frac{1}{2}\rho\mathbf{u}^2$ is the total energy per unit volume, $e$ is the specific internal energy, $\dot{\mathbf{x}}$ denotes the moving velocity of the control volume boundary $\Gamma(t)$, and $\mathbf{n}$ is the unit outward normal vector to $\Gamma(t)$. System \eqref{eq:2.1-integral_governing_eqs} governs the conservation laws of mass, momentum, and energy. Under the Lagrangian framework, assuming $\dot{\mathbf{x}}=\mathbf{u}$, the vectors $\mathbf{U}$ and $\mathbf{F}$ in Eq.~\eqref{eq:2.2-U_and_F} then take the simpler form:
\begin{equation}\label{eq:2.3-lagrangian_U_and_F}
    \mathbf{U}=\begin{pmatrix}
    \rho \\
    \rho \mathbf{u} \\
    E
    \end{pmatrix}, \quad \mathbf{F}=\begin{pmatrix}
    0 \\
    p\mathbf{n} \\
    p\mathbf{u}\cdot\mathbf{n}
    \end{pmatrix}.
\end{equation}

For non-reactive ideal-gas flows, system \eqref{eq:2.1-integral_governing_eqs}--\eqref{eq:2.3-lagrangian_U_and_F} is closed directly by the ideal-gas equation of state $p = (\gamma - 1)\rho e$, where $\gamma$ is the specific heat ratio. To model reactive strong-discontinuity flows---taking condensed high explosive (CHE) detonations as a representative example---the conservation laws are coupled with a chemical reaction rate law. Here, the chemical reaction rate is described by the three-term ignition-and-growth rate law \cite{Tarver2002}:
\begin{equation}\label{eq:2.4-ignition_growth_law}
    \frac{d f}{d t}=\lambda, \quad \text{with initial condition } f(x, y, t=0)=f_0(x, y),
\end{equation}
where
\begin{equation}\label{eq:2.5-lambda}
    \begin{aligned}
    \lambda= & I_{ig}(1-f)^b \max \left[0,\left(\frac{\rho}{\rho_0}-1-a\right)\right]^{y_I} H\left(f_{i g \max }-f\right) \\
    & +G_1(1-f)^c f^d p^{y_1} H\left(f_{g_1 \max }-f\right) \\
    & +G_2(1-f)^e f^g p^{y_2} H\left(f-f_{g_2 \max }\right),
    \end{aligned}
\end{equation}
in which $f$ denotes the mass fraction of reacted explosive, and $I_{ig}, a, b, c, d, e, g, G_1, G_2, y_I, y_1, y_2, f_{\text{igmax}}, f_{g_1 \text{max}}$, and $f_{g_2 \text{max}}$ are constants. For the condensed high explosive PBX-9502,
these parameters are listed in Table~\ref{tab:6.2-PBX9502_ignition_growth_parameters} \cite{Tarver2002}. $H(\cdot)$ is the Heaviside step function:
$$
H(x)= \begin{cases}1, & \text{if } x \geq 0, \\ 0, & \text{otherwise}.\end{cases}
$$

\begin{remark}
When $\frac{\rho}{\rho_0}-1-a<0$, the first two terms of Eq.~\eqref{eq:2.5-lambda} vanish.
\end{remark}

In the Lagrangian framework, in addition to Eqs.~(\ref{eq:2.1-integral_governing_eqs}--\ref{eq:2.4-ignition_growth_law}), the following equations of motion must be included
$$
\frac{d \mathbf{x}}{d t}=\mathbf{u}.
$$
The reactive system is closed by the following mixture equation of state (EOS) comprising unreacted solid explosive and gaseous detonation products:
\begin{subequations}
\label{eq:2.6-full_system}
\begin{empheq}
[left=\empheqlbrace]{align}
\bar{v} &=(1-f) \bar{v}_s+f \bar{v}_g, \label{eq:2.6a-v} \\
p &=(1-f) p_s+f p_g, \label{eq:2.6b-p} \\
e &=(1-f) e_s+f e_g-f Q, \label{eq:2.6c-epsilon} \\
p_s &=A_s \exp\left(-R_{1 s} \bar{v}_s\right)+B_s \exp\left(-R_{2 s} \bar{v}_s\right)+\frac{\omega_s c_{v_s}}{\bar{v}_s} T, \label{eq:2.6d-ps} \\
p_g &=A_g \exp\left(-R_{1 g} \bar{v}_g\right)+B_g \exp\left(-R_{2 g} \bar{v}_g\right)+\frac{\omega_g c_{v_g}}{\bar{v}_g} T, \label{eq:2.6e-pg} \\
e_s &=\frac{A_s}{\rho_0 R_{1 s}} \exp\left(-R_{1 s} \bar{v}_s\right)+\frac{B_s}{\rho_0 R_{2 s}} \exp\left(-R_{2 s} \bar{v}_s\right)+\frac{c_{v_s}}{\rho_0} T, \label{eq:2.6f-es} \\
e_g &=\frac{A_g}{\rho_0 R_{1 g}} \exp\left(-R_{1 g} \bar{v}_g\right)+\frac{B_g}{\rho_0 R_{2 g}} \exp\left(-R_{2 g} \bar{v}_g\right)+\frac{c_{v_g}}{\rho_0} T, \label{eq:2.6g-eg}
\end{empheq}
\end{subequations}
where $T$ denotes temperature, $\bar{v}=\frac{\rho_0}{\rho}$, $\rho_0$ is the initial density, subscripts $s$ and $g$ denote solid explosive and reaction products, respectively, $Q$ is the chemical energy release per unit mass, and $A_s, B_s, R_{1 s}, R_{2 s}, c_{v_s}, A_g, B_g, R_{1 g}, R_{2 g}, c_{v_g}, \omega_s$, and $\omega_g$ are EOS parameters.
In addition, we adopt the pressure and temperature equilibrium assumption during the computation; that is, in mixed cells, pressure and temperature equilibrium is assumed between the unreacted explosive and its reaction products.

\section{Lagrangian Finite Volume Discretization}\label{sec:3-lagrangian_fv_discretization}
The two-dimensional spatial domain $\Omega$ is discretized into $M \times N$ computational cells. Let $I_{i, j}$ denote a quadrilateral cell whose four vertices are $\{(x_{i-\frac{1}{2}, j-\frac{1}{2}}, y_{i-\frac{1}{2}, j-\frac{1}{2}}),$ $(x_{i+\frac{1}{2}, j-\frac{1}{2}}, y_{i+\frac{1}{2}, j-\frac{1}{2}}),$ $(x_{i+\frac{1}{2}, j+\frac{1}{2}}, y_{i+\frac{1}{2}, j+\frac{1}{2}}),$ $(x_{i-\frac{1}{2}, j+\frac{1}{2}}, y_{i-\frac{1}{2}, j+\frac{1}{2}})\}$ and let $A_{i, j}$ denote its area, where $i=1, \ldots, M$ and $j=1, \ldots, N$. The cell averages $\bar{\rho}_{i, j}, \overline{\mathbf{m}}_{i, j}$, and $\bar{E}_{i, j}$
over
 cell $I_{i, j}$ are defined as follows:
$$
\bar{\rho}_{i, j}=\frac{1}{A_{i, j}} \iint_{I_{i, j}} \rho d x d y, \quad \overline{\mathbf{m}}_{i, j}=\frac{1}{A_{i, j}} \iint_{I_{i, j}} \rho \mathbf{u} d x d y, \quad \bar{E}_{i, j}=\frac{1}{A_{i, j}} \iint_{I_{i, j}} E d x d y.
$$

\subsection{Semi-discrete conservative Lagrangian scheme}\label{sec:3.1-Semi-discrete conservative Lagrangian scheme}

The semi-discrete conservative Lagrangian scheme for the two-dimensional Euler equation \eqref{eq:2.1-integral_governing_eqs}
 is formulated as
\begin{equation}\label{eq:3.1-2D_euler_conservative_lagrangian}
\frac{d\left(\mathbf{U}_{i, j}A_{i, j}\right)}{dt}
    =-\int_{\partial I_{i, j}} \hat{\mathbf{F}}\left(\mathbf{U}^{\operatorname{int}\left(I_{i, j}\right)}, \mathbf{U}^{\operatorname{ext}\left(I_{i, j}\right)}, \mathbf{n}_{I_{i, j}}\right) d l,
\end{equation}
where
\begin{equation*}
    \overline{\mathbf{U}}_{i, j}=\left(\begin{array}{c}
    \bar{\rho}_{i, j} \\
    \overline{\mathbf{m}}_{i, j} \\
    \bar{E}_{i, j}
    \end{array}\right), \quad \hat{\mathbf{F}}=\left(\begin{array}{c}
    \hat{f}_D \\
    \hat{f}_{\mathbf{m}} \\
    \hat{f}_E
    \end{array}\right).
\end{equation*}
Here,
$\mathbf{U}^{\operatorname{int}\left(I_{i, j}\right)}=\left(\rho^{\operatorname{int}\left(I_{i, j}\right)}, \mathbf{m}^{\operatorname{int}\left(I_{i, j}\right)}, E^{\operatorname{int}\left(I_{i, j}\right)}\right)^T$ and $\mathbf{U}^{\operatorname{ext}\left(I_{i, j}\right)}=\left(\rho^{\operatorname{ext}\left(I_{i, j}\right)}, \mathbf{m}^{\operatorname{ext}\left(I_{i, j}\right)}, E^{\operatorname{ext}\left(I_{i, j}\right)}\right)^T$ represent the conservative variables vectors inside and outside cell $I_{i, j}$ (i.e., inside the adjacent cell) at the cell boundary $\partial I_{i, j}$, respectively. $\hat{\mathbf{F}}$ denotes the numerical flux vector representing the mass, momentum, and total energy across the cell boundary $\partial I_{i, j}$, and $\mathbf{n}_{I_{i, j}}=\left(n_x, n_y\right)$ is the unit outward normal vector of the quadrilateral cell boundary.

The numerical flux satisfies the consistency condition $\hat{\mathbf{F}}(\mathbf{U}, \mathbf{U}, \mathbf{n})=\mathbf{F}(\mathbf{U}, \mathbf{n})=(0, p \mathbf{n}, p \mathbf{u} \cdot \mathbf{n})^T$ and the conservation condition $\hat{\mathbf{F}}(\mathbf{U}, \mathbf{V}, \mathbf{n})=-\hat{\mathbf{F}}(\mathbf{V}, \mathbf{U},-\mathbf{n})$.

If the line integral in Eq.~\eqref{eq:3.1-2D_euler_conservative_lagrangian} is discretized using a $K$-point Gauss quadrature rule along each edge,
then
\begin{equation}\label{eq:3.2-line_integral_gauss_quadrature}
    \int_{\partial I_{i,j}} \hat{\mathbf{F}} d l \approx \sum_{m=1}^M \sum_{\alpha=1}^K \omega_\alpha \hat{\mathbf{F}}\left(\mathbf{U}_{m,\alpha}^{\operatorname{int}\left(I_{i, j}\right)}, \mathbf{U}_{m, \alpha}^{\operatorname{ext}\left(I_{i,j}\right)}, \mathbf{n}_{I_{i,j}}^m\right)l_{i,j}^m,
\end{equation}
where the terms on the right-hand side represent the line integrals of the numerical fluxes along the edges of cell $I_{i,j}$. Here, $M$ is the number of cell boundary edges ($M=4$ for quadrilateral meshes). $\mathbf{n}_{I_{i,j}}^m$ is the unit outward normal vector along the $m$-th edge of cell $I_{i,j}$. $l_{i, j}^m$ is the length of the $m$-th boundary edge of cell $I_{i,j}$. The set $\left\{\mathbf{U}_{m, \alpha}^{\operatorname{int}\left(I_{i,j}\right)}, \mathbf{U}_{m, \alpha}^{\operatorname{ext}\left(I_{i, j}\right)}, \alpha=1, \ldots, K\right\}$ denotes the values of the reconstructed polynomial $\mathbf{U}$ at the Gauss quadrature points inside and outside cell $I_{i, j}$ along the $m$-th edge.

For the two-dimensional Euler equation, we adopt the following HLLC numerical flux:
\begin{equation}\label{eq:3.3-2D_euler_HLLC_flux}
    \hat{\mathbf{F}}\left(\mathbf{U}^{i n t}, \mathbf{U}^{e x t}, \mathbf{n}\right)=\left(\begin{array}{c}
    0 \\
    p^* n_x \\
    p^* n_y \\
    p^* S_*
    \end{array}\right),
\end{equation}
where
\begin{equation}\label{eq:3.4-HLLC_key_parameters}
    \begin{aligned}
    p^* & =\rho^{i n t}\left(u_n^{i n t}-S_{-}\right)\left(u_n^{i n t}-S_*\right)+p^{i n t}, \\
    S_* & =\frac{\rho^{e x t} u_n^{e x t}\left(S_{+}-u_n^{e x t}\right)-\rho^{i n t} u_n^{i n t}\left(S_{-}-u_n^{i n t}\right)+p^{i n t}-p^{e x t}}{\rho^{e x t}\left(S_{+}-u_n^{e x t}\right)-\rho^{i n t}\left(S_{-}-u_n^{i n t}\right)}, \\
    S_{-} & =\min \left[ u_n^{i n t}-c^{i n t}, u_n^{e x t}-c^{e x t}\right], \\
    S_{+} & =\max \left[u_n^{i n t}+c^{i n t}, u_n^{e x t}+c^{e x t}\right],
    \end{aligned}
\end{equation}
with $u_n^{\text{int}}=\mathbf{m}^{\text{int}} \cdot \mathbf{n} / \rho^{\text{int}}$ and $u_n^{\text{ext}}=\mathbf{m}^{\text{ext}} \cdot \mathbf{n} / \rho^{\text{ext}}$.

\subsection{First-order scheme}

  For the first-order scheme, temporal discretization is performed using the forward Euler method. In the spatial direction, $\mathbf{U}^{\text{int}}$ and $\mathbf{U}^{\text{ext}}$ in \eqref{eq:3.2-line_integral_gauss_quadrature} are defined as the cell averages of the conservative variables  over the interior and exterior cells adjacent to each edge. The line integral of $\hat{\mathbf{F}}$ along each edge is evaluated directly using the midpoint rule.

 Thus, the two-dimensional first-order Lagrangian scheme
 can be written as
\begin{equation}\label{eq:3.5-2D_first_order_lagrangian}
    \overline{\mathbf{U}}_{i, j}^{n+1} A_{i, j}^{n+1}=\overline{\mathbf{U}}_{i, j}^n A_{i, j}^n-\Delta t \sum_{m=1}^M \hat{\mathbf{F}}\left(\overline{\mathbf{U}}_{i,j}^n, \overline{\mathbf{U}}_m^{\text{ext}\left(I_{i, j}\right)}, \mathbf{n}_{I_{i,j}}^m\right) l_{i,j}^m,
\end{equation}
where $\overline{\mathbf{U}}_m^{\text{ext}\left(I_{i,j}\right)}$ denotes the cell average of $\mathbf{U}$ in the neighboring cell adjacent to $I_{i, j}$ along the $m$-th edge.

Since the mesh changes with the time advancing in the Lagrangian simulation, the position of each vertex and the area of each cell need to be updated:
\begin{equation*}
    \left\{\begin{array}{l}
    \mathbf{x}_{i,j}^{n+1}=\mathbf{x}_{i,j}^{n}+\mathbf{u}_{i,j}^{n} \Delta t^n, \quad A_{i,j}^{n+1} = A\left(\mathbf{x}_{i,j}^{n+1}\right), \\[4pt]
    \overline{\mathbf{U}}_{i,j}^{n+1} A_{i,j}^{n+1}=\overline{\mathbf{U}}_{i,j}^{n} A_{i,j}^{n}+\Delta t^n \mathbf{L}\left(\overline{\mathbf{U}}_{i,j}^{n}, f_{i,j}^{n}\right), \\[4pt]
    p_{i,j}^{(n+1)*} = p\left(\overline{\mathbf{U}}_{i,j}^{n+1}, f_{i,j}^{n}\right), \\[4pt]
    {f_{i, j}^{n+1}=\mathcal{R}\left(f_{i,j}^{n}, \bar{\rho}_{i,j}^{(1)}, p_{i,j}^{(n+1)*}, \Delta t^n\right),} \\[4pt]
    {p_{i,j}^{n+1}=p\left(\overline{\mathbf{U}}_{i,j}^{n+1}, f_{i,j}^{n+1}\right),}
    \end{array}\right.
\end{equation*}
where the superscripts $n$ and $n+1$ denote the values of the corresponding variables at the $n$-th and $(n+1)$-th time steps, respectively. 
 $\mathcal{R}(f, \rho, p, \Delta t)$ denotes
the reaction integration operator. For idea gas problems, $\mathcal{R}=0$; for the CHE detonation problems, $\mathcal{R}$ represents
 the numerical solution obtained by advancing the reaction progress variable by a time step $\Delta t$  from
  the initial value $f$ under the local flow state $(\rho, p)$ using the second-order trapezoidal (TR2) method, which is introduced in Section \ref{sec:3.4-reaction} in detail; 
  $\mathbf{L}$ denotes the numerical spatial operator representing the right-hand side of scheme \eqref{eq:3.1-2D_euler_conservative_lagrangian}.   
The nodal moving velocity $\mathbf{u}_{i,j}$ at vertex $(x_{i,j},y_{i,j})$ will be detailed in the next section.
    
\emph{Remark: For non-reactive ideal gas problems, $f^{n}=f^{n+1}=0$.}

\subsection{Second-order scheme}\label{sec:3.3-2nd_scheme}

For the second-order scheme, 
to accurately evaluate the numerical fluxes while ensuring numerical stability across strong discontinuities and steep detonation reaction zones, a hybrid spatial reconstruction procedure combining linear polynomial evaluation with the subcell-average (SA) strategy is adopted, following \cite{cheng2026second}. The primitive variable vector for spatial reconstruction is chosen as $\mathbf{W} = (\rho, \mathbf{u}, p, \rho f)^T$, where $\rho f$ is reconstructed instead of $f$ to strictly ensure the conservation of the reacted mass during the reconstruction procedure. Within each quadrilateral cell $I_{i,j}$, a local linear polynomial distribution is first constructed with respect to the cell centroid $\mathbf{x}_c = (x_c, y_c)$:
\begin{equation}\label{eq:3.6-SA_linear}
    \mathbf{W}_{i,j}(\mathbf{x}) = \overline{\mathbf{W}}_{i,j} + (x - x_c)\left(\frac{\partial \mathbf{W}}{\partial x}\right)_{i,j} + (y - y_c)\left(\frac{\partial \mathbf{W}}{\partial y}\right)_{i,j},
\end{equation}
where the first-order spatial derivatives $(\frac{\partial \mathbf{W}}{\partial x})_{i,j}$ and $(\frac{\partial \mathbf{W}}{\partial y})_{i,j}$ are evaluated using the simple WENO method.

\begin{figure}
\centering
\includegraphics[width=0.5\textwidth]{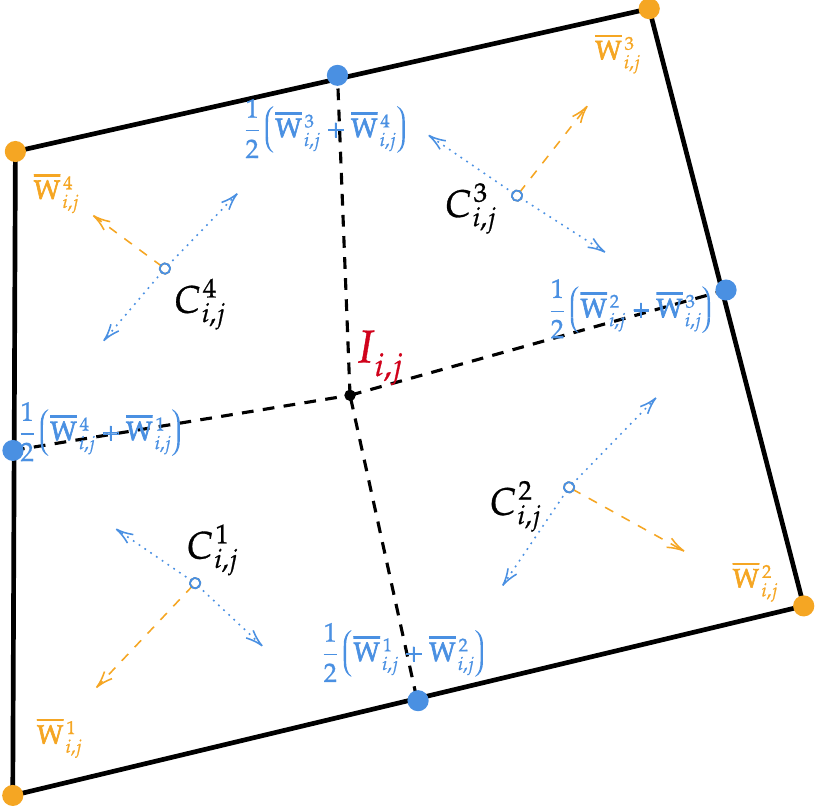}
\caption{Schematic of a quadrilateral cell $I_{i,j}$ partitioned into four subcells
$\overline{\mathbf{W}}_{i,j}^{r},\ r=1,\dots,4$
, and the interior state assignment at the eight Gauss-Lobatto quadrature points for reacting mixed cells: the four corner states $\overline{\mathbf{W}}_{i,j}^r$ are directly assigned from the corresponding subcell averages (orange dashed arrows), while the four edge midpoint states are evaluated as the arithmetic mean of the two adjacent subcell averages sharing that edge (blue dotted arrows).}
\label{fig:3.1-subcells_quadrature_points}
\end{figure}

By connecting the midpoints of the four edges to the cell geometric center, each quadrilateral cell $I_{i,j}$ is partitioned into four quadrilateral subcells $C_{i,j}^r$ ($r=1,\dots,4$, ordered counterclockwise as the bottom-left, bottom-right, top-right, and top-left subcells, as illustrated in Fig.~\ref{fig:3.1-subcells_quadrature_points}). The area-integral average of $\mathbf{W}_{i,j}(\mathbf{x})$ over subcell $C_{i,j}^r$ is evaluated as:
\begin{equation}\label{eq:3.7-SA_average}
    \overline{\mathbf{W}}_{i,j}^r = \frac{1}{A_r}\iint_{C_{i,j}^r} \mathbf{W}_{i,j}(\mathbf{x})\,\mathrm{d}x\mathrm{d}y = \overline{\mathbf{W}}_{i,j} + (x_c^r - x_c)\left(\frac{\partial \mathbf{W}}{\partial x}\right)_{i,j} + (y_c^r - y_c)\left(\frac{\partial \mathbf{W}}{\partial y}\right)_{i,j},
\end{equation}
where $(x_c^r, y_c^r)$ and $A_r$ denote the geometric centroid and area of subcell $C_{i,j}^r$, respectively.

In the boundary line integral \eqref{eq:3.2-line_integral_gauss_quadrature}, a 3-point Gauss-Lobatto quadrature rule is 
applied
 along each boundary edge, 
yielding
  a total of eight boundary quadrature points $\mathbf{x}_{m,\alpha}$ (four cell vertices and four edge midpoints)
  per
  quadrilateral cell $I_{i,j}$. As
   demonstrated
  in \cite{cheng2026second},
  direct application of conventional polynomial reconstruction to mixed cells containing both unreacted explosive and reaction products fails to yield stable detonation solutions under grid refinement, leading to a loss of numerical convergence. To circumvent this difficulty, the interior state $\mathbf{W}_{m,\alpha}^{\operatorname{int}}$ at the quadrature points is assigned adaptively based on the local reaction progress $f_{i,j}$:
\begin{enumerate}[(1)]
    \item \textbf{Pure cells ($f_{i,j} = 0$ or $f_{i,j} = 1$):} In unreacted explosive or fully reacted product regions, the physical states at all eight boundary quadrature points are evaluated directly from the linear reconstruction polynomial \eqref{eq:3.6-SA_linear} as $\mathbf{W}_{m,\alpha}^{\operatorname{int}} = \mathbf{W}_{i,j}(\mathbf{x}_{m,\alpha})$,  thereby strictly retaining formal second-order spatial accuracy.
    \item \textbf{Reacting mixed cells ($0 < f_{i,j} < 1$):} Across the detonation reaction zone, the interior states at the quadrature points are stabilized by means of the subcell-average (SA) strategy (as shown in Fig.~\ref{fig:3.1-subcells_quadrature_points}):
    \begin{itemize}
        \item For the four cell vertices (corners), the interior state is directly assigned from the subcell-averaged value of the corresponding subcell containing that vertex, i.e., $\mathbf{W}_{\text{corner}}^{\operatorname{int}} = \overline{\mathbf{W}}_{i,j}^r$ ($r=1,\dots,4$, indicated by the orange dashed arrows in Fig.~\ref{fig:3.1-subcells_quadrature_points});

        \item For the four edge midpoints located on the interfaces between adjacent subcells, the state is evaluated as the arithmetic mean of the two adjacent subcell averages sharing that edge, i.e., $\mathbf{W}_{\text{mid}}^{\operatorname{int}} = \frac{1}{2}\left(\overline{\mathbf{W}}_{i,j}^{r_1} + \overline{\mathbf{W}}_{i,j}^{r_2}\right)$ (indicated by the blue dotted converging arrows in Fig.~\ref{fig:3.1-subcells_quadrature_points}). For instance, the state at the bottom-edge midpoint is evaluated as $\frac{1}{2}\left(\overline{\mathbf{W}}_{i,j}^1 + \overline{\mathbf{W}}_{i,j}^2\right)$, and
            those at
            the midpoints of the remaining three edges are assigned analogously.
    \end{itemize}
\end{enumerate}

The exterior states $\mathbf{U}_{m,\alpha}^{\operatorname{ext}}$ are obtained analogously from the corresponding neighboring cells. Once the interior and exterior states at all quadrature points 
have been evaluated, the numerical fluxes across the cell boundaries can be integrated 
by means of
 Eq.~\eqref{eq:3.2-line_integral_gauss_quadrature}.

For temporal discretization of the second-order scheme, the second-order Runge-Kutta (RK2) framework is employed.
The two-stage time integration procedure is formulated as follows:

Stage 1:
\begin{equation*}
    \left\{\begin{array}{l}
    \mathbf{x}_{i,j}^{(1)}=\mathbf{x}_{i,j}^{(0)}+\mathbf{u}_{i,j}^{(0)} \Delta t^n, \quad A_{i,j}^{(1)} = A\left(\mathbf{x}_{i,j}^{(1)}\right), \\[4pt]
    \overline{\mathbf{U}}_{i,j}^{(1)} A_{i,j}^{(1)}=\overline{\mathbf{U}}_{i,j}^{(0)} A_{i,j}^{(0)}+\Delta t^n \mathbf{L}\left(\overline{\mathbf{U}}_{i,j}^{(0)}, f_{i,j}^{(0)}\right), \\[4pt]
    p_{i,j}^{(1)*} = p\left(\overline{\mathbf{U}}_{i,j}^{(1)}, f_{i,j}^{(0)}\right), \\[4pt]
    f_{i, j}^{(1)} = \mathcal{R}\left(f_{i,j}^{(0)}, \bar{\rho}_{i,j}^{(1)}, p_{i,j}^{(1)*}, \Delta t^n\right),  \\[4pt]
   p_{i,j}^{(1)}=p\left(\overline{\mathbf{U}}_{i,j}^{(1)}, f_{i,j}^{(1)}\right),
    \end{array}\right.
\end{equation*}
where
\begin{equation*}
    \begin{aligned}
        &\mathbf{x}_{i,j}^{(0)} = \mathbf{x}_{i,j}^n,
        &&\mathbf{u}_{i,j}^{(0)} = \mathbf{u}_{i,j}^n,
        &&A_{i,j}^{(0)} = A_{i,j}^n,
        &&\overline{\mathbf{U}}_{i,j}^{(0)} = \overline{\mathbf{U}}_{i,j}^n,
        &&f_{i,j}^{(0)} = f_{i,j}^n. \\
    \end{aligned}
\end{equation*}

Stage 2:
\begin{equation*}
    \left\{\begin{array}{l}
    \mathbf{x}_{i,j}^{(2)}=\frac{1}{2} \mathbf{x}_{i,j}^{(0)}+\frac{1}{2}\left[\mathbf{x}_{i,j}^{(1)}+\mathbf{u}_{i,j}^{(1)} \Delta t^n\right], \quad A_{i,j}^{(2)} = A\left(\mathbf{x}_{i,j}^{(2)}\right), \\[4pt]
    \overline{\mathbf{U}}_{i,j}^{(2)} A_{i,j}^{(2)}=\frac{1}{2} \overline{\mathbf{U}}_{i,j}^{(0)} A_{i,j}^{(0)}+\frac{1}{2}\left[\overline{\mathbf{U}}_{i,j}^{(1)} A_{i,j}^{(1)}+\Delta t^n \mathbf{L}\left(\overline{\mathbf{U}}_{i,j}^{(1)}, f_{i,j}^{(1)}\right)\right], \\[4pt]
    p_{i,j}^{(2)*} = p\left(\overline{\mathbf{U}}_{i,j}^{(2)}, f_{i,j}^{(1)}\right),\\[4pt]
    \tilde{f}_{i,j}^{(2)} = \mathcal{R}\left(f_{i,j}^{(1)}, \bar{\rho}_{i,j}^{(2)}, p_{i,j}^{(2)*}, \Delta t^n\right), \\[4pt]
    f_{i,j}^{(2)}=\frac{1}{2} f_{i,j}^{(0)}+\frac{1}{2}\tilde{f}_{i,j}^{(2)}, \\[4pt]
    p_{i,j}^{(2)}=p\left(\overline{\mathbf{U}}_{i,j}^{(2)}, f_{i,j}^{(2)}\right).
    \end{array}\right.
\end{equation*}

Upon completing the two-stage time advancement and reaction update, the physical variables at time $t^{n+1}$ are updated as
\begin{equation*}
    \begin{aligned}
        &\mathbf{x}_{i,j}^{n+1} = \mathbf{x}_{i,j}^{(2)},
        &&\mathbf{u}^{n+1}_{i,j} = \mathbf{u}_{i,j}^{(2)},
        &&A_{i,j}^{n+1} = A_{i,j}^{(2)},
        &&\overline{\mathbf{U}}_{i,j}^{n+1} = \overline{\mathbf{U}}_{i,j}^{(2)},
        &&f_{i,j}^{n+1} = f_{i,j}^{(2)}.
    \end{aligned}
\end{equation*}

\subsection{Chemical reaction integration operator}
\label{sec:3.4-reaction}
   To evaluate the chemical reaction integration operator $\mathcal{R}$, and in order to resolve the stiff ordinary differential equation \eqref{eq:2.4-ignition_growth_law},
    following \cite{cheng2026second}, we define the unreacted mass fraction $q = 1 - f$ to recast the system into $\frac{\mathrm{d}q}{\mathrm{d}t} = H(q)$, which is integrated using the second-order trapezoidal (TR2) method coupled with a multi-step integration (MSI) strategy. Within each integration sub-step $\Delta t_{\text{sub}}$, the following nonlinear algebraic equation is solved implicitly:

\begin{equation*}
    q^{(k+1)} - q^{(k)} = \frac{\Delta t_{\text{sub}}}{2}\left[H\left(q^{(k)}\right) + H\left(q^{(k+1)}\right)\right].
\end{equation*}

This nonlinear equation is solved via the Newton iteration method and the iteration convergence criterion is given as
$$
|q^{(k+1)}_{ite} - q^{(k+1)}_{ite-1}|<10^{10},
$$
where the subscript $ite$ means the iteration number.

The updated mass fraction $f = 1 - q$, along with the current flow state, is subsequently substituted into the mixture equation of state \eqref{eq:2.6-full_system} to evaluate the cell pressure under the pressure and temperature equilibrium assumption.

\section{Hybridized Nodal Velocity Algorithm Based on Multidimensional Geometric Partitioning and Quasi-1D Riemann Solver}\label{sec:4-hybridized_nodal_velocity_algorithm}

In cell-centered Lagrangian (CL) schemes, several conventional methods have been developed to determine the node moving speed. While these approaches possess their respective advantages, their application to two-dimensional flows containing strong discontinuities---particularly condensed high explosive (CHE) detonations---reveals significant limitations. For instance, the normal Riemann velocity projection based on the least-squares approach \cite{Benson1992} exhibits numerical dissipation across strong waves, leading to underprediction of the VN peak pressure in detonation simulations. Conversely, the simple arithmetic mean method tends to induce severe non-physical oscillations and VN peak pressure overshoots near strong discontinuities.

To address the challenges associated with strong discontinuities in CL schemes, we consider the local wave structure across a two-dimensional discontinuity front (such as a shock wave or detonation front). Locally, in the normal direction of the discontinuity, the flow undergoes a sharp jump and behaves as a one-dimensional discontinuous wave; whereas in the tangential direction, the flow varies smoothly.

Thus, in the normal direction of the discontinuity, a one-dimensional approximate Riemann solver should be employed to evaluate the normal moving velocity, while in the tangential direction, a simple average method can be utilized to determine the tangential moving velocity. This approach ensures accurate resolution of strong-discontinuity dynamics while maintaining computational simplicity, and is referred to as the quasi-1D (Q1D) Riemann solver method.

In addition to resolving strong discontinuities, the algorithm must also maintain high accuracy in smooth flow regions, where enforcing a gradient-based discontinuity normal is unnecessary and could introduce numerical noise. In such smooth regions, we choose the arithmetic mean method to achieve this goal.

Finally, in order to ensure high resolution in evaluating node moving speeds in all cases, we aim to develop a novel hybrid nodal velocity algorithm that incorporates the quasi-1D Riemann solver with the simple average method. Within this algorithm, an adaptive shock detection mechanism based on flow gradients is employed to perform a nonlinear weighted combination of the two methods, thereby enhancing the accuracy and robustness of the node velocity evaluation.

Based on the above analysis, the step of the hybrid nodal velocity algorithm is introduced as follows.

Before introducing the algorithm, we show some notations.

\vspace{4mm}

\textbf{Notations:}

Let $I_m$ represent the $m$th cell with area $A_m$ surrounding the node $M$ for $m=1, \ 2, \ \ldots, \ N_r$, where $N_r$ is the number of cells around the node $M$. The region $\Omega$ denotes the zone comprising all cells surrounding the node $M$. Let $L$ represent the line passing through the node $M$ with normal vector $\mathbf{n}$, computed from \ref{eq:4.1-normalvector}. The line $L$ divides $\Omega$ into the left and right subregions, $\Omega^{-}$ and $\Omega^{+}$. The polygon $I_{m}^{\pm}=I_m \cap \Omega^{\pm}$, $\alpha_{m}^{\pm}$ denotes the interior angle at the node $M$ of the polygon $I_{m}^{\pm}$.

\vspace{4mm}

\textbf{Steps of the algorithm:}

\begin{figure}
\centering
 \includegraphics[width=0.5\textwidth]{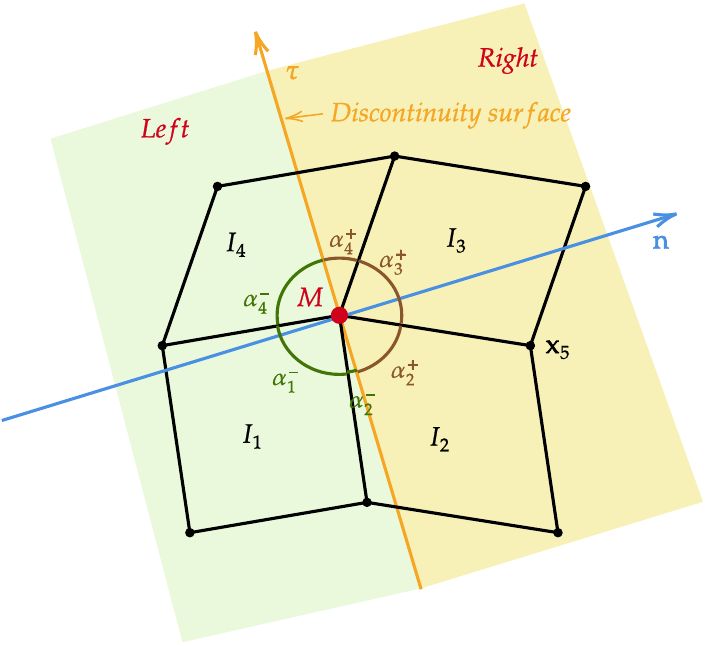}
\caption{Partitioning of the cells around the vertex into left and right zones by the shock tangential vector}
\label{fig:4.1-shock_tangent_partitioning}
\end{figure}

\begin{enumerate}[1)]
    \item Compute the unit normal vector $\mathbf{n}$ and tangential vector $\bm{\tau}$ of the discontinuity:
    \begin{equation} \label{eq:4.1-normalvector}
        \mathbf{n}=(n_x,n_y)=\dfrac{\nabla q}{|\nabla q|}, \ \quad \bm{\tau}=\left(-n_y, n_x\right),
    \end{equation}
    where $q$ represents a physical quantity such as density or pressure, which can be used to identify shock positions. In this study, $q$ is set as density. The gradient $\nabla q$ is evaluated using a least-squares method based on the cell-averaged values of $q$ in the adjacent cells surrounding node $M$, the details are introduced in Section \ref{sec:4.1-density_gradient}.

\vspace{2mm}

    \item Divide the region $\Omega$ into left and right subregions ($\Omega^{-}$ and $\Omega^{+}$) using the line $L$.

    The line $L$ passes through node $M$ along the tangential vector $\bm{\tau}$, where the side pointed to by the normal vector $\mathbf{n}$ is defined as the right subregion $\Omega^{+}$, and the opposite side as the left subregion $\Omega^{-}$ (as depicted in Fig.~\ref{fig:4.1-shock_tangent_partitioning}). Each adjacent cell $I_m$ ($m=1, \dots, N_r$) is partitioned by the line $L$ into sub-polygons $I_m^{\pm} = I_m \cap \Omega^{\pm}$, and its corresponding interior angle $\alpha_m^{\pm}$ subtended at node $M$ is evaluated. These partitioned angles strictly satisfy the geometric compatibility conditions $\alpha_m^+ + \alpha_m^- = \alpha_m$ and $\sum_{m=1}^{N_r} (\alpha_m^+ + \alpha_m^-) = 2\pi$. The detailed 1D relative polar angle scanning and interval intersection algorithm is provided in Appendix~\ref{app:A-relative_polar_angle_scanning}.
    
\vspace{2mm}

    \item  Evaluate the average value of $\mathbf{W}=(\rho,p,\mathbf{u})^{T}$ over $\Omega^{-}$ and $\Omega^{+}$.

    Here we use the angle weighting method to evaluate the average value of $\mathbf{W}$ over $\Omega^{-}$ and $\Omega^{+}$, which is given as
    \begin{equation*}
       \mathbf{W}^{\pm}=\dfrac{\sum\limits_{m=1}^{N_r} \mathbf{W}_m \alpha_m^{\pm}}{\sum\limits_{m=1}^{N_r} \alpha_m^{\pm}}. \quad
    \end{equation*}
    where $\mathbf{W}_m = (\rho_m, p_m, \mathbf{u}_m)^T$ denotes the physical state of cell $I_m$ at the target node $M(x_M, y_M)$ - taken as the cell-averaged value in the first-order scheme, and obtained via linear polynomial reconstruction in the second-order scheme.

\vspace{2mm}

    \item Project the velocity vector $\mathbf{u}^{\pm}$ onto the normal and tangential directions:
    \begin{equation*}
      w_t^{\pm} = \mathbf{u}^{\pm} \cdot \bm{\tau}, \  w_n^{\pm} = \mathbf{u}^{\pm} \cdot \mathbf{n}.
    \end{equation*}

\vspace{2mm}

    \item Compute the nodal normal velocity, $w_n$, along the discontinuity using the HLLC approximate Riemann solver, and the tangential velocities, $w_t$:
    \begin{equation*}
        w_n=\frac{\rho^{+} w_n^{+} (S^{+} - w_n^{+}) - \rho^{-} w_n^{-}(S^{-} - w_n^{-}) + p^{-} - p^{+}}{\rho^{+} (S^{+} - w_n^{+}) - \rho^{-} (S^{-} - w_n^{-})},
    \end{equation*}
    where $S^{-} = \min{(w_n^{-} - c^{-}, w_n^{+} - c^{+})}$ and $S^{+} = \max{(w_n^{-} + c^{-}, w_n^{+} + c^{+})}$,
    \begin{equation*}
        w_t=\frac{1}{2}\left(w_t^{-}+w_t^{+}\right).
    \end{equation*}

\vspace{2mm}

    \item Obtain the quasi-one-dimensional node moving speed:
    \begin{equation}\label{eq:4.2-nodal_velocity_M}
    u_{i,j}^{1D}=w_n n_x - w_t n_y, \quad v_{i,j}^{1D}=w_n n_y + w_t n_x.
    \end{equation}

\vspace{2mm}

    \item Evaluate the arithmetic-mean node moving speed, $\left(u_{i,j}^{\mathrm{mean}},v_{i,j}^{\mathrm{mean}}\right)$, based on the traditional arithmetic mean method \cite{cheng2007high, cheng2014positivity}:

\vspace{2mm}

    \item Evaluate the non-linear adaptive weight $w_{i,j} \in [0, 1]$:
    \begin{equation*}
    w_{i,j} = \max\left(w_f^x, w_f^y\right),
    \end{equation*}
where
    \begin{equation*}
        w_f^x = \frac{\left|\delta_+^x \rho_{i,j} - \delta_-^x \rho_{i,j}\right|}{\left|\delta_+^x \rho_{i,j}\right| + \left|\delta_-^x \rho_{i,j}\right| + \varepsilon}, \quad w_f^y = \frac{\left|\delta_+^y \rho_{i,j} - \delta_-^y \rho_{i,j}\right|}{\left|\delta_+^y \rho_{i,j}\right| + \left|\delta_-^y \rho_{i,j}\right| + \varepsilon}.
    \end{equation*}
    Here $w_f^x$ and $w_f^y$ denote the dimensionless shock detectors along the $x$- and $y$-directions, respectively;
    $\delta_{\pm}^x \rho_{i,j}=\frac{\pm(\rho_{i\pm 1,j} - \rho_{i,j})}{(h_{i\pm 1,j} + h_{i,j})}$, and $\delta_{\pm}^y \rho_{i,j}=\frac{\pm(\rho_{i,j\pm 1} - \rho_{i,j})}{\left(h_{i,j\pm 1} + h_{i,j}\right)}$;
    $ h_{i\pm k,j\pm l}$ represents the characteristic length of cell $I_{i\pm k,j\pm l}$, where $k=0,1$ and $l=0,1$. In this paper, $h_{i\pm k,j\pm l}=\sqrt{A_{i\pm k,j\pm l}}$. $\rho_{i\pm k,j\pm l}$ where $k=0,1$ and $l=0,1$ is the nodal density value at $(x_{i\pm k,j\pm l},y_{i\pm k,j\pm l})$, obtained
    as described in
     Section~\ref{sec:4.1-density_gradient}); $\varepsilon = 10^{-8}$ is a small positive parameter to prevent division by zero.

\vspace{2mm}

      This adaptive weighting mechanism ensures a smooth transition between smooth regions and strong discontinuities. In smooth flow regions where the density varies mildly, the second-order difference is negligible compared with the first-order differences, driving $w_{i,j} \to 0$;
        the scheme thereby reverts to the classic arithmetic mean method, avoiding the numerical disturbances caused by enforcing a normal direction in weak-gradient regions. Across strong discontinuities such as detonation fronts, the monotonic density jump renders the numerator and denominator of comparable magnitudes, driving $w_{i,j} \to 1$ so as to adaptively switch to the quasi-1D Riemann velocity and suppress non-physical pressure overshoots.

\vspace{2mm}

    \item Compute the final moving speed:

    \begin{equation}\label{eq:4.3-blended_nodal_velocity}
    u_{i,j}^{\mathrm{final}} = w_{i,j} u_{i,j}^{1D} + (1 - w_{i,j}) u_{i,j}^{\mathrm{mean}}, \quad
    v_{i,j}^{\mathrm{final}} = w_{i,j} v_{i,j}^{1D} + (1 - w_{i,j}) v_{i,j}^{\mathrm{mean}}.
    \end{equation}
\end{enumerate}

In what follows, we focus on the mathematical derivation and implementation of the least-squares formulation for the nodal density gradient in the first step of the algorithm.

\subsection{Calculation of Physical Quantity Gradient}\label{sec:4.1-density_gradient}

\begin{figure}
\centering
\includegraphics[width=0.4\textwidth]{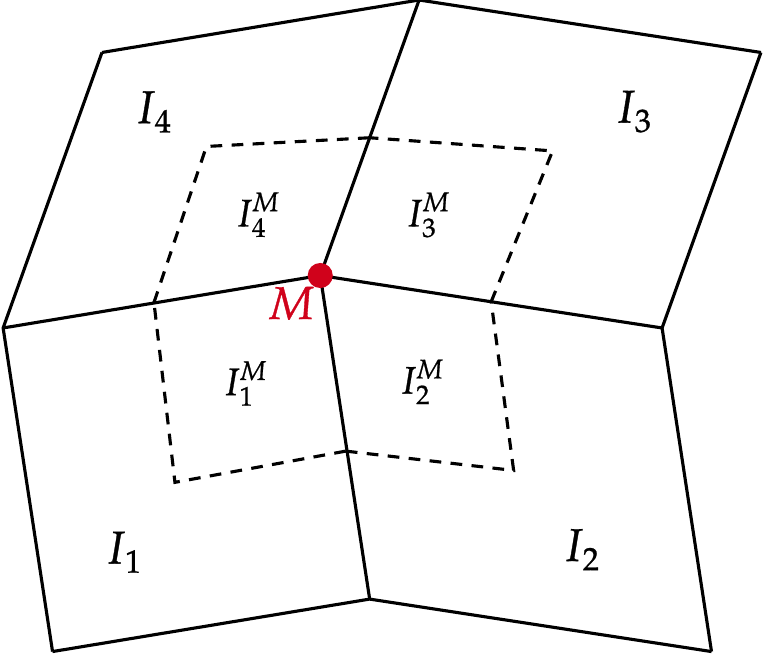}
\caption{Vertex $M$ and surrounding connected cells and subcells}
\label{fig:4.2-vertex_M_connected_subcells}
\end{figure}

To accurately determine the gradient vector of the physical variables at the vertex $M(x_M, y_M)$, we consider the local region $\Omega$ consisting of the $N_r$ computational cells $I_m$ ($m=1, \dots, N_r$) surrounding node $M$.
For 2D quadrilateral structured meshes, by populating ghost cells outside the computational boundaries, the number of surrounding cells strictly satisfies $N_r=4$ for all vertices (including boundary nodes), corresponding to the four adjacent cells $I_1, I_2, I_3, I_4$ arranged in counterclockwise order (the topological structure is illustrated in Fig.~\ref{fig:4.2-vertex_M_connected_subcells}).

Assume that a physical variable (taken as the density $\rho$ in this study) satisfies the following second-order linear distribution in the local neighborhood of vertex $M$:
\begin{equation}\label{eq:4.4-linear_distribution}
    \rho(x, y) = \rho_M + \nabla \rho \cdot (\mathbf{x} - \mathbf{x}_M) = \rho_M + \frac{\partial \rho}{\partial x}(x - x_M) + \frac{\partial \rho}{\partial y}(y - y_M),
\end{equation}
where $\rho_M$ and the gradient vector $\nabla \rho = \left(\frac{\partial \rho}{\partial x}, \frac{\partial \rho}{\partial y}\right)^T$ are undetermined coefficients. As depicted in Fig.~\ref{fig:4.2-vertex_M_connected_subcells}, each cell $I_m$ ($m=1, \dots, N_r$) contains a quadrilateral subcell 
around  the target vertex $M$, denoted by $I_m^M$.

To evaluate these undetermined coefficients ($\rho_M$, $\nabla \rho$), the least-squares method is used, which means
the area integral averages of the linear distribution function $\rho(x, y)$ \eqref{eq:4.4-linear_distribution} over these $N_r$ subcells $I_m^M$ best approximate the known subcell-averaged values $\bar{\rho}_m^M$ \eqref{eq:3.7-SA_average}, leading to the following least-squares objective functional:
\begin{equation}\label{eq:4.5-LS Objective Functional}
    F(\rho_M, \rho_x, \rho_y) = \sum_{m=1}^{N_r} \left[ \frac{1}{A_m^M} \iint_{I_m^M} \rho(x, y) \, \mathrm{d}x\mathrm{d}y - \bar{\rho}_m^M \right]^2,
\end{equation}
where $A_m^M$ is the area of subcell $I_m^M$, and $\bar{\rho}_m^M$ denotes its subcell-averaged density. For the first-order scheme, $\bar{\rho}_m^M=\bar{\rho}_m$; for the second-order scheme,  $\bar{\rho}_m^M=\bar{\rho}_m + (x_c^m - x_c)\left(\frac{\partial \rho}{\partial x}\right)_{m} + (y_c^m - y_c)\left(\frac{\partial \rho}{\partial y}\right)_{m}$, where $(x_c,y_c)$ and $(x_c^m, y_c^m)$ are the centroids of $I_m$ and $I_m^M$, respectively. The evaluation of $\frac{\partial \rho}{\partial x}$ and $\frac{\partial \rho}{\partial y}$ is introduced in Section~\ref{sec:3.3-2nd_scheme}.

From \eqref{eq:4.4-linear_distribution}, the area integral average of $I_m^M$ can be evaluated as:
\begin{equation}\label{eq:4.6-subcell_integral_average}
    \frac{1}{A_m^M} \iint_{I_m^M} \rho(x, y) \, \mathrm{d}x\mathrm{d}y = \rho_M + (x_c^m - x_M) \frac{\partial \rho}{\partial x} + (y_c^m - y_M) \frac{\partial \rho}{\partial y}.
\end{equation}

For quadrilateral subcells of arbitrary shape, the geometric area $A_m^M$ and centroid coordinates $(x_c^m, y_c^m)$ can be accurately computed by converting the area integrals into line integrals along the subcell boundary $\partial I_m^M$ via Green's theorem. Defining the relative centroid displacements and the right-hand side term:
\begin{equation*}
    {\Delta x_c^m = x_c^m - x_M, \quad \Delta y_c^m = y_c^m - y_M, \quad b_m = \bar{\rho}_m^M},
\end{equation*}
the least-squares objective function\eqref{eq:4.5-LS Objective Functional} is simplified to:
\begin{equation}
    F(\rho_M, \rho_x, \rho_y) = {\sum_{m=1}^{N_r} \left[ \rho_M + \Delta x_c^m \rho_x + \Delta y_c^m \rho_y - b_m \right]^2}.
\end{equation}
Differentiating $F$ with respect to the unknown parameters $\rho_M, \rho_x$, and $\rho_y$ and setting the derivatives to zero yields the normal equations:
\begin{align*}
    \frac{\partial F}{\partial \rho_M} &= {2 \sum_{m=1}^{N_r} \left[ \rho_M + \Delta x_c^m \rho_x + \Delta y_c^m \rho_y - b_m \right] = 0}, \\
    \frac{\partial F}{\partial \rho_x} &= {2 \sum_{m=1}^{N_r} \left[ \rho_M + \Delta x_c^m \rho_x + \Delta y_c^m \rho_y - b_m \right] \Delta x_c^m = 0}, \\
    \frac{\partial F}{\partial \rho_y} &= {2 \sum_{m=1}^{N_r} \left[ \rho_M + \Delta x_c^m \rho_x + \Delta y_c^m \rho_y - b_m \right] \Delta y_c^m = 0}.
\end{align*}

The above system can be rewritten as
\begin{equation}\label{eq:4.8-gradient_linear_system}
\begin{bmatrix}
{N_r} & S_x & S_y \\
S_x & S_{xx} & S_{xy} \\
S_y & S_{xy} & S_{yy}
\end{bmatrix}
\begin{bmatrix}
\rho_M \\
\rho_x \\
\rho_y
\end{bmatrix}
=
\begin{bmatrix}
S_b \\
S_{xb} \\
S_{yb}
\end{bmatrix},
\end{equation}
where
\begin{equation*}
\begin{aligned}
    S_x &= {\sum_{m=1}^{N_r} \Delta x_c^m}, & S_y &= {\sum_{m=1}^{N_r} \Delta y_c^m}, \\
    S_{xx} &= {\sum_{m=1}^{N_r} (\Delta x_c^m)^2}, & S_{xy} &= {\sum_{m=1}^{N_r} \Delta x_c^m \Delta y_c^m}, & S_{yy} &= {\sum_{m=1}^{N_r} (\Delta y_c^m)^2},
\end{aligned}
\end{equation*}
and
\begin{equation*}
    \mathbf{S}_b = {\sum_{m=1}^{N_r} b_m}, \quad S_{xb} = {\sum_{m=1}^{N_r} \Delta x_c^m b_m}, \quad S_{yb} = {\sum_{m=1}^{N_r} \Delta y_c^m b_m}.
\end{equation*}

For the two-dimensional quadrilateral meshes considered in this work, setting $N_r=4$, this $3 \times 3$ linear algebraic system can be solved directly to evaluate both the fitted density $\rho_M$ at vertex $M$ (employed in the shock detector in Step 8 and the density gradient vector $\nabla \rho = \left(\frac{\partial \rho}{\partial x}, \frac{\partial \rho}{\partial y}\right)^T$ (used to determine the unit normal vector $\mathbf{n}$ in Step 1 simultaneously.

\section{Time step} \label{sec:5-timestep}
For the first- and second-order schemes, the time step $\Delta t^n$ is determined by the hydrodynamic CFL condition:
\begin{equation}\label{eq:5.1-timestep}
    \Delta t^n = \mathrm{CFL} \cdot \min_{i,j} \left( \frac{\Delta l_{i,j}}{c_{i,j} + \|\mathbf{u}_{i,j}\|} \right),
\end{equation}
where $\mathrm{CFL}$ is the Courant number, set to $0.4$ in this work; $\|\mathbf{u}_{i,j}\| = \sqrt{u_{i,j}^2 + v_{i,j}^2}$ is the magnitude of the fluid velocity; $c_{i,j}$ denotes the local sound speed evaluated from the corresponding equation of state (i.e., the ideal-gas EOS or the mixture EOS for condensed explosives); and $\Delta l_{i,j}$ represents the characteristic length of the quadrilateral cell, defined as the ratio of the cell area to the cell perimeter:
\begin{equation*}\label{eq:5.2-characteristic_length}
    \Delta l_{i,j} = \frac{A_{i,j}}{\sum_{m=1}^4 l_{i,j}^m}.
\end{equation*}

\section{Numerical Tests}\label{sec:6-Numerical tests}

In this section, a set of two-dimensional test problems involving strong discontinuities is simulated to evaluate the performance of the proposed nodal velocity algorithm, covering both classical ideal-gas shock/blast wave benchmarks and condensed high explosive (CHE) detonation problems as representative extreme reactive applications.

To clearly present the computational results, a unified naming convention is adopted for the legends throughout this section. Taking ``New\_1st\_1000'' as an example, the prefix ``New'' denotes the proposed hybridized nodal velocity algorithm; the prefix ``LS'' denotes the acoustic-impedance-weighted least-squares projection method \cite{Benson1992}; the middle identifier ``1st'' or ``2nd'' specifies both the spatial and temporal order of accuracy; and the numerical suffix (e.g., 1000, 2000) indicates the mesh resolution in the $x$-direction.

\subsection{Ideal Gas Equation of State Tests}
We first evaluate the proposed nodal velocity algorithm on two classical benchmark problems governed by the ideal-gas equation of state---namely, the Saltzman shock-tube problem on skewed meshes and the cylindrical Sedov blast wave problem. These test cases verify the algorithm's shock-capturing accuracy, symmetry preservation, and robustness under strong shock discontinuities and severe mesh distortions.

\subsubsection{Saltzman Problem}
\begin{figure}
    \centering
    \includegraphics[width=0.8\textwidth]{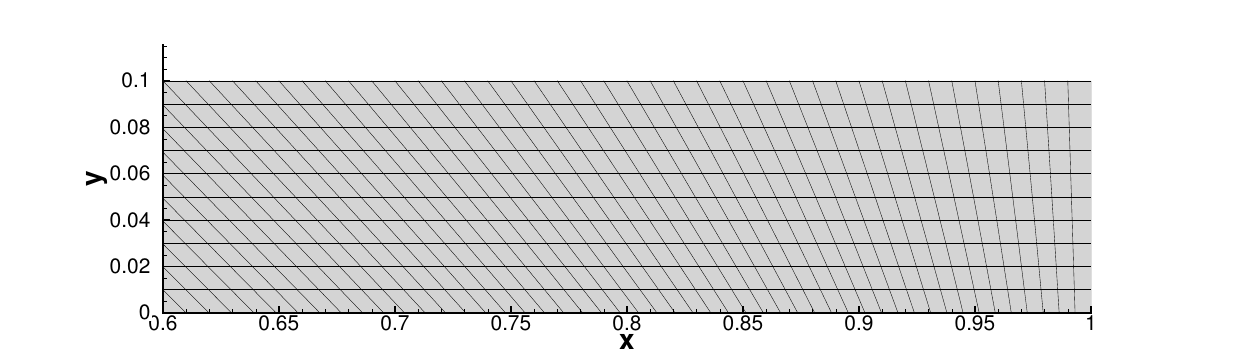}
    \caption{Initial mesh of the Saltzman problem}
    \label{fig:6.1-saltzman_initial_mesh}
\end{figure}

The Saltzman problem \cite{Dukowicz1992} is a classical benchmark used to verify the robustness of Lagrangian schemes when the grid is misaligned with the fluid flow (shock) direction. The computational domain is a rectangular box 
with its left boundary acting as|
a piston that moves inward at a constant velocity of $1.0$. The initial mesh is given as
\[
x(i, j)=(i-1) \Delta x+(11-j) \sin (0.01 \pi(i-1)) \Delta y, \quad y(i, j)=(j-1) \Delta y,
\]
where $\Delta x=\frac{1}{N_x}$, $\Delta y=\frac{1}{10N_y}$, $N_x$ and $N_y$ denotes the number of cells in $x-$ and $y-$ directions, respectively. As shown in Fig.~\ref{fig:6.1-saltzman_initial_mesh}, the initial grid ($N_x=100$ and $N_y=10$) is intentionally skewed, thereby providing a highly challenging test environment for Lagrangian schemes. An ideal gas with $\gamma=5 / 3$ is considered. The initial state is a quiescent gas with density $\rho=1$ and specific internal energy $e=10^{-4}$. Reflecting boundary conditions are imposed on the right, top, and bottom boundaries. To maintain stability during the early stage, the Courant number $\lambda$ is initially set to $0.01$ and then returned to the standard value of $0.5$ after $t=0.01$. The analytical post-shock density for this problem is $4.0$, and the shock speed is $1.333$.

\begin{figure}
     \centering
         \includegraphics[width=0.8\textwidth]{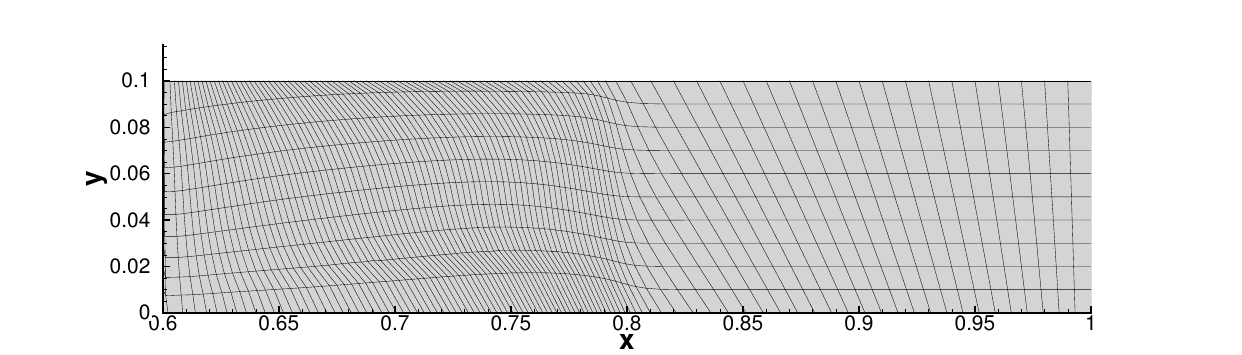}
         \includegraphics[width=0.8\textwidth]{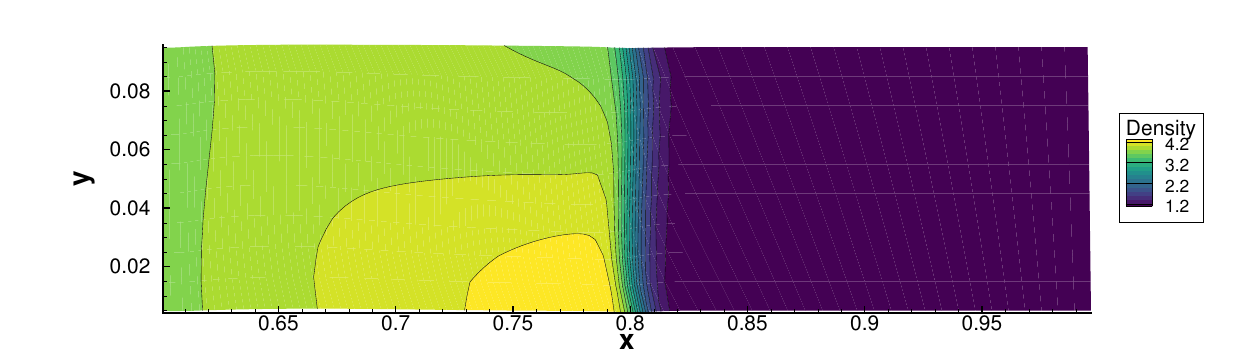}
         \includegraphics[width=0.8\textwidth]{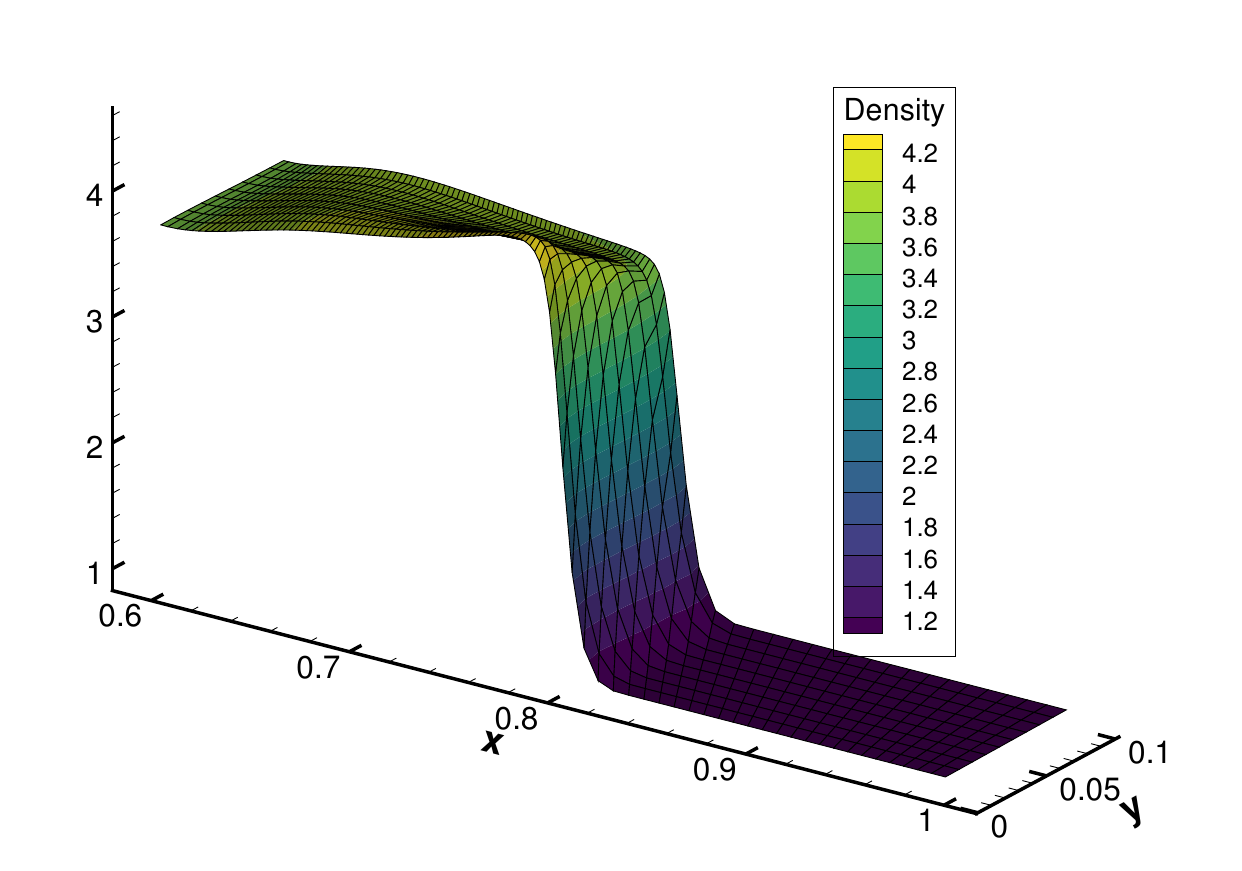}
    \caption{First-order numerical results for the Saltzman problem at $t=0.6$ with $100 \times 10$ cells. Top: mesh; middle: density contour lines; bottom: 3D density surface.}
    \label{fig:6.2-saltzman_first_order}
\end{figure}

\begin{figure}
    \centering
         \includegraphics[width=0.8\textwidth]{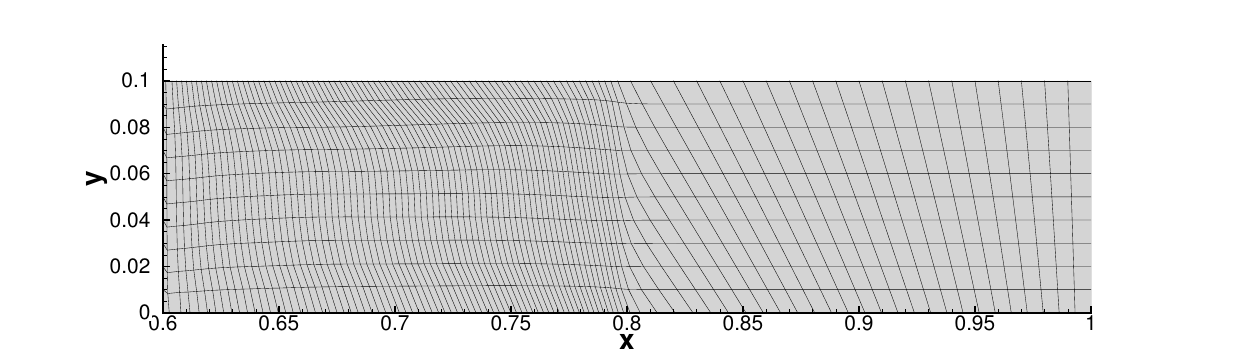}
         \includegraphics[width=0.8\textwidth]{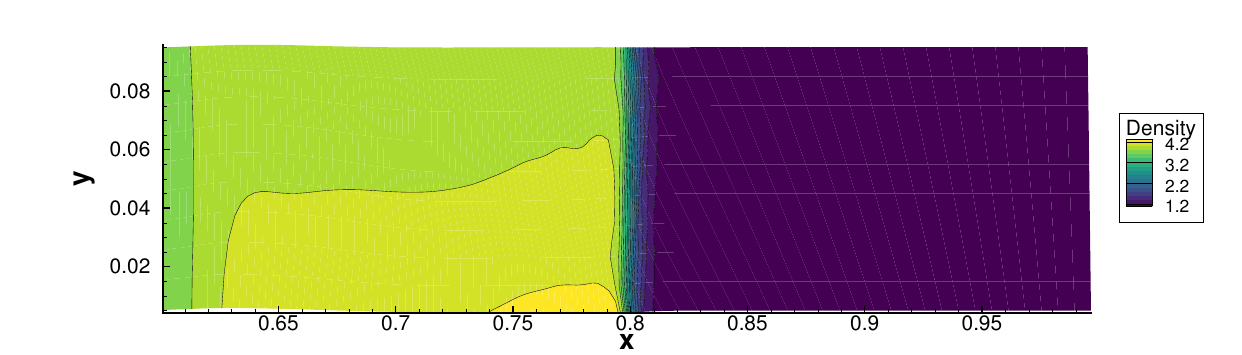}
         \includegraphics[width=0.8\textwidth]{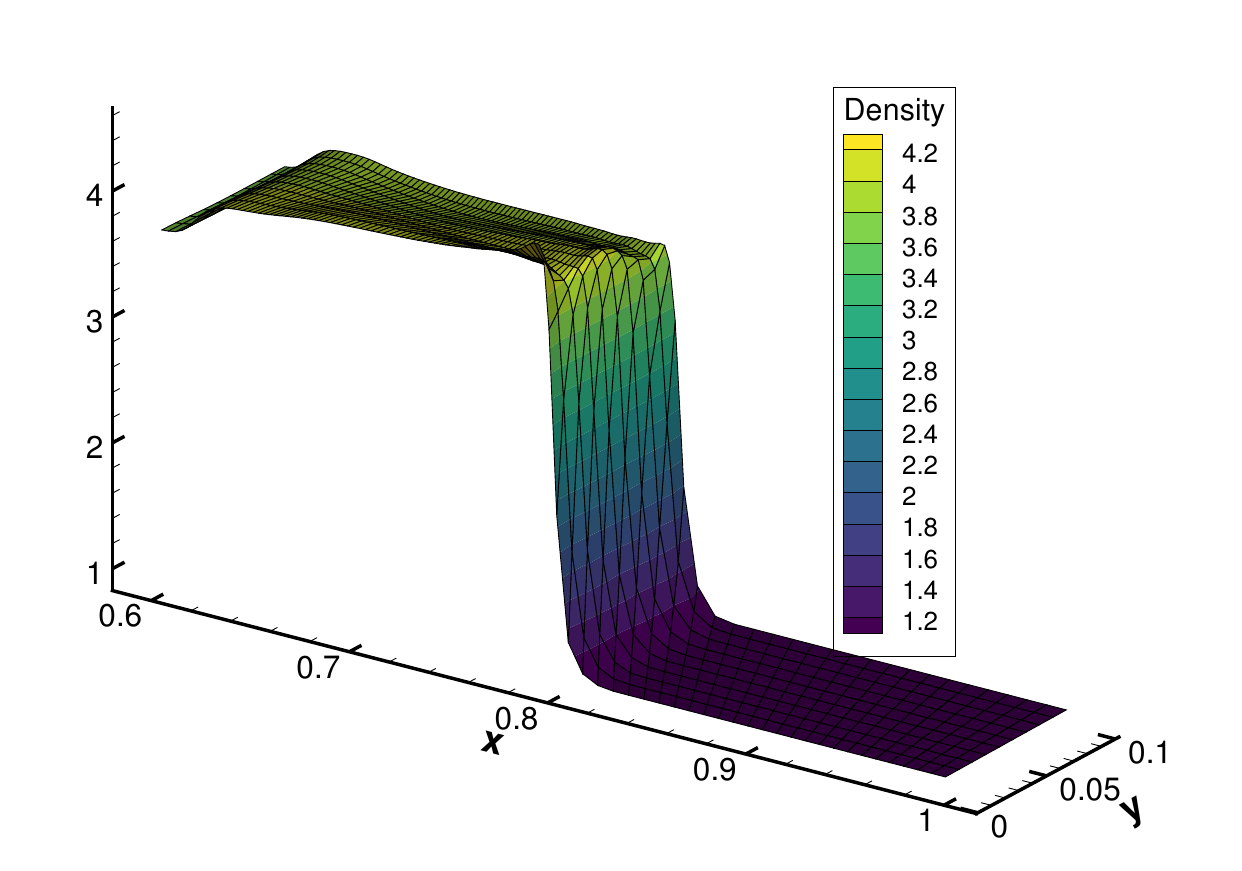}
    \caption{Second-order numerical results for the Saltzman problem at $t=0.6$ with $100 \times 10$ cells. Top: mesh; middle: density contour lines; bottom: 3D density surface.}
    \label{fig:6.3-saltzman_second_order}
\end{figure}

Fig.~\ref{fig:6.2-saltzman_first_order} and Fig.~\ref{fig:6.3-saltzman_second_order} present the purely Lagrangian numerical results at $t=0.6$ (at which time the analytical shock position is expected to be at $x=0.8$). It can be observed that, except for slight perturbations near the top and bottom walls caused by the reflecting boundary conditions, the proposed nodal velocity algorithm combined with the high-order scheme preserves the one-dimensional symmetry well. Furthermore, compared 
with
 the first-order scheme, the second-order scheme provides a much sharper shock resolution and effectively suppresses non-physical oscillations 
 induced by grid misalignment, 
  exhibiting
  excellent agreement with benchmark results in the literature.

Table~\ref{tab:6.1-saltzman_density_error} summarizes the $L_1$ errors and convergence orders of the density $\rho$ for the arithmetic mean method, the least-squares projection method (LS), and the proposed algorithm under different mesh resolutions. The data indicate that as the grid is refined, the $L_1$ errors of all three methods decrease monotonically, and that the second-order scheme achieves significantly higher accuracy than the first-order scheme. The errors of the least-squares method are overall larger, 
  whereas
  the proposed algorithm demonstrates high accuracy comparable to that of the arithmetic mean method, achieving a convergence rate of $0.97$ on fine grids with the second-order scheme (close to the theoretical upper limit of $1.0$ for discontinuous flows). This quantitatively confirms that the proposed nodal velocity algorithm exhibits reliable numerical convergence and high accuracy on severely distorted meshes.

\begin{table}
  \centering
  \small
  \caption{Comparison of the $L_1$ errors and convergence orders of density for the three nodal velocity algorithms in the Saltzman problem.}
  \label{tab:6.1-saltzman_density_error}
  \setlength{\tabcolsep}{4.2pt}
  \begin{tabular}{cccccccc}
    \toprule
    \multirow{2}{*}{Order} & \multirow{2}{*}{$N_x \times N_y$} & \multicolumn{2}{c}{Arithmetic Mean} & \multicolumn{2}{c}{Least-Squares (LS)} & \multicolumn{2}{c}{New Nodal Velocity Algorithm} \\
    \cmidrule(lr){3-4} \cmidrule(lr){5-6} \cmidrule(lr){7-8}
    &  & $L_1$ Error & Order & $L_1$ Error & Order & $L_1$ Error & Order \\
    \midrule
    \multirow{3}{*}{1st}
    & $100 \times 10$ & $7.910 \times 10^{-2}$ & --   & $1.301 \times 10^{-1}$ & --   & $8.530 \times 10^{-2}$ & --   \\
    & $200 \times 20$ & $4.534 \times 10^{-2}$ & 0.80 & $8.380 \times 10^{-2}$ & 0.63 & $4.681 \times 10^{-2}$ & 0.87 \\
    & $400 \times 40$ & $2.552 \times 10^{-2}$ & 0.83 & $4.841 \times 10^{-2}$ & 0.79 & $2.642 \times 10^{-2}$ & 0.83 \\
    \midrule
    \multirow{3}{*}{2nd}
    & $100 \times 10$ & $4.666 \times 10^{-2}$ & --   & $9.773 \times 10^{-2}$ & --   & $4.743 \times 10^{-2}$ & --   \\
    & $200 \times 20$ & $2.623 \times 10^{-2}$ & 0.83 & $5.051 \times 10^{-2}$ & 0.95 & $2.566 \times 10^{-2}$ & 0.89 \\
    & $400 \times 40$ & $1.378 \times 10^{-2}$ & 0.93 & $2.601 \times 10^{-2}$ & 0.96 & $1.313 \times 10^{-2}$ & 0.97 \\
    \bottomrule
  \end{tabular}
\end{table}

\subsubsection{Sedov Blast Wave Problem in Cartesian Coordinates}
The Sedov blast wave problem \cite{sedov1959similarity} is a classical two-dimensional benchmark for validating the performance of Lagrangian schemes under strong shock waves and extreme mesh deformations. It models the propagation of an intense cylindrical blast wave generated by an energy source deposited at a point in an ideal gas. The computational domain is chosen as a square of $[0, 1.1] \times [0, 1.1]$, discretized by an initially uniform $60 \times 60$ Cartesian mesh. Initially, the fluid is at rest (zero velocity) with a uniform density $\rho=1$. To initiate the blast wave, the specific internal energy of the cell at the origin is set to $182.09$, while that of all remaining cells is set to $0$. According to the analytical solution, at $t=1$, the blast shock reaches a radius of $r=1$ with a theoretical peak density of $6$.

\begin{figure}
    \centering
         \includegraphics[width=0.48\textwidth]{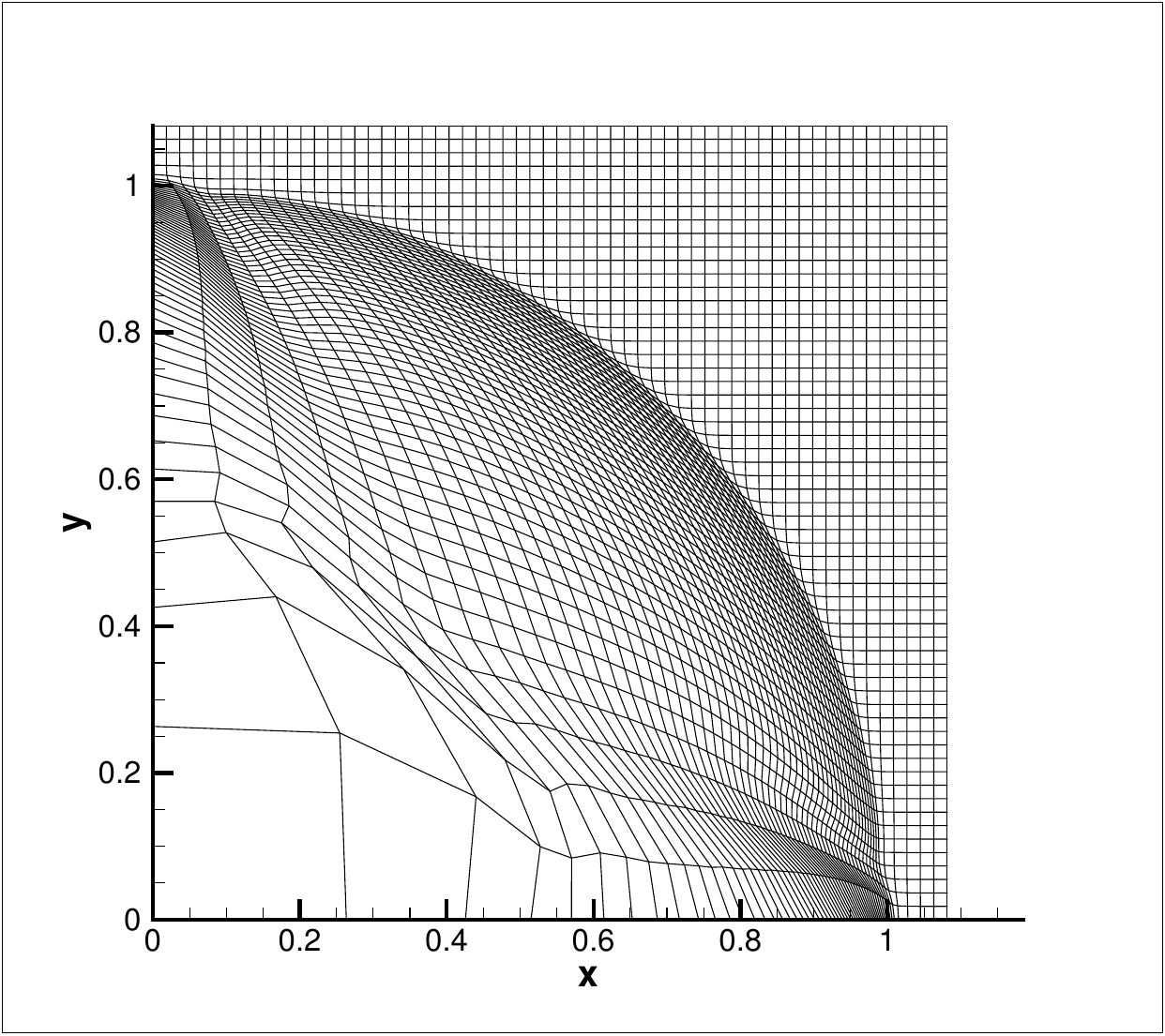}
         \includegraphics[width=0.48\textwidth]{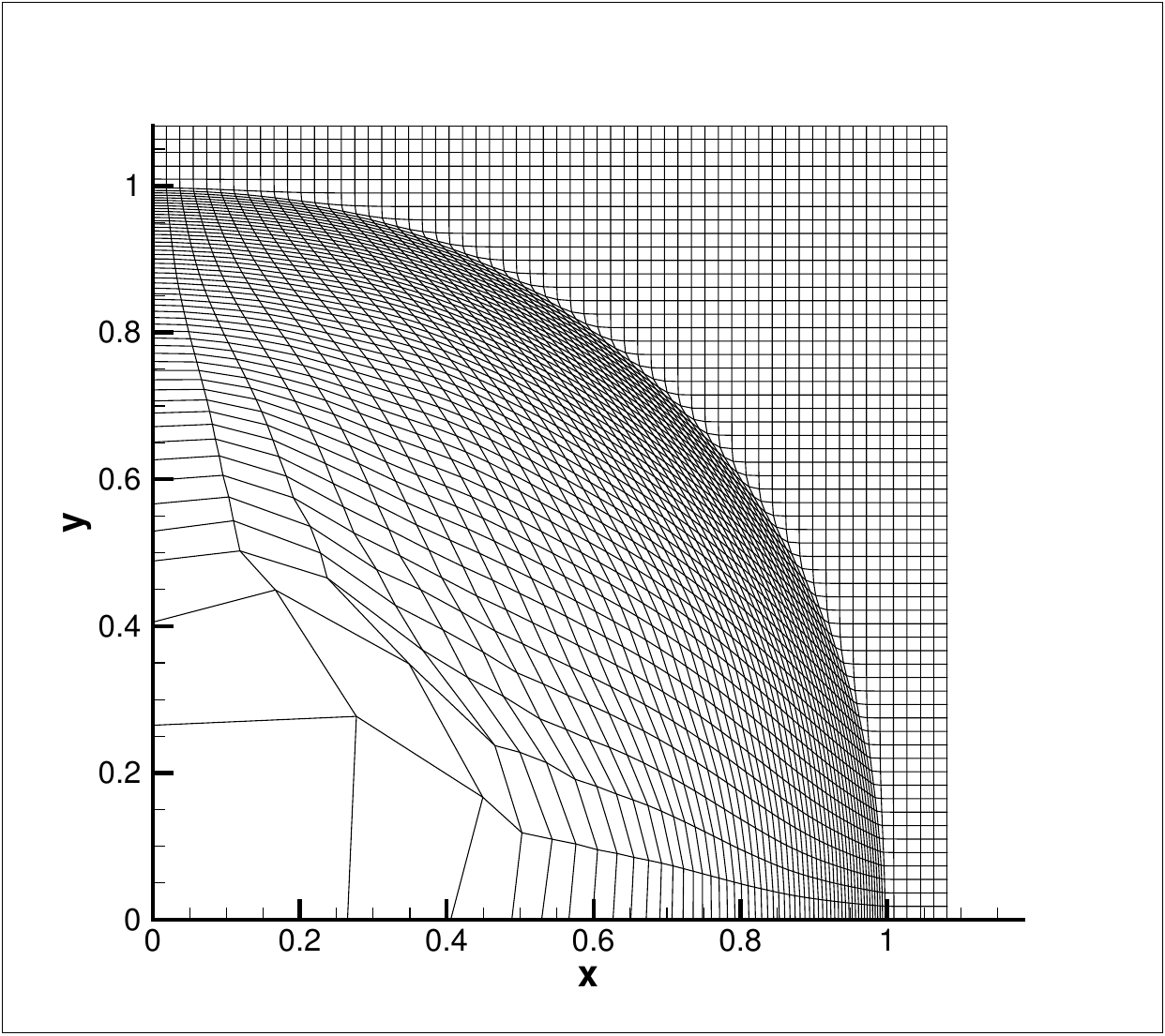}
         \includegraphics[width=0.48\textwidth]{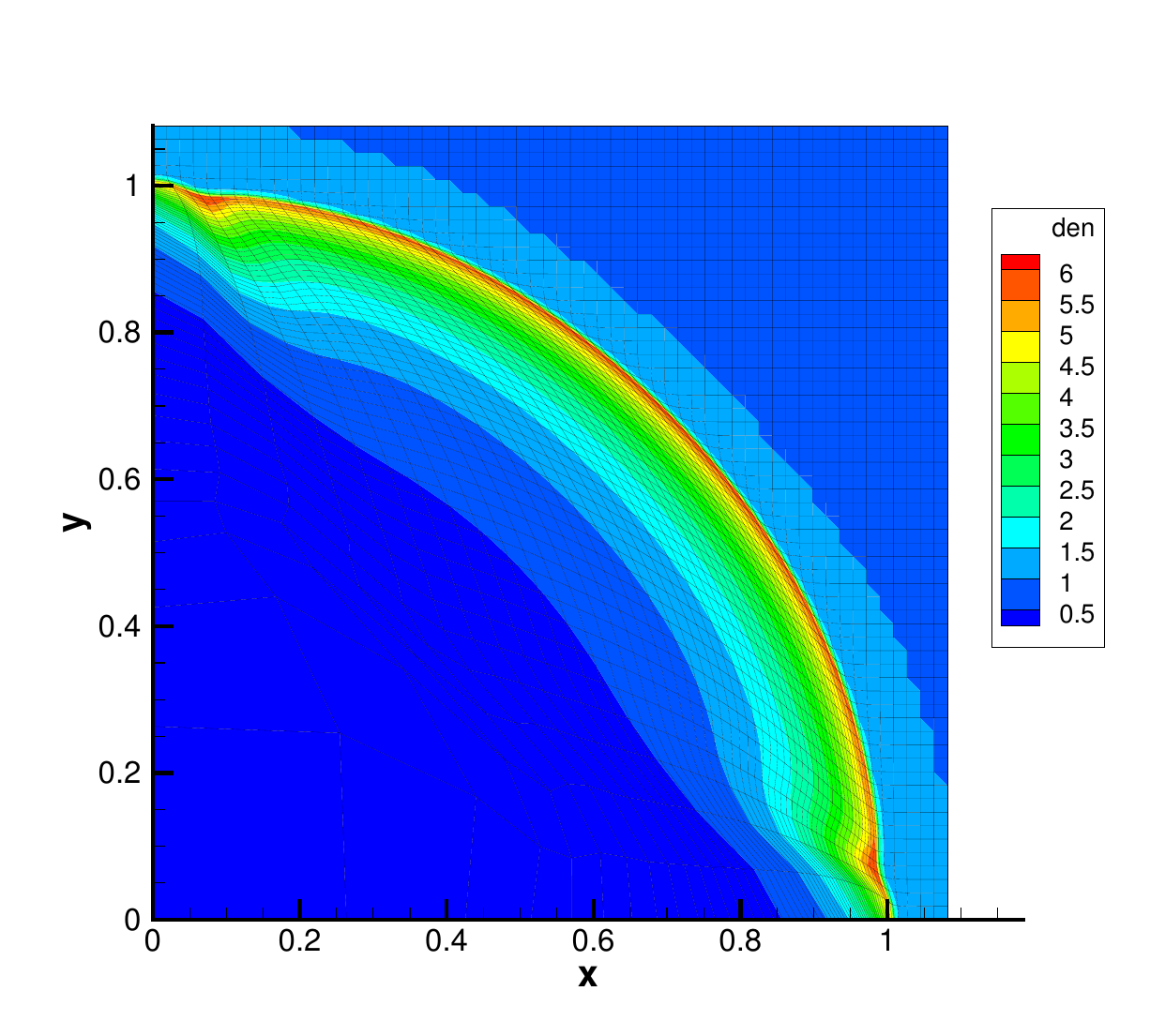}
         \includegraphics[width=0.48\textwidth]{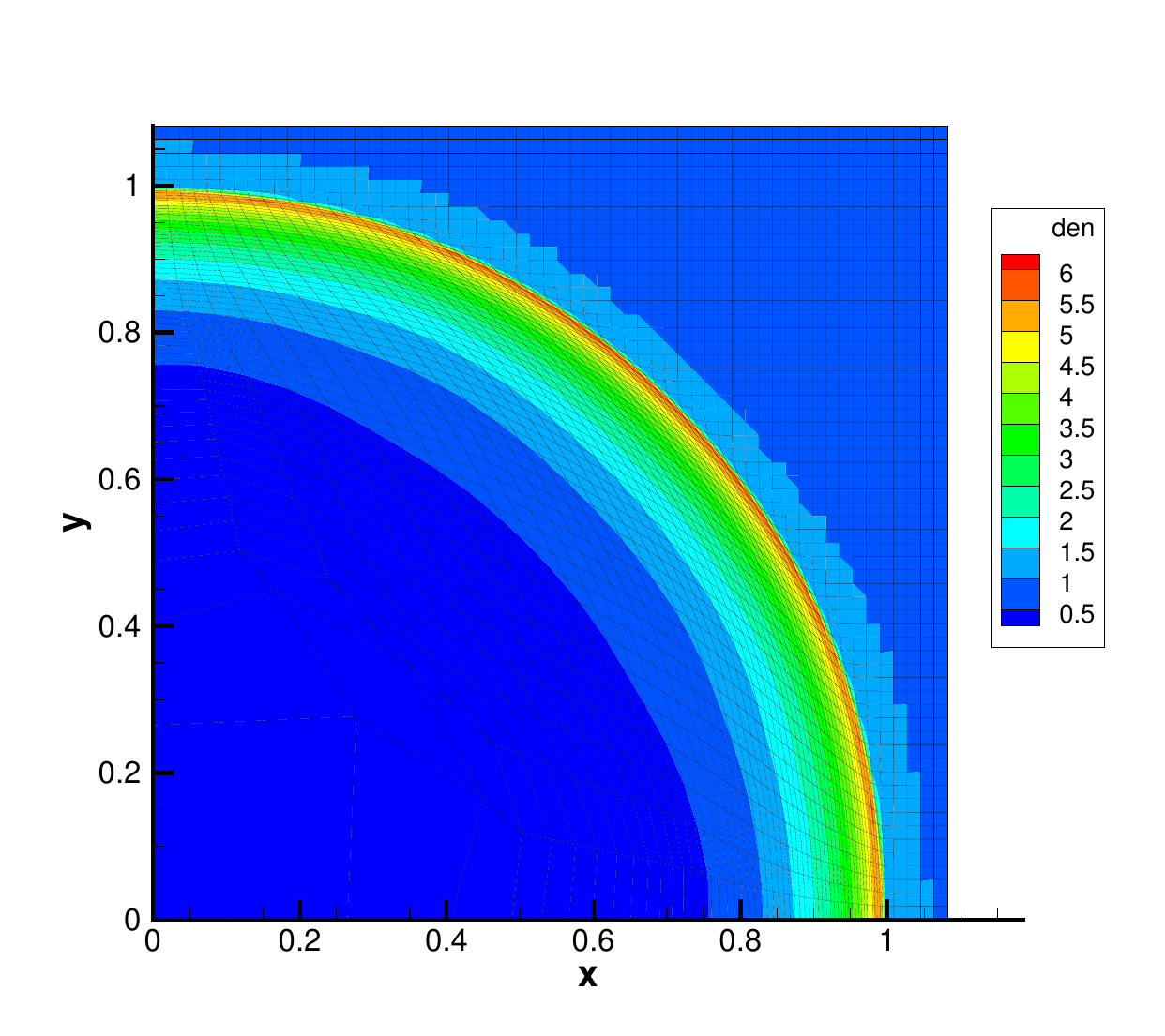}
         \includegraphics[width=0.48\textwidth]{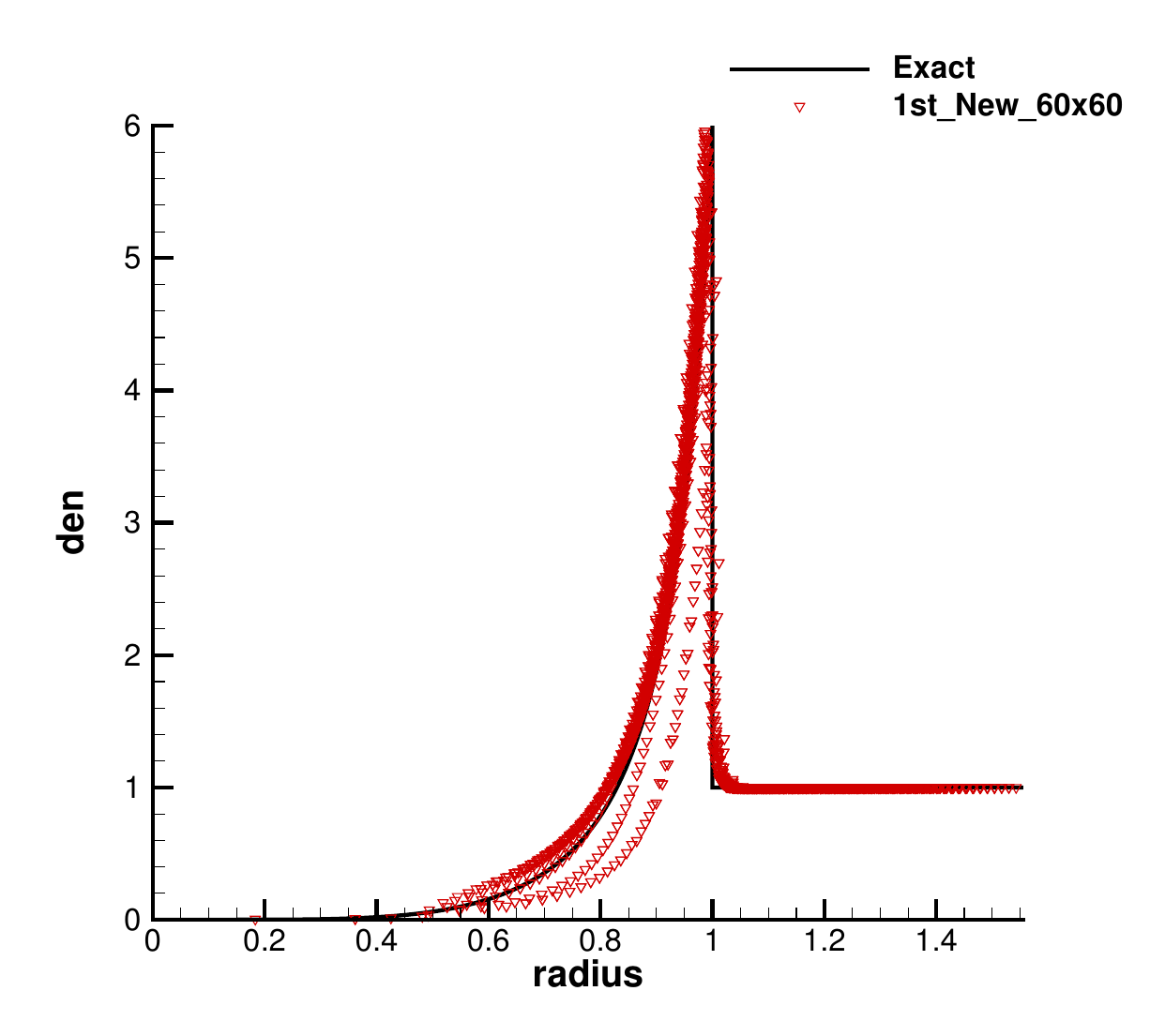}
         \includegraphics[width=0.48\textwidth]{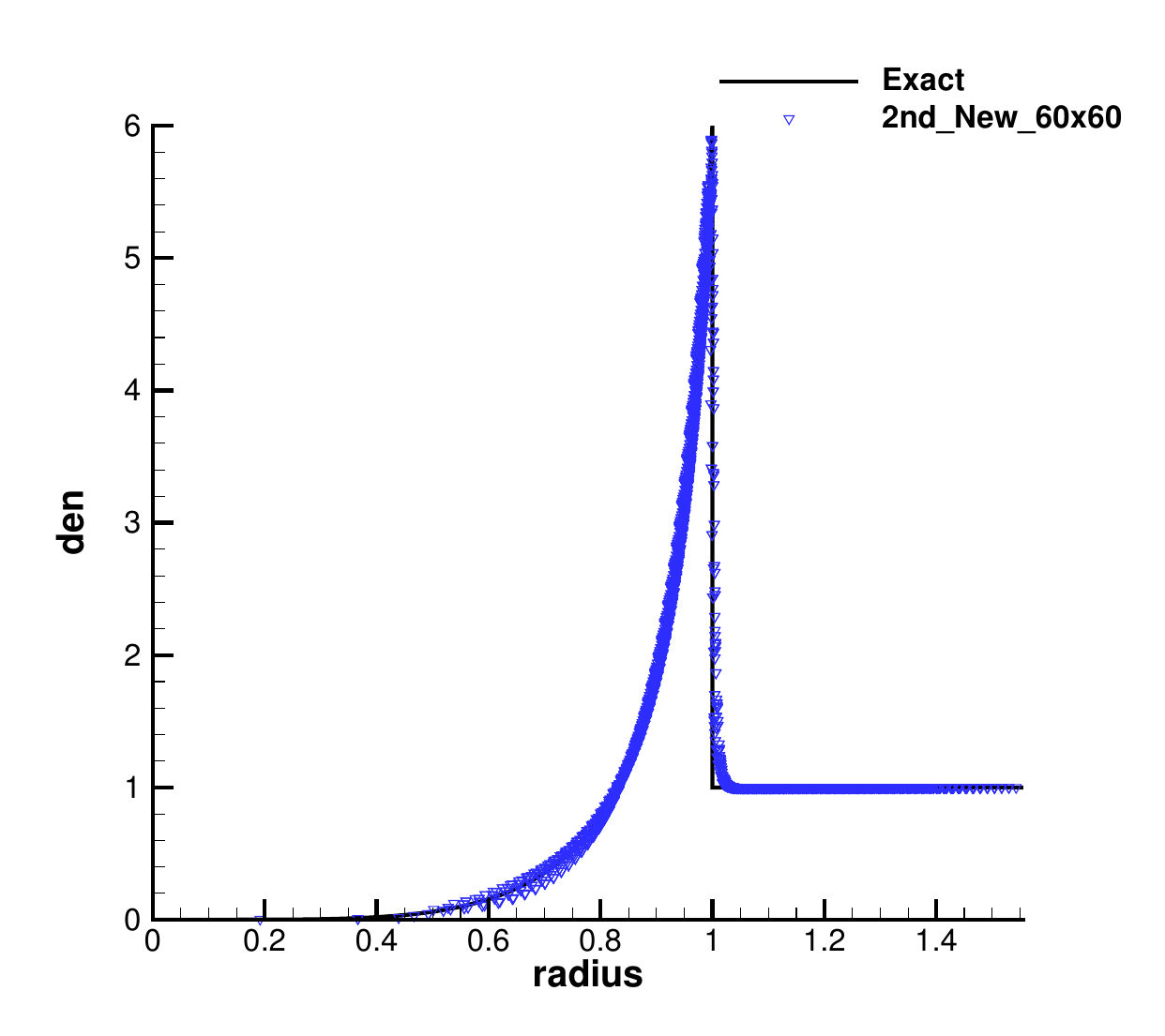}
    \caption{Numerical results for the Sedov problem at $t = 1$. Left column: first-order scheme; right column: second-order scheme; top row: mesh; middle row: 2D density contours; bottom row: density distribution versus radius.}
    \label{fig:6.4-sedov_t=1}
\end{figure}

Fig.~\ref{fig:6.4-sedov_t=1} compares the computational results of the first- and second-order schemes at $t=1$. As expected, the second-order scheme performs markedly better: under extreme radial expansion of the initial Cartesian mesh, 
it preserves high circular symmetry in both the mesh and the flow structures without spurious distortion, yields a sharper shock transition, and captures a peak density closer to the analytical value of $6$. This further confirms the effectiveness and robustness of the proposed nodal velocity algorithm in driving extremely deformed grids.

\subsection{Representative Strong-Discontinuity Applications: Condensed Explosive Detonations}

To further assess the performance of the proposed algorithm in extreme strong-discontinuity regimes characterized by steep chemical reaction zones and intense pressure gradients, we investigate three representative detonation problems for the condensed high explosive PBX-9502 governed by the mixture equation of state and the Lee-tarver reaction rate law. The parameters of the chemical reaction rate law and of the equation of state for this explosive are listed in Tables~\ref{tab:6.2-PBX9502_ignition_growth_parameters} and \ref{tab:6.3-PBX9502_EOS_parameters}, respectively.

\begin{table}
\centering
\caption{Parameters of the three-term chemical reaction rate law for the PBX-9502 explosive}
\label{tab:6.2-PBX9502_ignition_growth_parameters}
\begin{tabular}{|c|c|c|c|}
\hline
$a$ & $b$ & $c$ & $d$ \\
\hline
0.214 & 0.667 & 0.667 & 1.0 \\
\hline
\hline
$I_{ig} / \frac{1}{\mu\mathrm{s}}$ & $G_1 / \frac{(100\,\mathrm{GPa})^{-y_1}}{\mu\mathrm{s}}$ & $G_2 / \frac{(100\,\mathrm{GPa})^{-y_2}}{\mu\mathrm{s}}$ & $e$ \\
\hline
$4.0 \times 10^6$ & 1100.0 & 30.0 & 0.667 \\
\hline
\hline
$y_I$ & $y_1$ & $y_2$ & $g$ \\
\hline
7.0 & 2.0 & 1.0 & 0.667 \\
\hline
\hline
$f_{ig\ \max}$ & $f_{g1\ \max}$ & $f_{g2\ \max}$ & \\
\hline
0.025 & 0.8 & 0.8 & \\
\hline
\end{tabular}
\end{table}

\begin{table}
\centering
\caption{Equation of state parameters for the PBX-9502 explosive}
\label{tab:6.3-PBX9502_EOS_parameters}
\begin{tabular}{|c|c|c|c|c|c|c|}
\hline
$\rho_0$ & $\omega_s$ & $c_{v s}$ & $A_s(100\,\mathrm{GPa})$ & $B_s(100\,\mathrm{GPa})$ & $R_{1 s}$ & $R_{2 s}$ \\
\hline
1.895 & 0.8938 & $2.487 \times 10^{-5}$ & 632.07 & -0.04472 & 11.3 & 1.13 \\
\hline
\hline
-- & $\omega_g$ & $c_{vg}$ & $A_g(100\,\mathrm{GPa})$ & $B_g(100\,\mathrm{GPa})$ & $R_{1 g}$ & $R_{2 g}$ \\
\hline
-- & 0.5 & $1.0 \times 10^{-5}$ & 13.6177 & 0.7199 & 6.2 & 2.2 \\
\hline
\end{tabular}
\end{table}

\subsubsection{One-Dimensional Steady Detonation}
This test case is designed to assess the accuracy and stability of the proposed algorithm in simulating the propagation of a one-dimensional steady detonation wave. The initial conditions are given by:
\[
(\rho, T, \mathbf{v}, f)=\begin{cases}
\left(2.5165\,\frac{\mathrm{g}}{\mathrm{cm}^3}, 1527.53\,\mathrm{K}, (0.1894,0)\,\frac{\mathrm{cm}}{\mu\mathrm{s}}, 1\right), & \text{if } x \in[0,1\,\mathrm{cm}], \\
\left(1.895\,\frac{\mathrm{g}}{\mathrm{cm}^3}, 298.0\,\mathrm{K}, (0,0)\,\frac{\mathrm{cm}}{\mu\mathrm{s}}, 0\right), & \text{if } x \in(1\,\mathrm{cm}, 10\,\mathrm{cm}].
\end{cases}
\]
The computational domain is discretized using a uniform Cartesian mesh generated as:
\[
x_{i, j}=i \Delta, \quad y_{i, j}=j \Delta, \quad \Delta=\frac{10}{N_x}=\frac{0.08}{N_y},
\]
where $N_x$ and $N_y$ denote the number of cells in the $x$ and $y$ directions, respectively. A transmissive boundary condition is applied on the left boundary to simulate an infinite domain, whereas reflecting boundary conditions are imposed on the remaining three boundaries to maintain one-dimensional flow characteristics.

\begin{figure}
    \centering
         \includegraphics[width=0.48\textwidth]{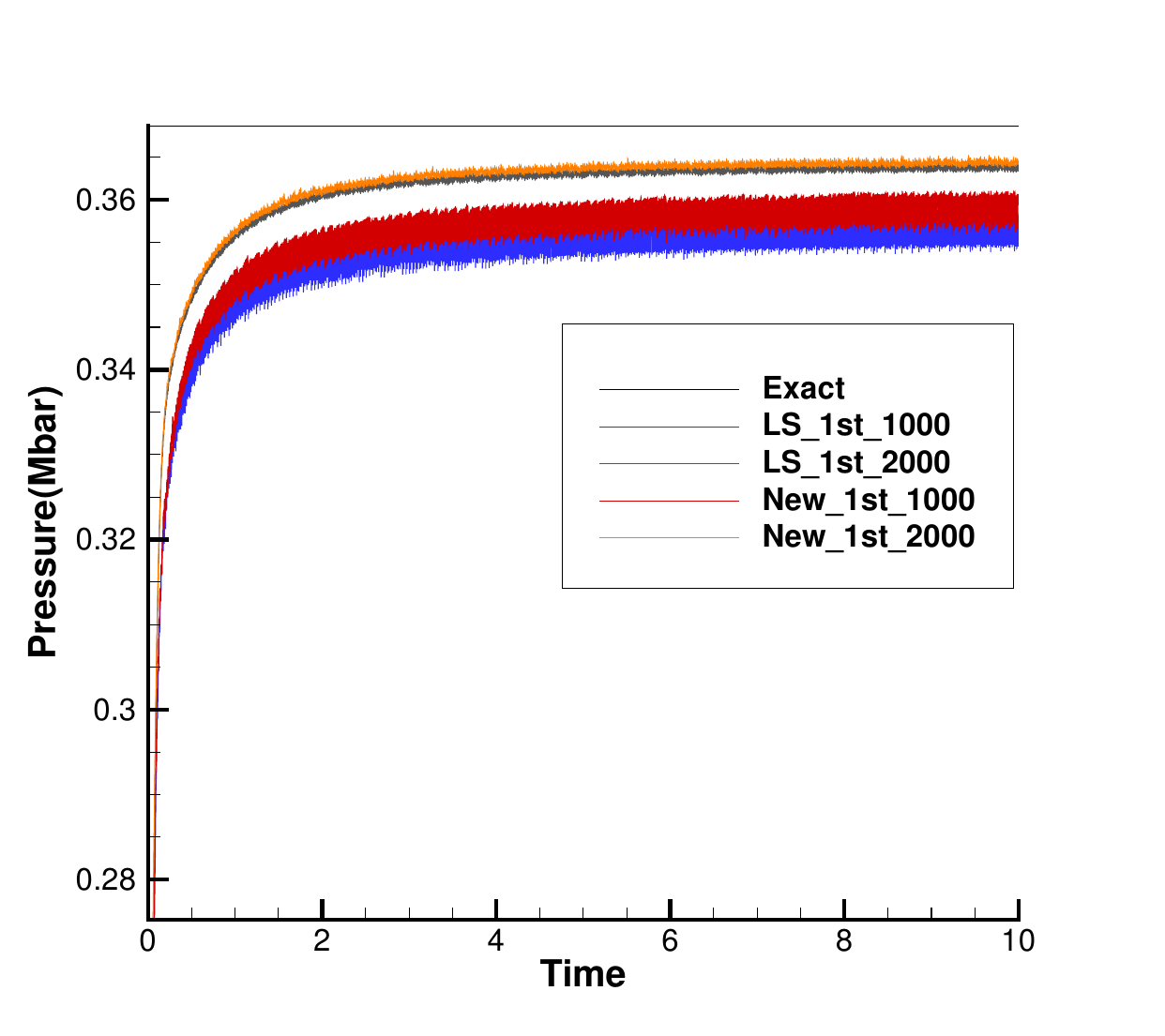}
         \includegraphics[width=0.48\textwidth]{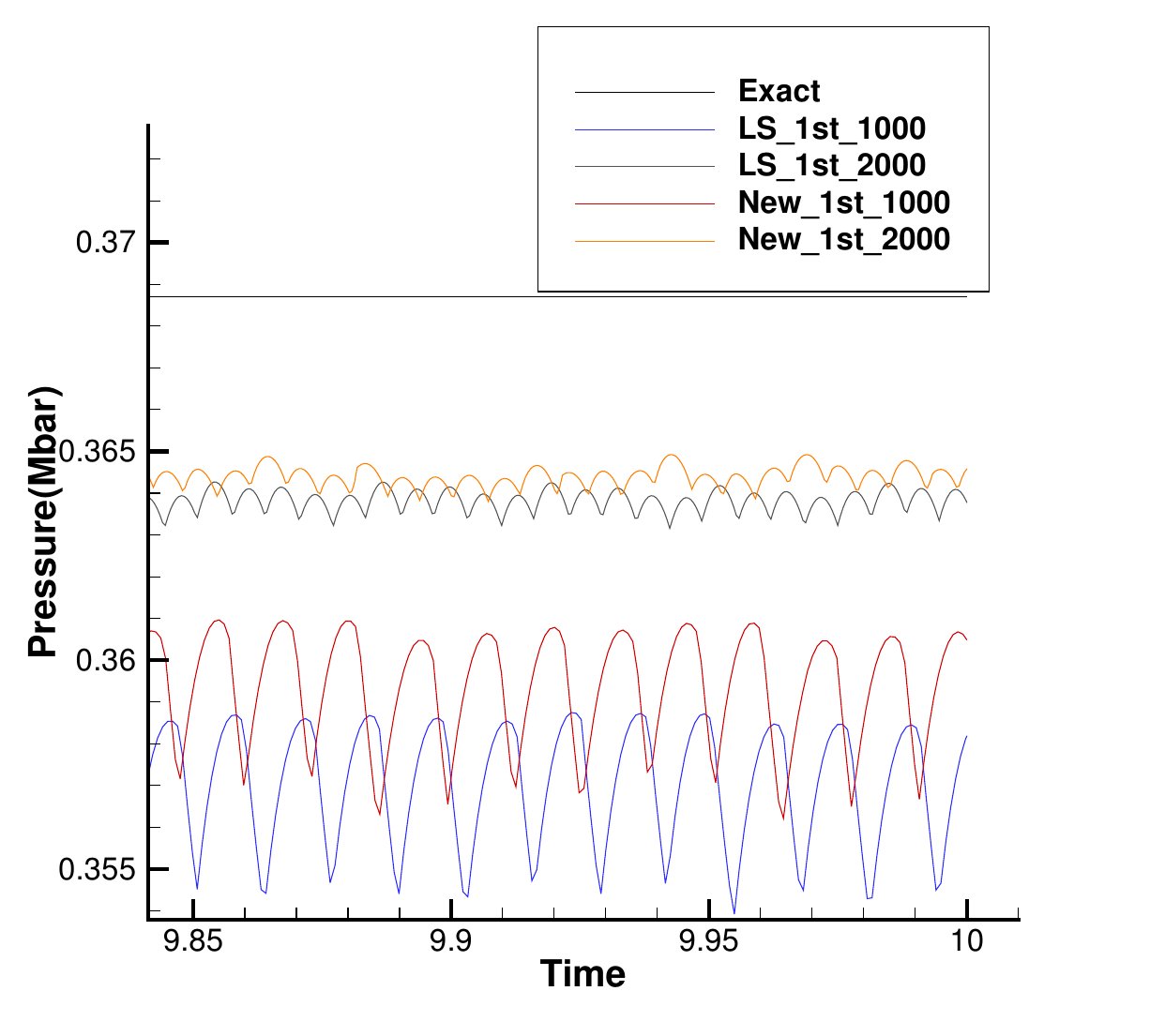}
         \includegraphics[width=0.48\textwidth]{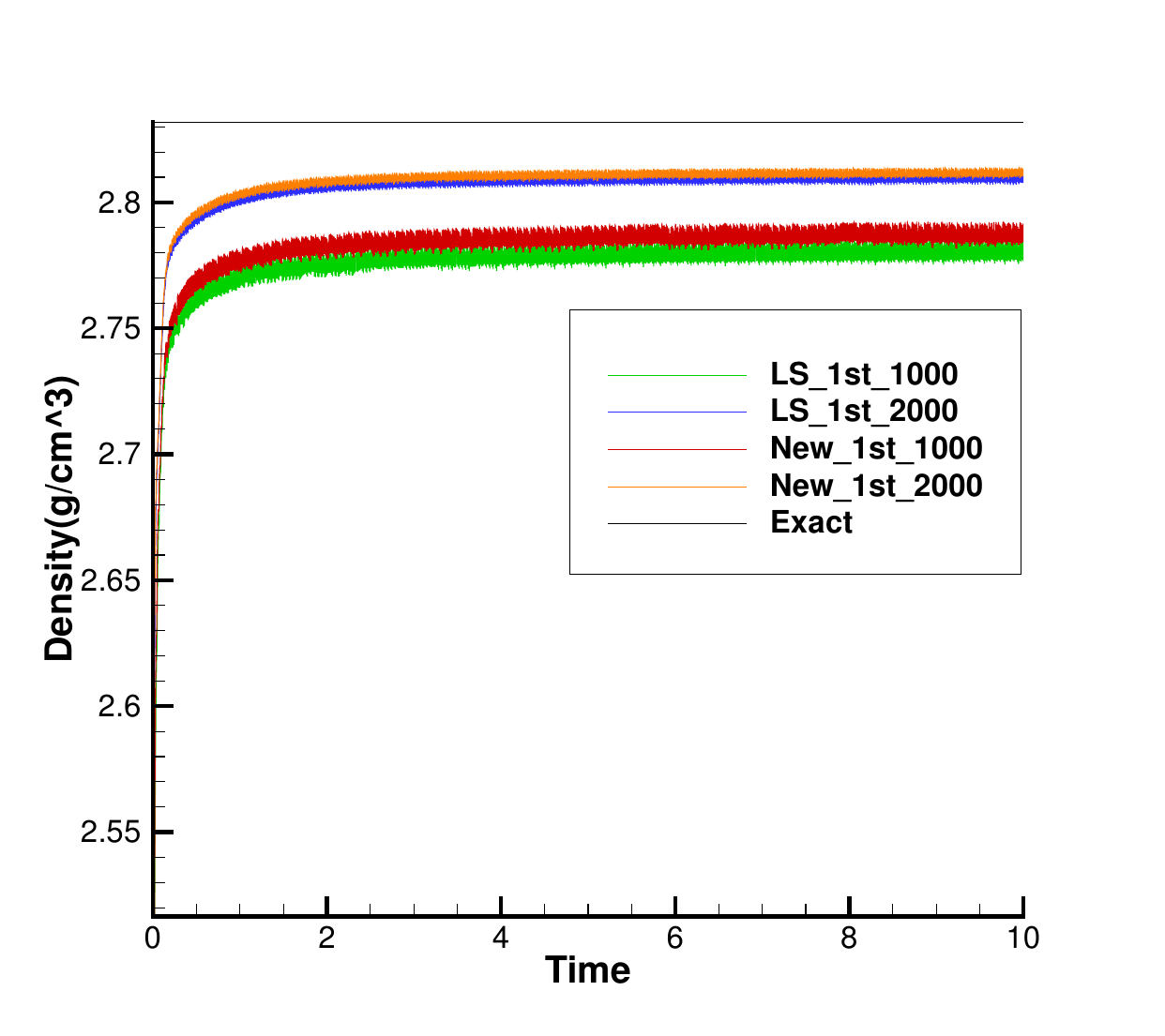}    \includegraphics[width=0.48\textwidth]{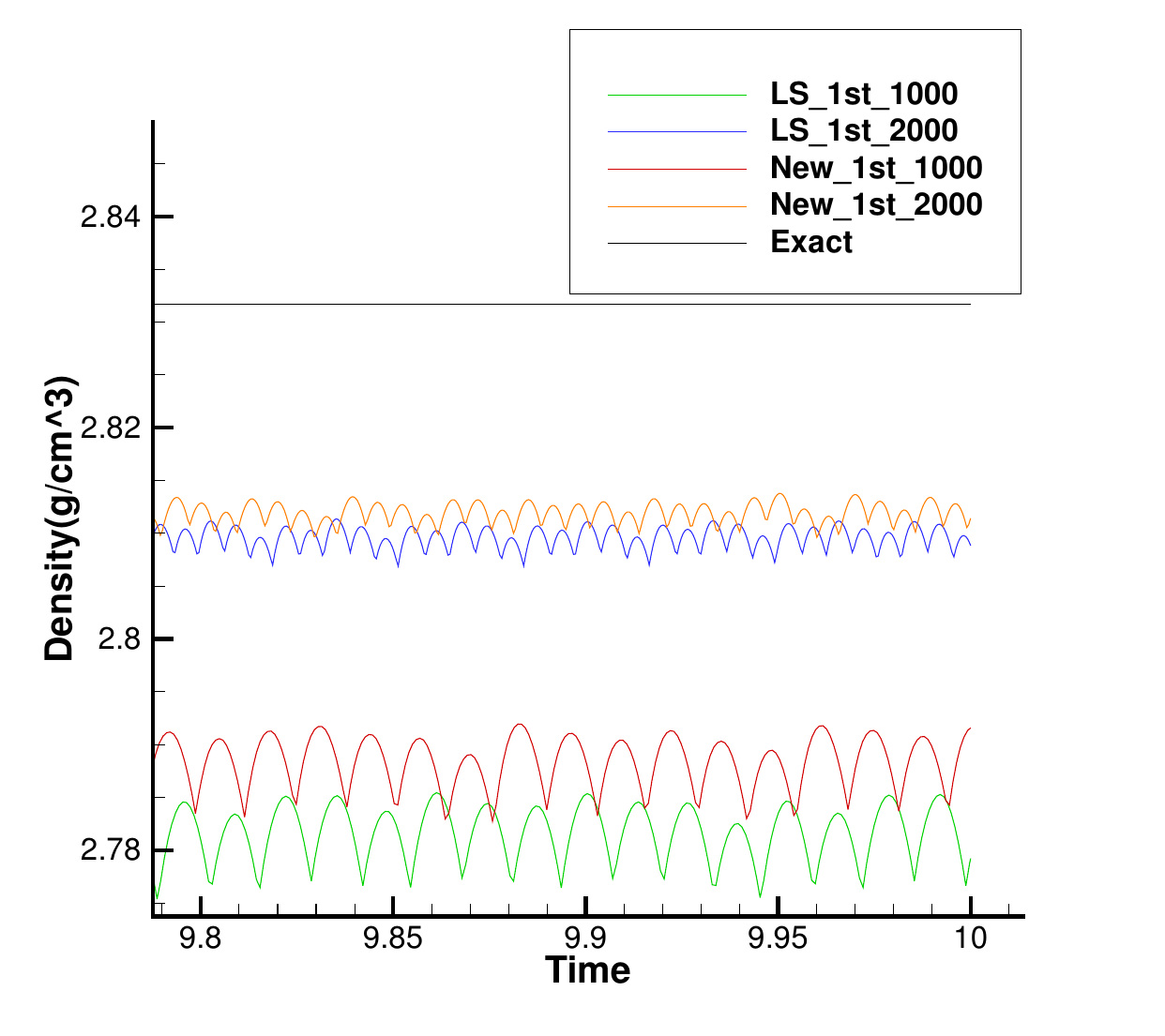}
    \caption{One-dimensional steady detonation wave problem. Comparison of time histories of von Neumann (VN) peak pressure and density calculated by the least-squares (LS) method and by the new nodal velocity algorithm (two meshes: $1000 \times 8$ and $2000 \times 16$). The right panel shows a close-up view around $10\,\mu\mathrm{s}$.}
    \label{fig:6.5-1D_steady_detonation_LS_vs_New}
\end{figure}

Fig.~\ref{fig:6.5-1D_steady_detonation_LS_vs_New} compares the performance of the traditional LS nodal velocity algorithm with that of the proposed algorithm on identical grids. As shown in the figure, the proposed algorithm eliminates the pressure overshoot observed in the arithmetic mean method; moreover, compared with the LS method, the von Neumann peak pressure and density obtained by the new algorithm are in noticeably closer agreement with the exact theoretical solution.

\begin{figure}
    \centering
         \includegraphics[width=0.48\textwidth]{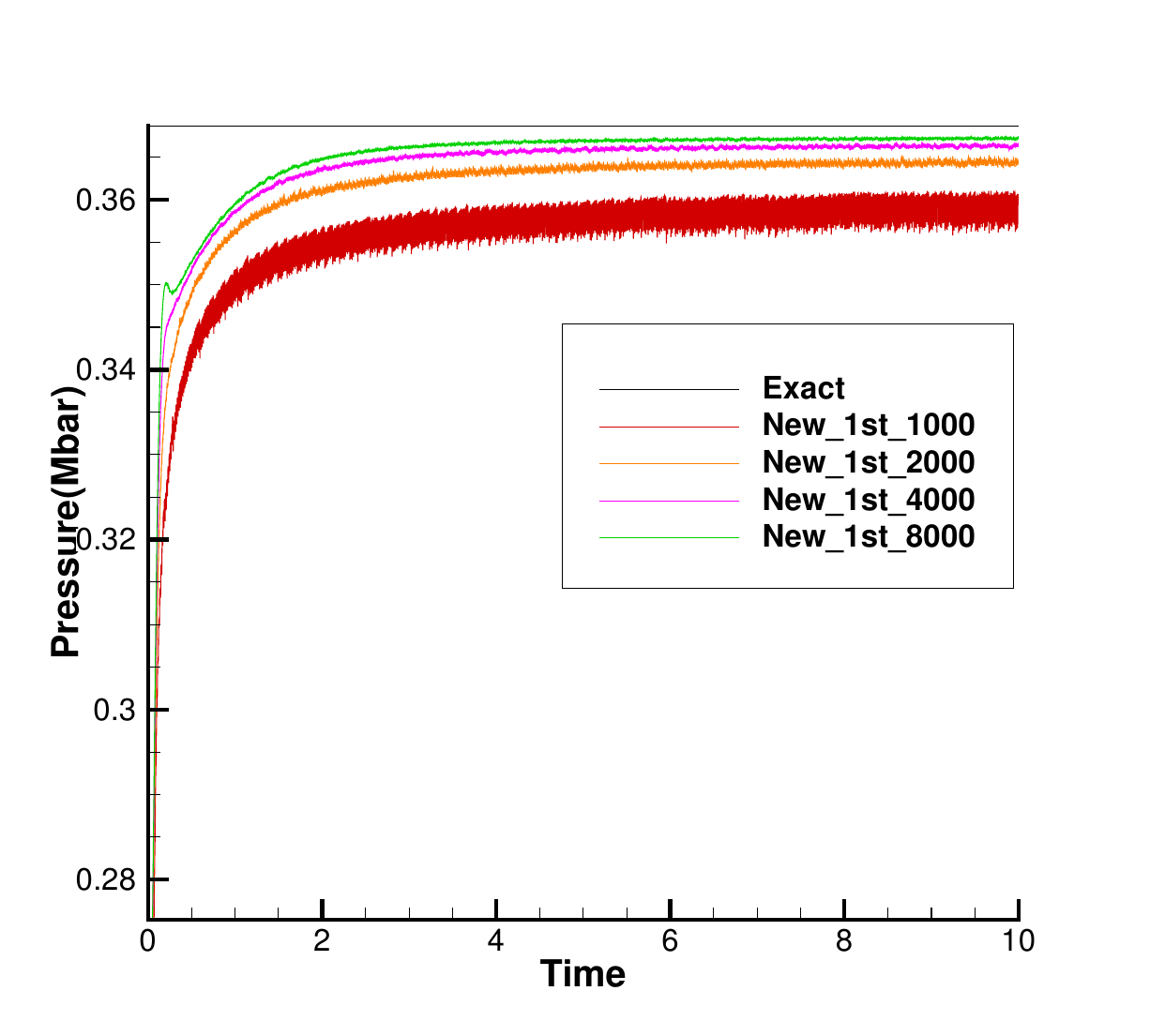}
         \includegraphics[width=0.48\textwidth]{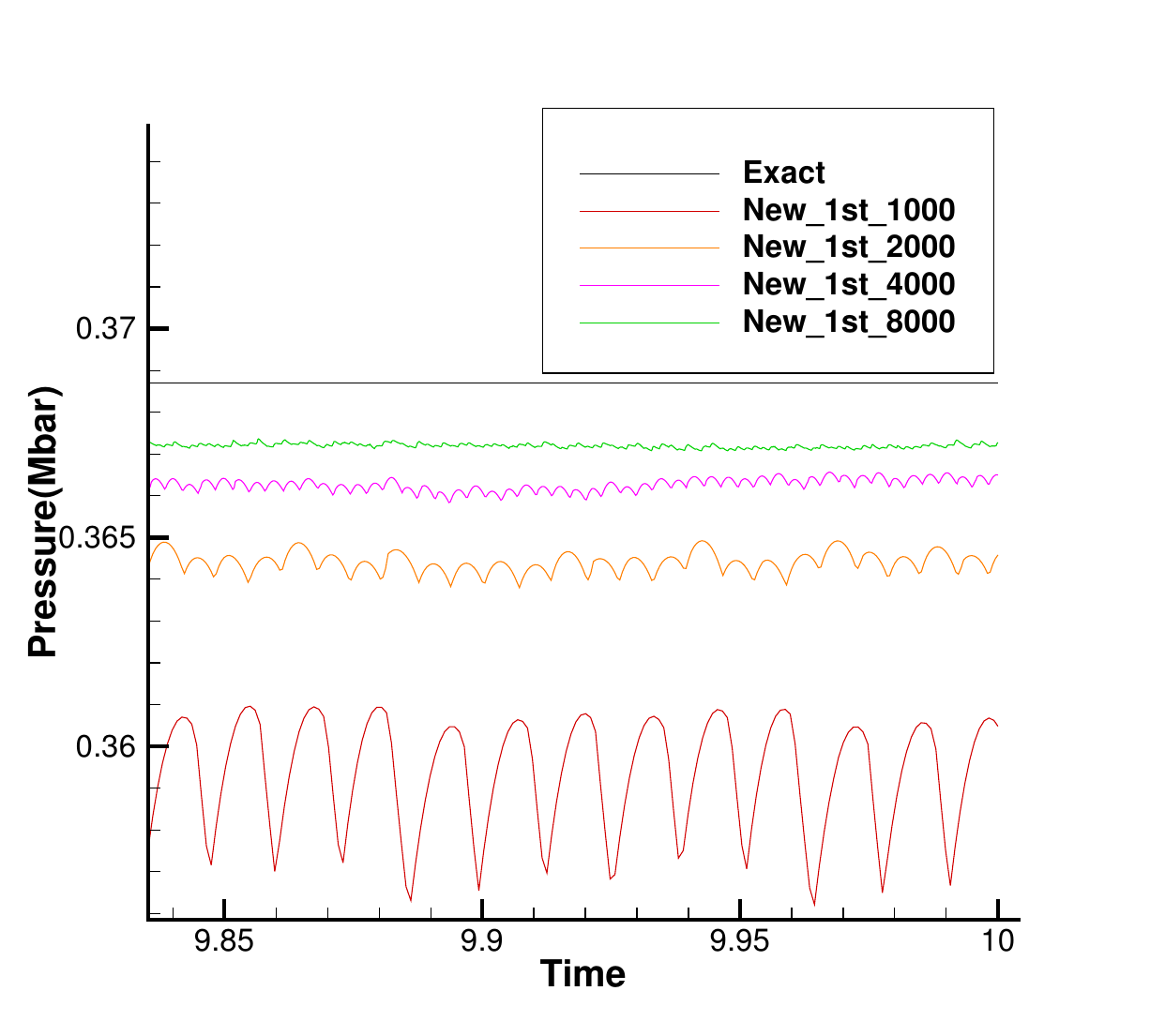}
         \includegraphics[width=0.48\textwidth]{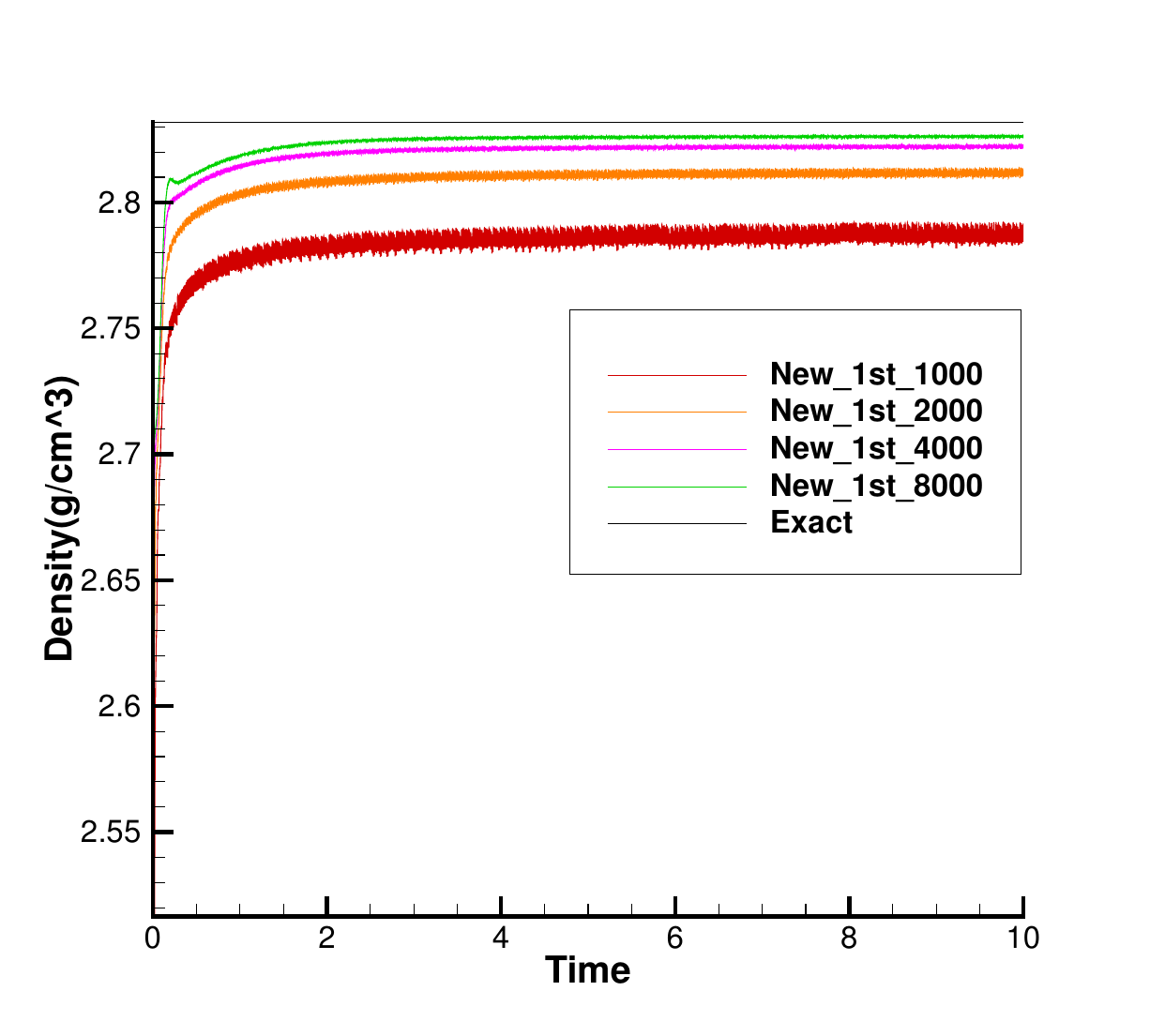}
         \includegraphics[width=0.48\textwidth]{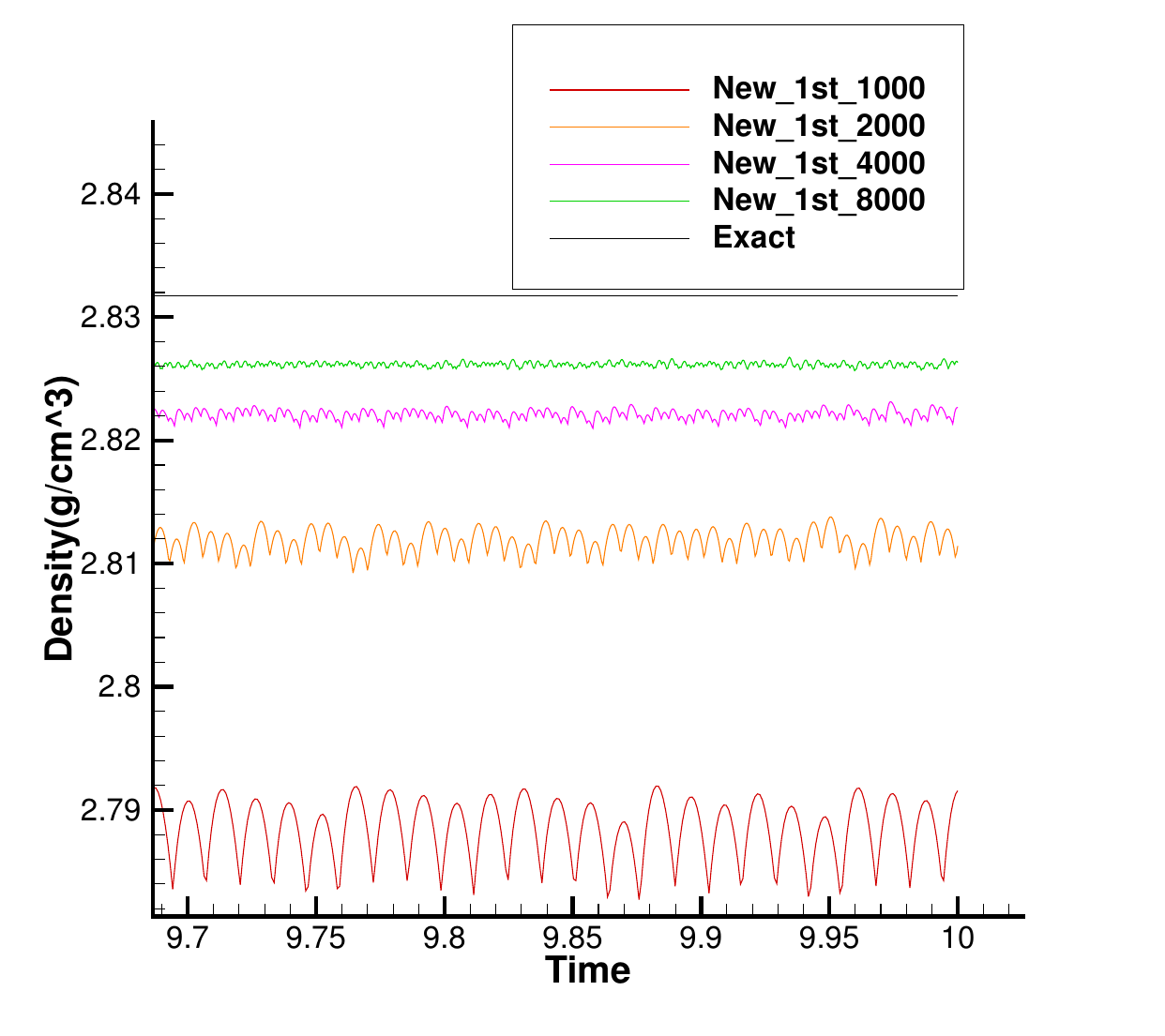}
    \caption{One-dimensional steady detonation problem. Temporal evolution of density and pressure at the von Neumann (VN) spike point calculated by the proposed nodal velocity algorithm (first-order accuracy) under four different meshes: $1000 \times 8$, $2000 \times 16$, $4000 \times 32$, and $8000 \times 64$. Right panels: Close-up near $10\,\mu\mathrm{s}$.}
    \label{fig:6.6-1D_steady_detonation_New_1st}
\end{figure}

\begin{figure}
    \centering
         \includegraphics[width=0.48\textwidth]{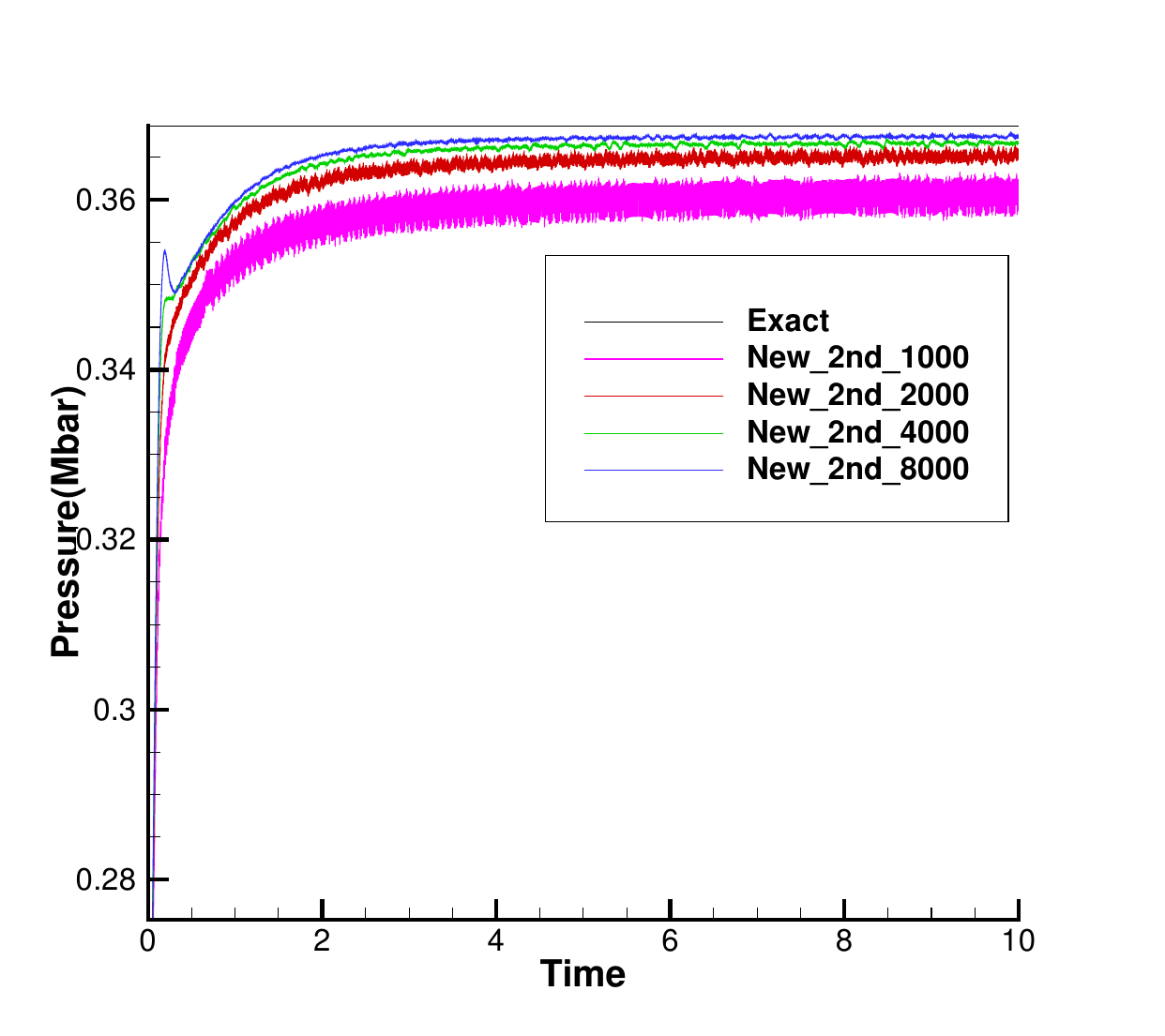}
         \includegraphics[width=0.48\textwidth]{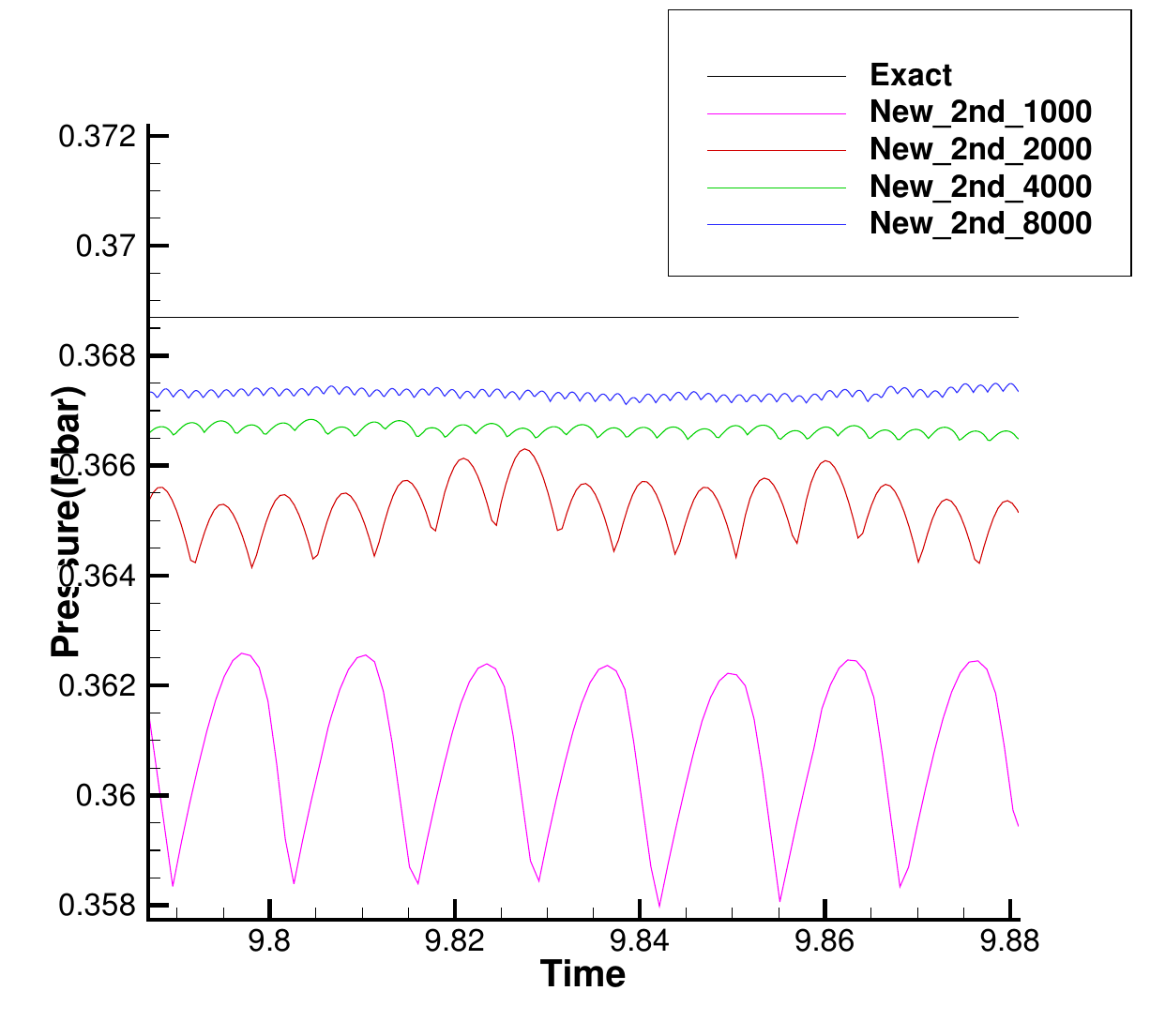}
         \includegraphics[width=0.48\textwidth]{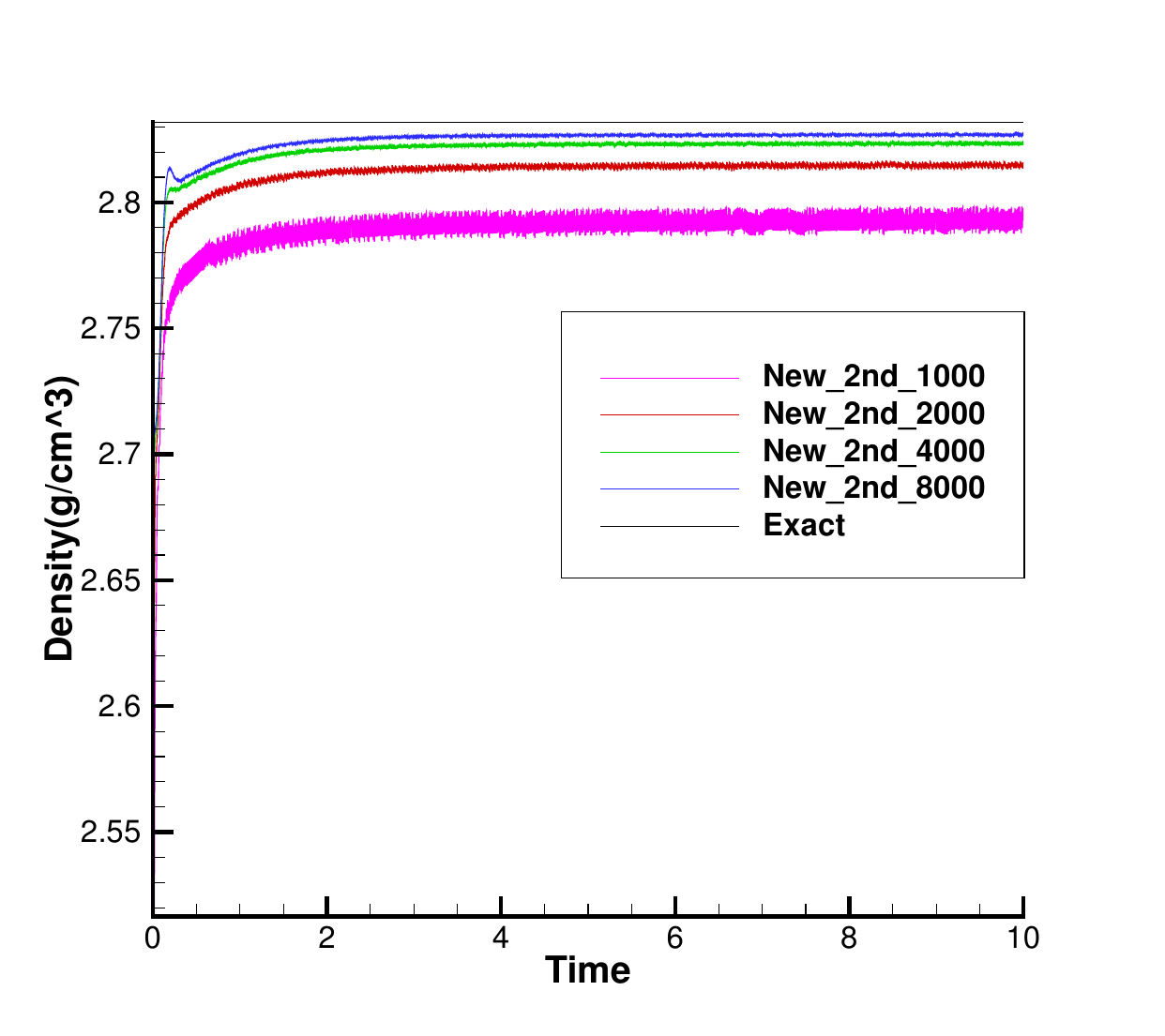}
         \includegraphics[width=0.48\textwidth]{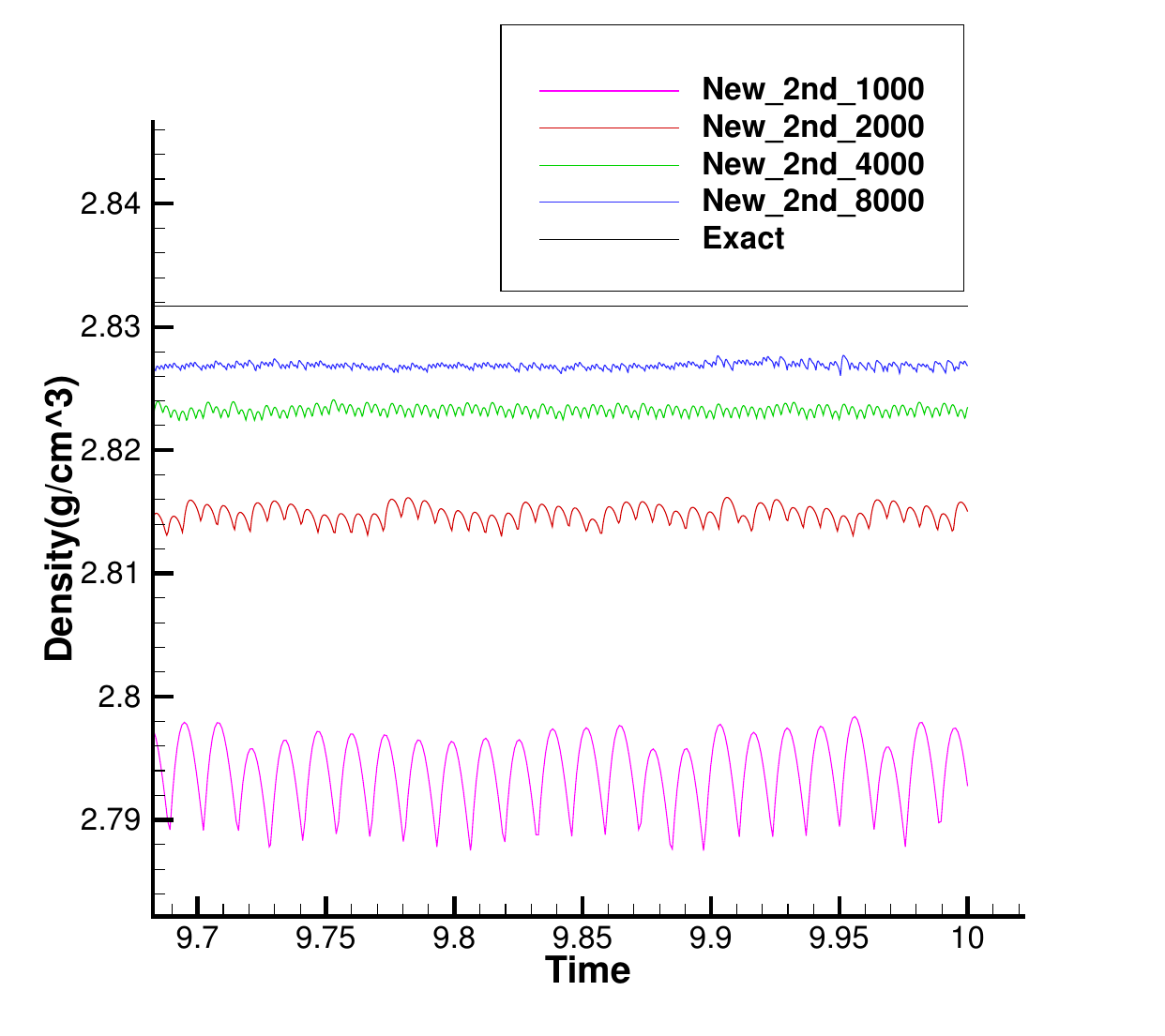}
    \caption{One-dimensional steady detonation problem. Temporal evolution of density and pressure at the von Neumann (VN) spike point calculated by the proposed nodal velocity algorithm (second-order accuracy) under four different meshes: $1000 \times 8$, $2000 \times 16$, $4000 \times 32$, and $8000 \times 64$. Right panels: Close-up near $10\,\mu\mathrm{s}$.}
    \label{fig:6.7-1D_steady_detonation_New_2nd}
\end{figure}

To further verify the convergence of the new algorithm, Figs.~\ref{fig:6.6-1D_steady_detonation_New_1st} and \ref{fig:6.7-1D_steady_detonation_New_2nd} present the results of the proposed algorithm under the first- and second-order schemes, respectively, as the grid is progressively refined from 1000 to 8000 cells. The numerical results show that the VN peak pressures and densities computed by both the first- and second-order schemes converge steadily to the exact theoretical  solution under grid refinement. Moreover, at identical mesh resolutions, the second-order scheme predicts a higher peak value that is closer to the exact solution than the first-order scheme. This demonstrates that the new algorithm possesses excellent numerical convergence, and that its coupling with high-order schemes substantially enhances the resolution of detonation front peaks.

\subsubsection{An outward circular detonation}
This test simulates an outward-propagating circular detonation wave. The computational domain is the square of $[0, 1.1\,\mathrm{cm}] \times [0, 1.1\,\mathrm{cm}]$, discretized by an initially uniform Cartesian mesh. Initially, the central region 
 is filled with
 high-temperature, high-pressure detonation products, while the exterior consists of unreacted explosive. The initial conditions are given by:
 \\[4pt]
$$
(\rho, T, \mathbf{v}, f)= \begin{cases}\left(2.5165\,\frac{\mathrm{g}}{\mathrm{cm}^3}, 43007.4485\,\mathrm{K}, (0,0)\,\frac{\mathrm{cm}}{\mu\mathrm{s}}, 1\right), & \text{if } R<0.3\,\mathrm{cm}, \\ \left(1.895\,\frac{\mathrm{g}}{\mathrm{cm}^3}, 298.0\,\mathrm{K}, (0,0)\,\frac{\mathrm{cm}}{\mu\mathrm{s}}, 0\right), & \text{otherwise},\end{cases}
$$
\\[4pt]
where $R=R(x, y)=\sqrt{x^2+y^2}$ is the radial distance. Reflecting boundary conditions are imposed on all four boundaries. Theoretically, the central point explosion drives a circular detonation wave 
that propagates outward in the radial direction. The simulation is carried out on a grid resolution of $220 \times 220$ up to the final time of $t=1.0\,\mu\mathrm{s}$.

\begin{figure}
    \centering
         \includegraphics[width=0.48\textwidth]{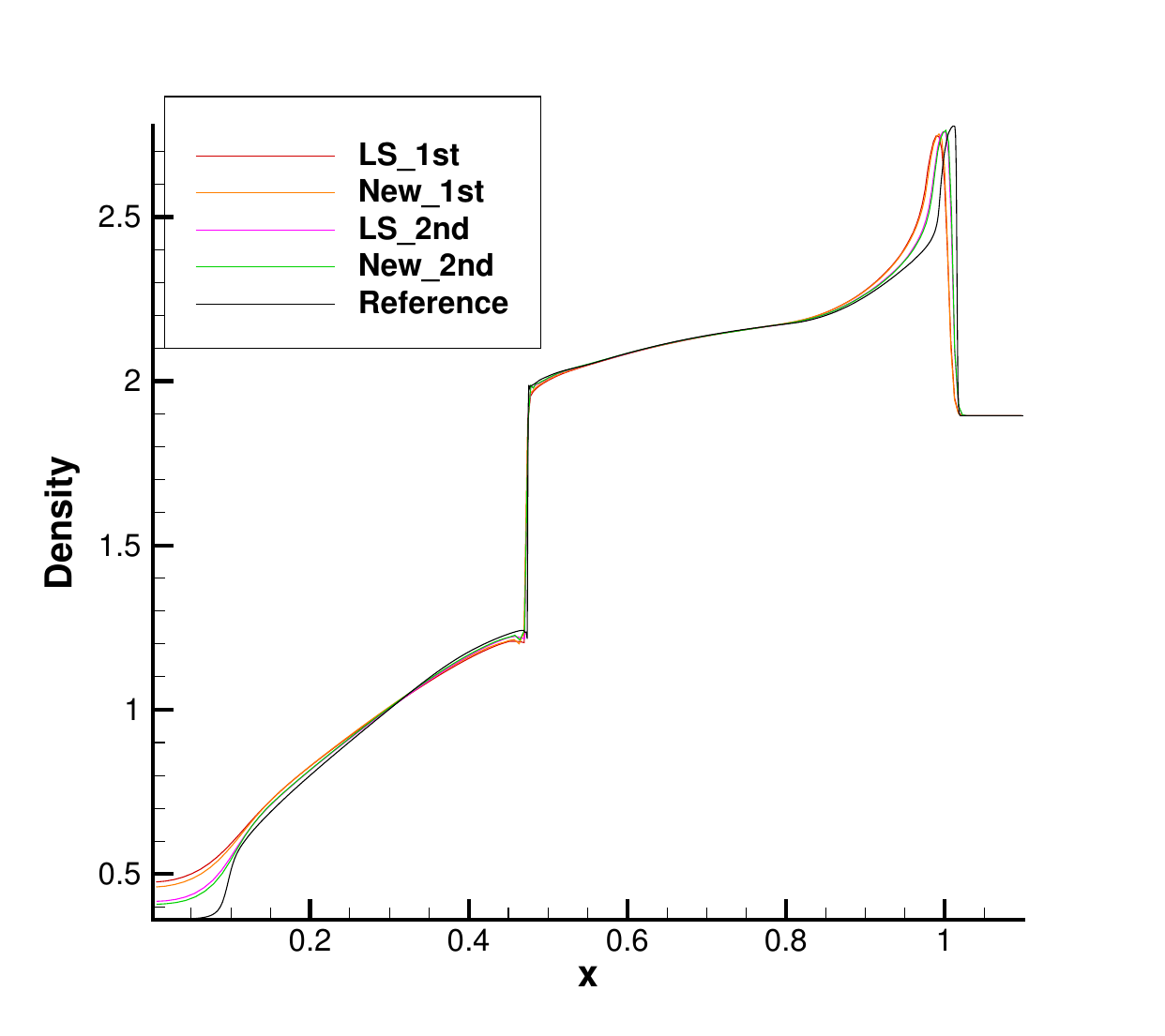}
         \includegraphics[width=0.48\textwidth]{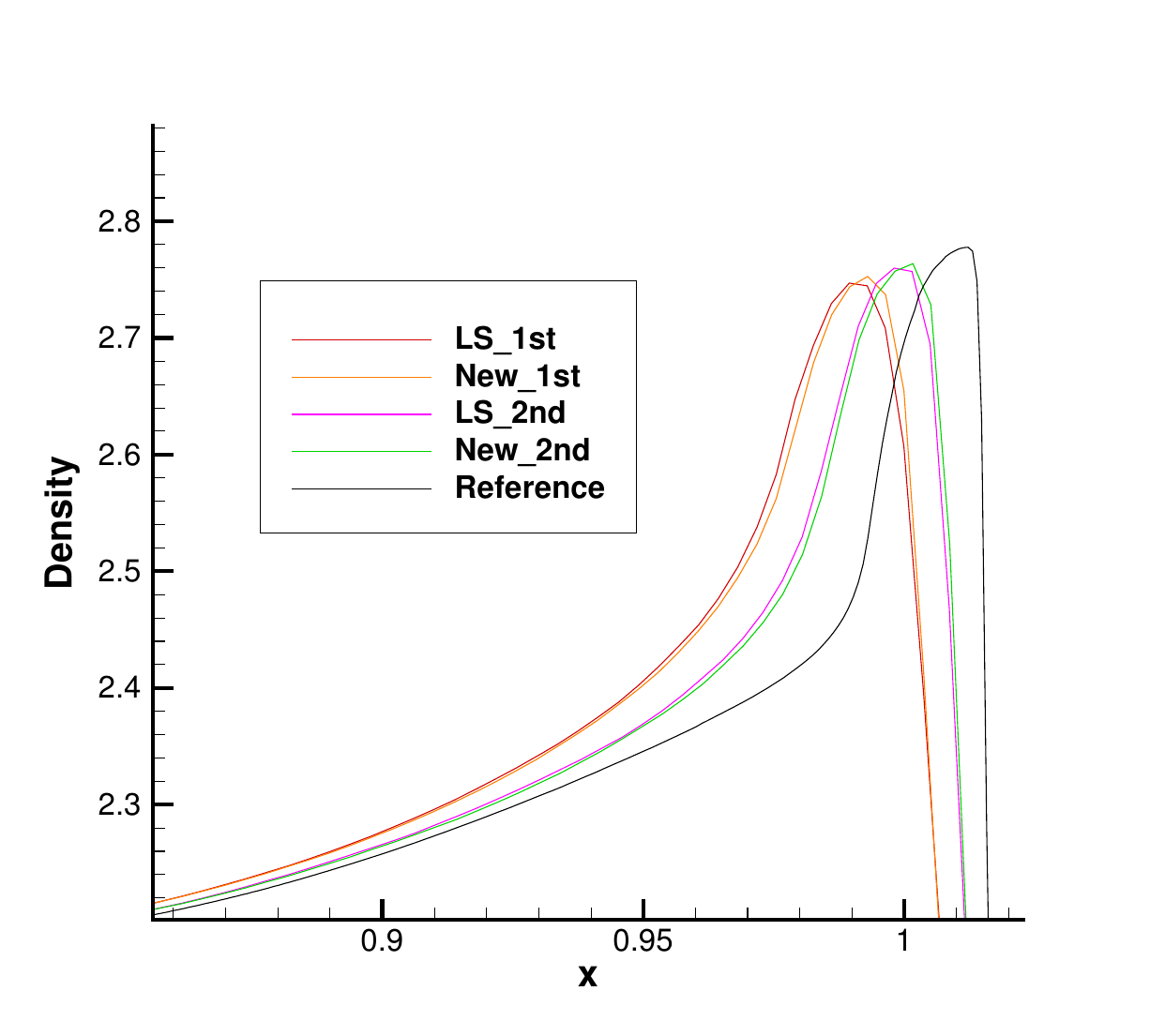}
         \includegraphics[width=0.48\textwidth]{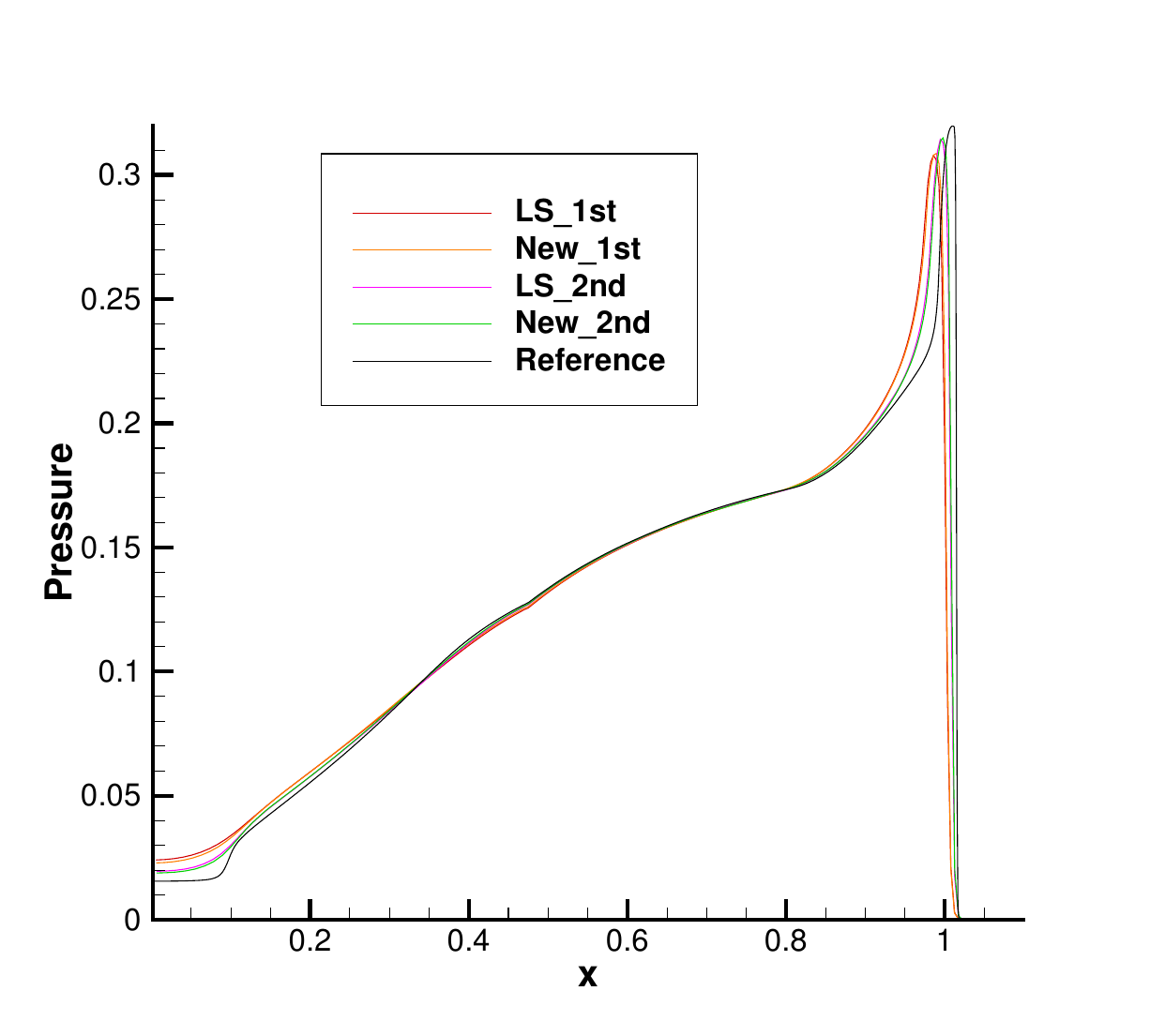}
         \includegraphics[width=0.48\textwidth]{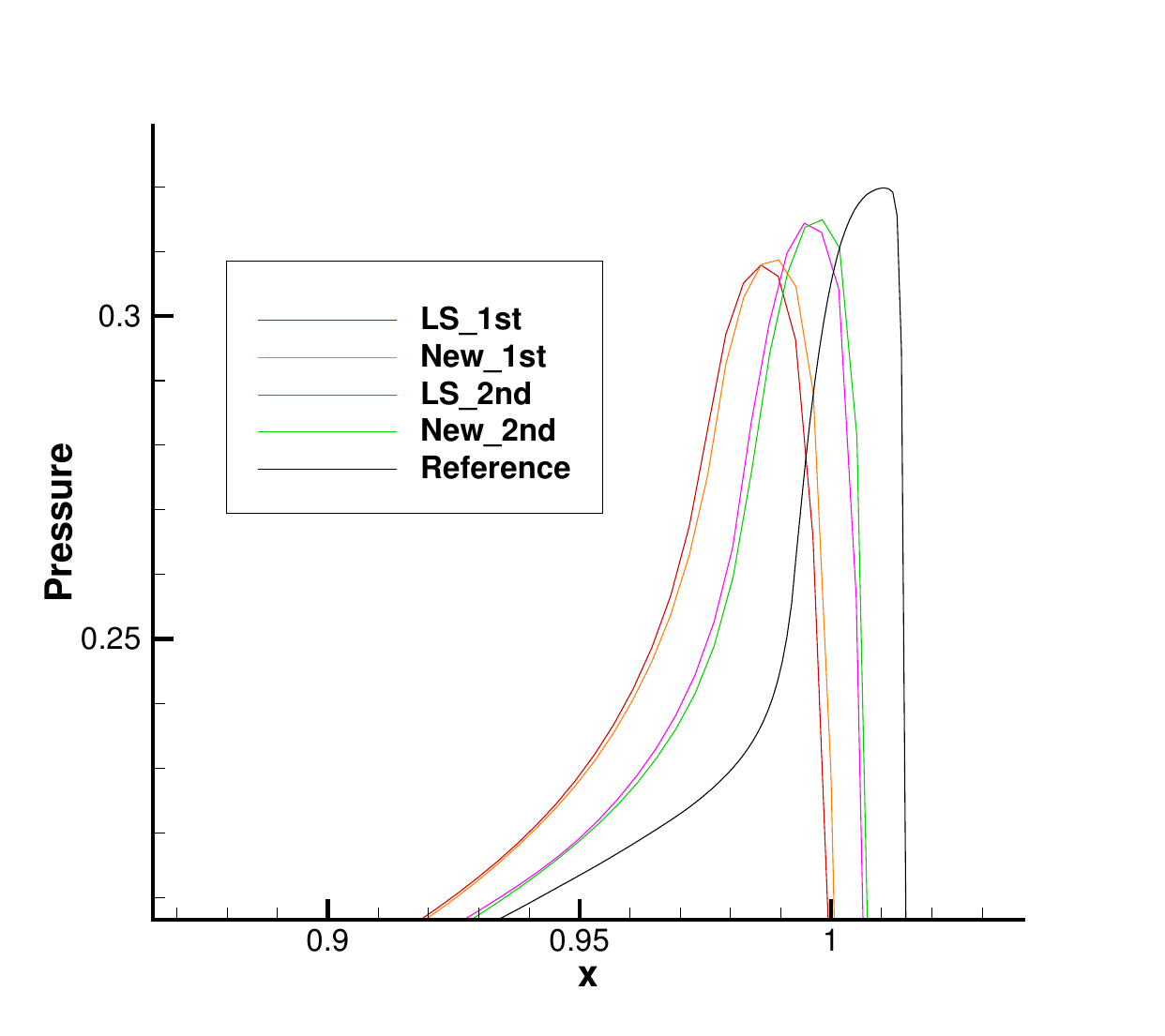}
    \caption{Outward circular detonation problem. Radial distributions of density (top row) and pressure (bottom row) at $t=1.0\,\mu\mathrm{s}$ computed on a $220 \times 220$ mesh with 1st- and 2nd-order accuracy; the right panels show close-up views near the detonation front compared with the reference solution (obtained on an $880 \times 880$ cells with the second-order scheme).}
    \label{fig:6.8-circular_detonation_radial}
\end{figure}

Fig.~\ref{fig:6.8-circular_detonation_radial} displays the radial distributions of density and pressure at $t=1.0\,\mu\mathrm{s}$, compared with the 
reference solution (the numerical results  obtained on an $880 \times 880$ cells with the second-order scheme). It is evident that the second-order scheme yields a steeper shock transition and improved peak accuracy compared with the first-order scheme. Moreover, the proposed algorithm captures a wave-front peak and a transition profile closer to the reference solution than the traditional least-squares (LS) algorithm, 
thereby exhibiting
 superior overall accuracy.

\begin{figure}
    \centering
         \includegraphics[width=0.48\textwidth]{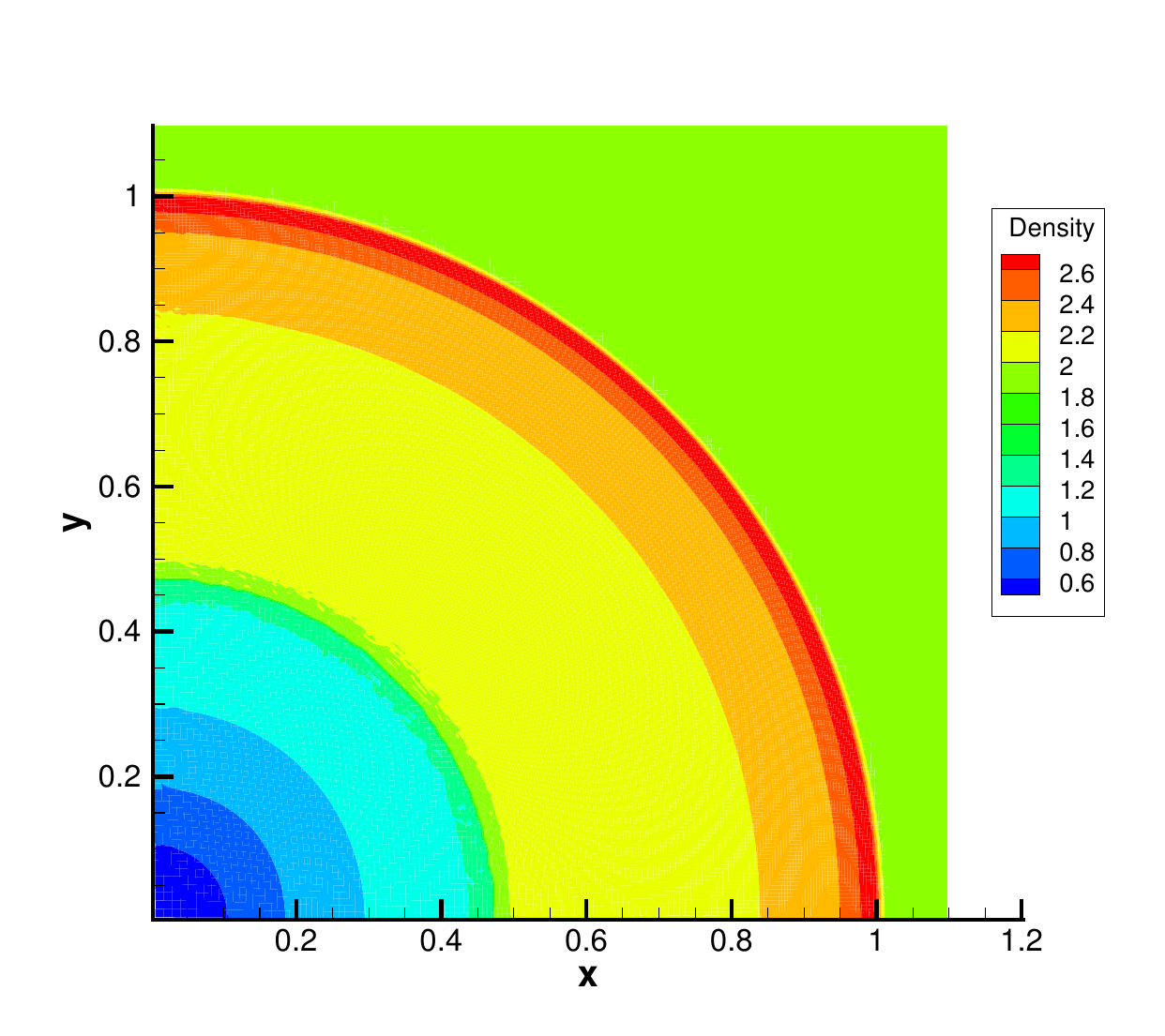}
         \includegraphics[width=0.48\textwidth]{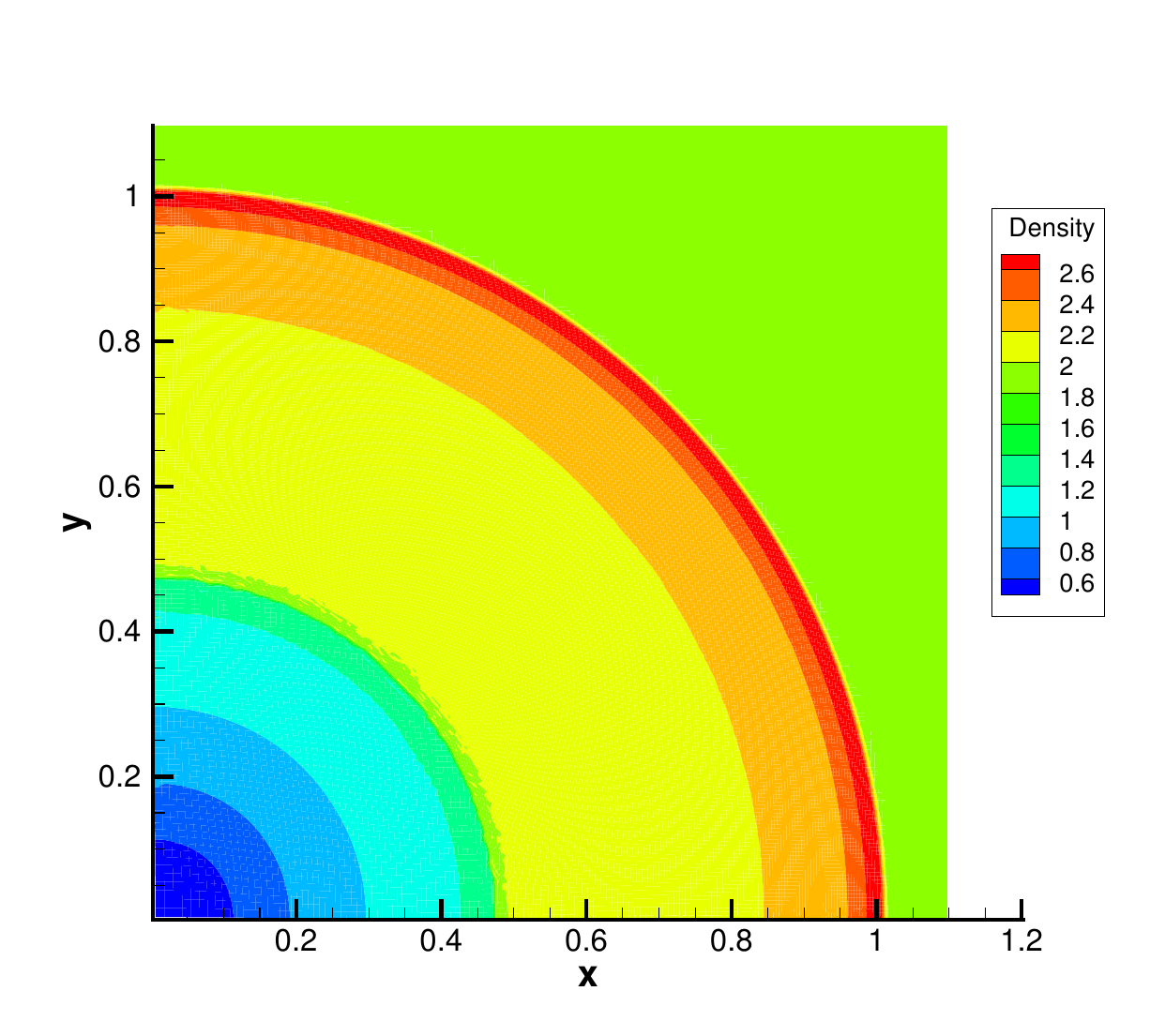}
         \includegraphics[width=0.48\textwidth]{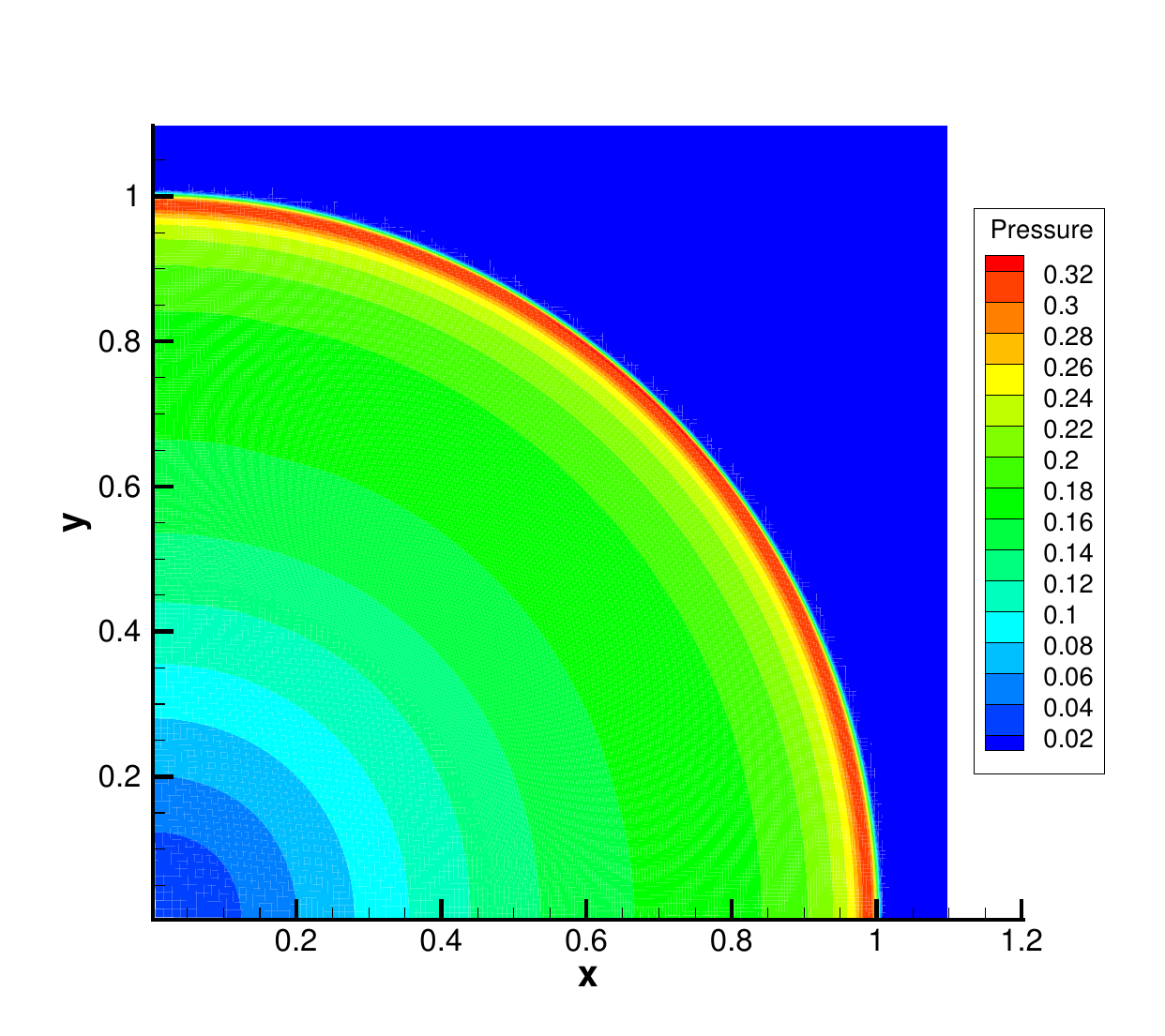}
         \includegraphics[width=0.48\textwidth]{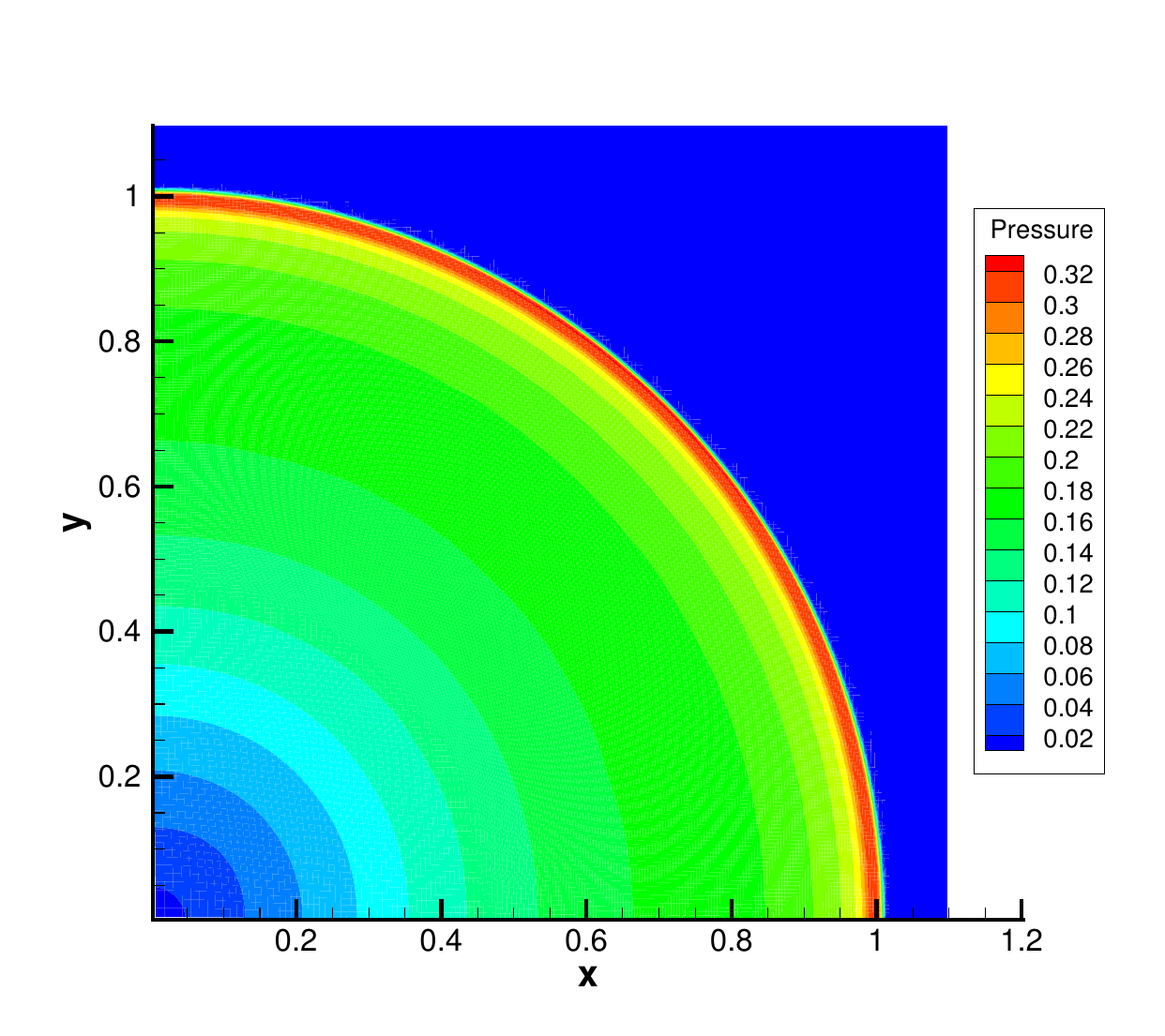}
    \caption{Outward circular detonation problem. Contours of density (top) and pressure (bottom) at $t = 1.0\,\mu\mathrm{s}$ computed with 1st-order (left) and 2nd-order (right) schemes (mesh size: $440 \times 440$).}
    \label{fig:6.9-circular_detonation_2D_contours}
\end{figure}

Fig.~\ref{fig:6.9-circular_detonation_2D_contours} presents the two-dimensional density and pressure contours computed with the new algorithm. As observed, the detonation front maintains excellent circular symmetry as it propagates outward, free of non-physical distortions or grid warping, which verifies the numerical stability of the algorithm in handling multidimensional diverging flows.

\subsubsection{Interaction between two circular dispersive detonation}
According to shock dynamics theory, when two counter-propagating circular diverging detonation waves collide, a Mach stem forms and subsequently transitions into a planar detonation wave along the horizontal direction. This test simulates this complex wave interaction process to further assess the robustness of the proposed algorithm under multidimensional shock collisions and severe mesh deformations.

The computational domain is the rectangle 
$(x, y) \in [0,6] \times [0,2]$, which is filled with PBX-9502 explosive and discretized 
by an initially uniform Cartesian mesh. Initially, two high-temperature and high-pressure ignition sites are prescribed
at the upper and lower left boundaries, with the initial conditions specified as:
\\[2pt]
\[
(\rho, T, \mathbf{v}, f)=\begin{cases}
\left(2.5165\,\frac{\mathrm{g}}{\mathrm{cm}^3}, 43007.4485\,\mathrm{K}, (0,0)\,\frac{\mathrm{cm}}{\mu\mathrm{s}}, 1\right), & \text{if } g<0.5\,\mathrm{cm}, \\
\left(1.895\,\frac{\mathrm{g}}{\mathrm{cm}^3}, 298.0\,\mathrm{K}, (0,0)\,\frac{\mathrm{cm}}{\mu\mathrm{s}}, 0\right), & \text{otherwise},
\end{cases}
\]
\\[2pt]
where $g=g(x, y)=\min \left(R(x, y), R_1(x, y)\right)$, with $R(x, y)=\sqrt{x^2+y^2}$ and $R_1(x, y)=\sqrt{x^2+(y-2)^2}$. Reflecting boundary conditions are imposed on all four boundaries. The simulation is conducted on a $600 \times 200$ grid up to a stopping time of $7\,\mu\mathrm{s}$.

\begin{figure}
     \centering
          \includegraphics[width=0.9\textwidth]{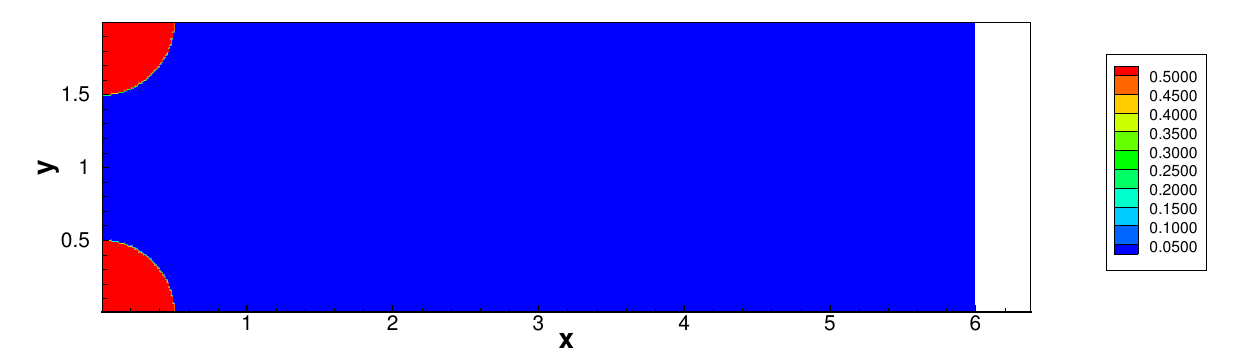}
          \includegraphics[width=0.9\textwidth]{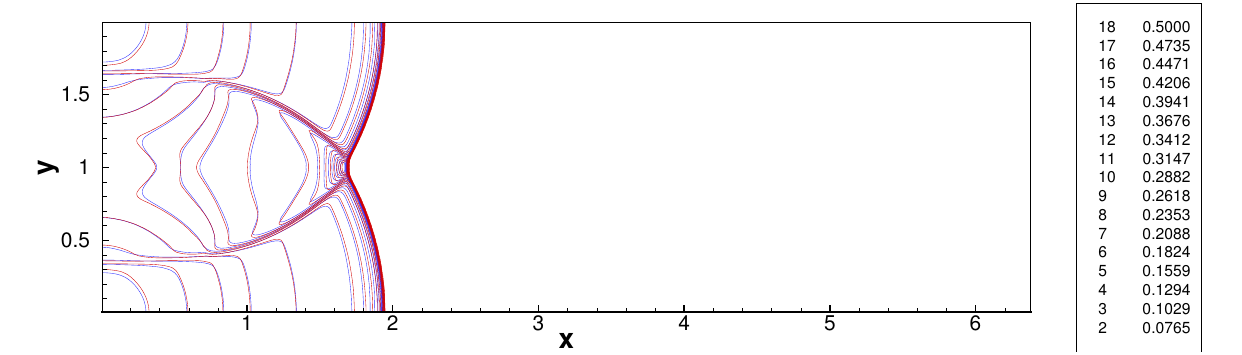}
          \includegraphics[width=0.9\textwidth]{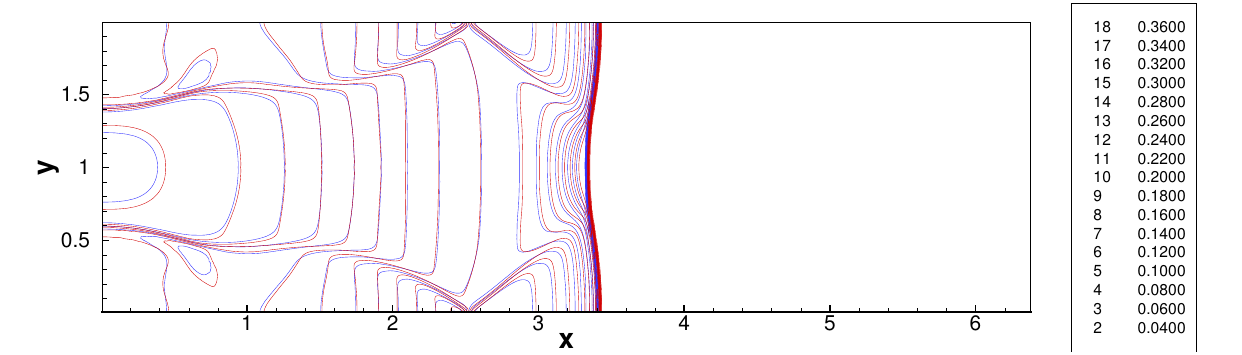}
          \includegraphics[width=0.9\textwidth]{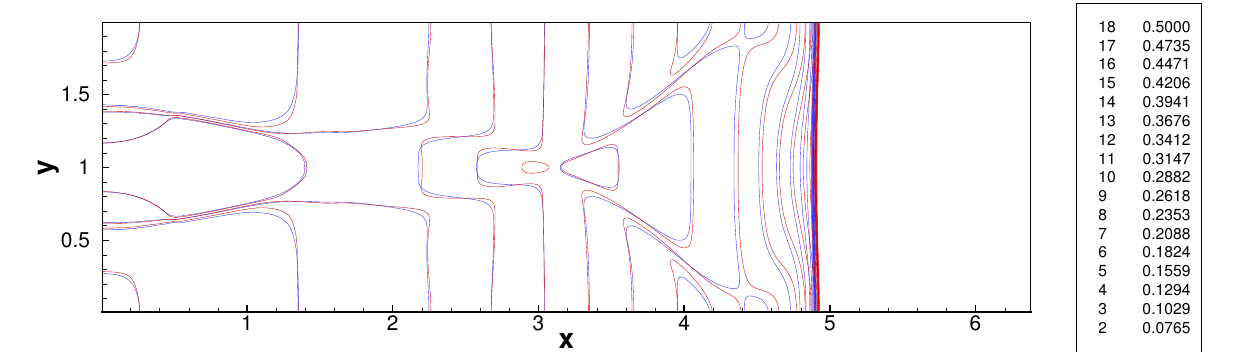}
          \includegraphics[width=0.9\textwidth]{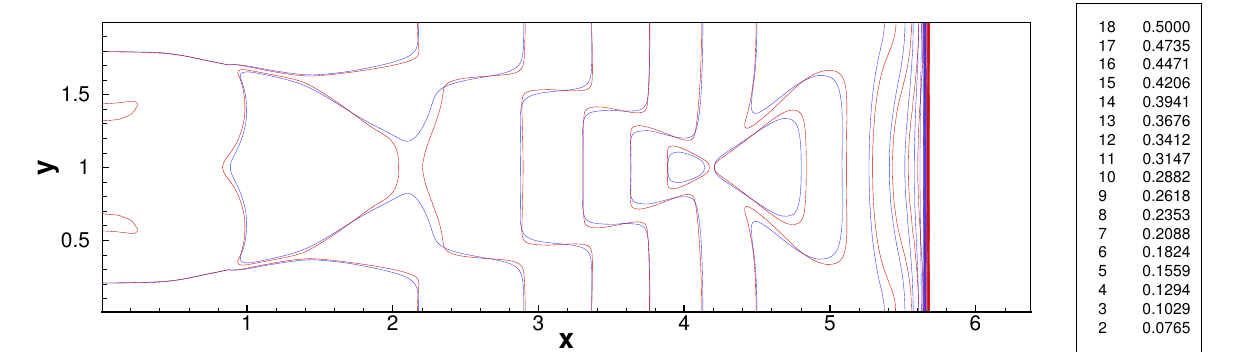}
     \caption{Interaction between two circular dispersive detonation waves: pressure contours 
     obtained with  the 1st-order (blue) and 2nd-order (red) schemes on a $600 \times 200$ grid at different times ($0\,\mu\mathrm{s}, 2\,\mu\mathrm{s}, 4\,\mu\mathrm{s}, 6\,\mu\mathrm{s}$, and $7\,\mu\mathrm{s}$).}
     \label{fig:6.10-two_circular_detonations_pressure}
 \end{figure}

\begin{figure}
     \centering
          \includegraphics[width=0.9\textwidth]{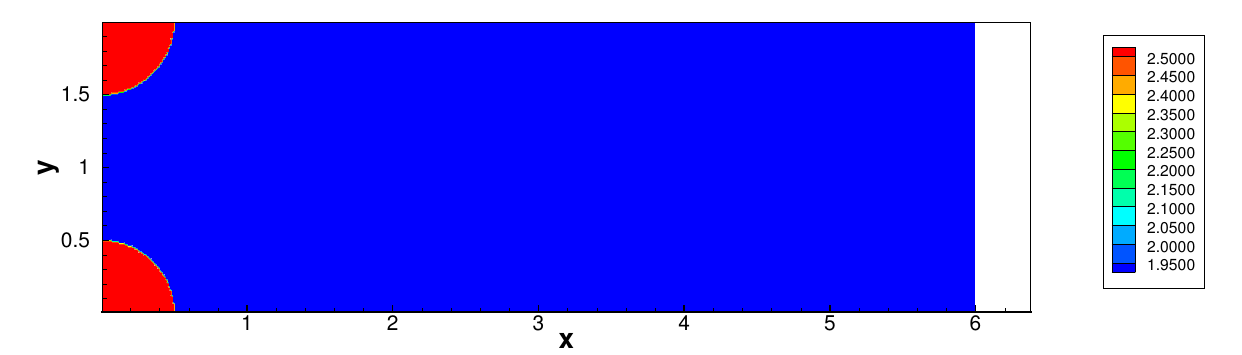}
          \includegraphics[width=0.9\textwidth]{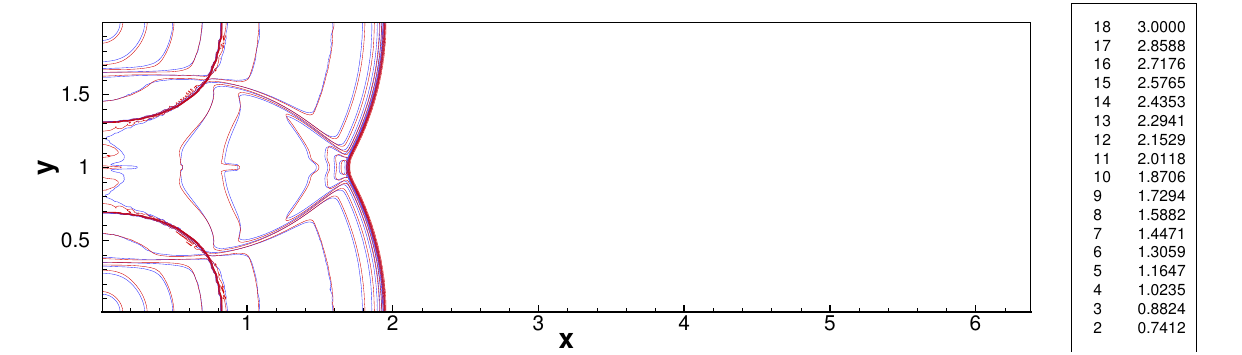}
          \includegraphics[width=0.9\textwidth]{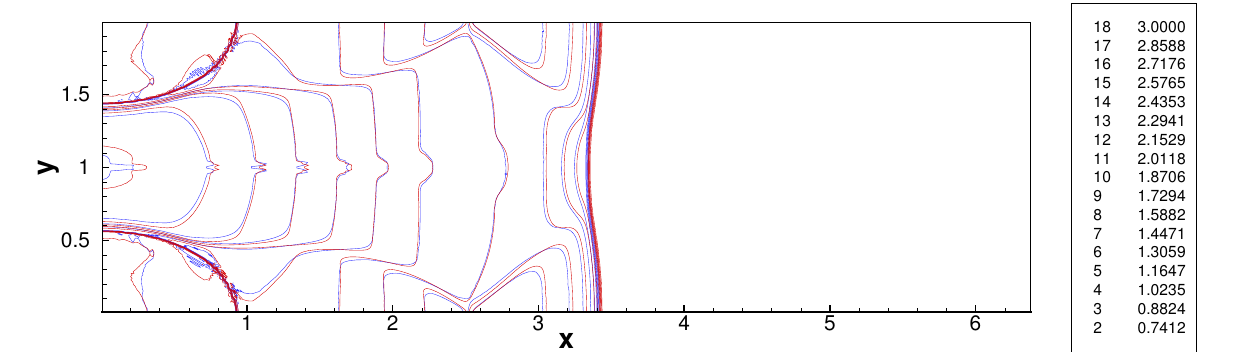}
          \includegraphics[width=0.9\textwidth]{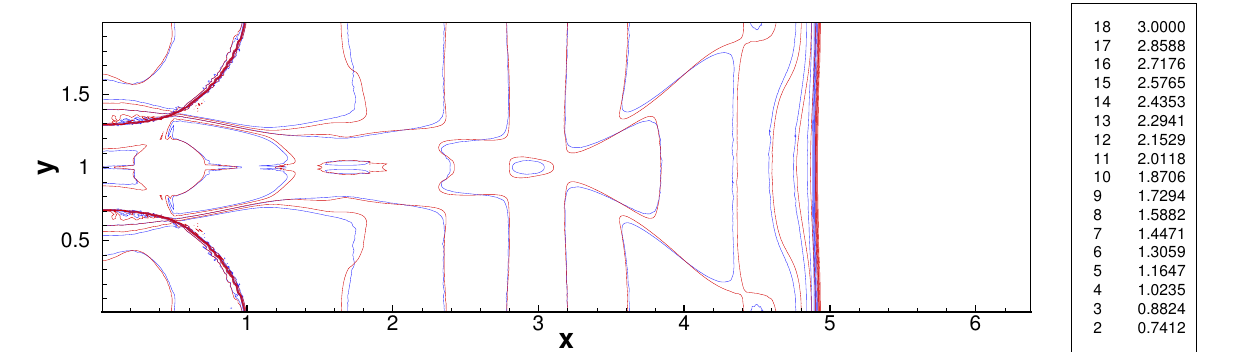}
          \includegraphics[width=0.9\textwidth]{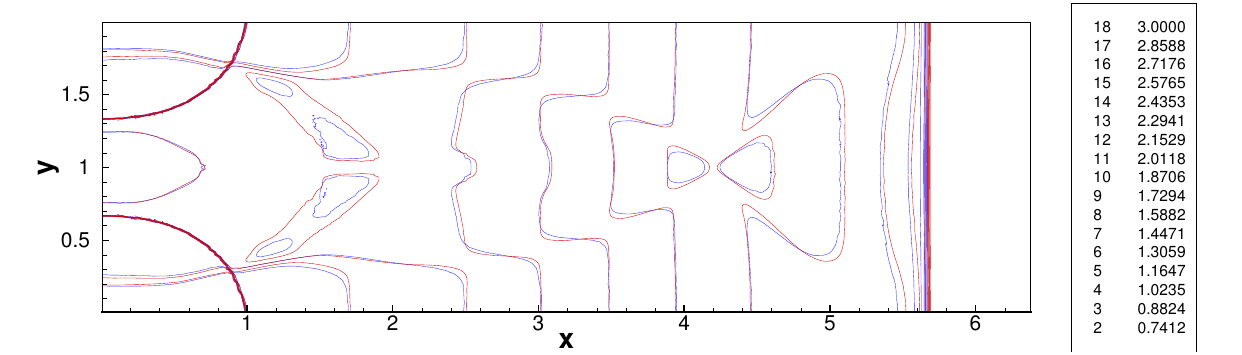}
     \caption{Interaction between two circular dispersive detonation waves: density contours obtained with  the 1st-order (blue) and 2nd-order (red) schemes on a $600 \times 200$ grid at different times ($0\,\mu\mathrm{s}, 2\,\mu\mathrm{s}, 4\,\mu\mathrm{s}, 6\,\mu\mathrm{s}$, and $7\,\mu\mathrm{s}$).}
     \label{fig:6.11-two_circular_detonations_density}
 \end{figure}

Figs.~\ref{fig:6.10-two_circular_detonations_pressure} and \ref{fig:6.11-two_circular_detonations_density} display the pressure and density contour
 at five consecutive times ($t=0, 2, 4, 6, 7\,\mu\mathrm{s}$) computed using first-order (blue) and second-order (red) schemes, respectively. The physical evolution of the wave system is clearly captured: initially, two outward-diverging circular detonations emerge from the ignition points, propagate toward each other, and collide intensely in the central region; by $t=2\,\mu\mathrm{s}$, a distinct Mach stem structure has formed; subsequently, the wave front extends horizontally and gradually evolves into a stable planar detonation wave by $t=6\,\mu\mathrm{s}$. This evolution is 
  consistent with physical theory, which validates 
  the 
    effectiveness of the proposed method. Moreover, a comparison of the contour lines reveals that the second-order scheme (red) introduces much less numerical dissipation than the first-order scheme (blue), capturing sharper and clearer details of the Mach stem and wave interactions.

\section{Conclusion}\label{sec:7-conclusion}

In this paper, a hybridized nodal-velocity computation algorithm within the cell-centered Lagrangian (CL) framework has been developed for two-dimensional compressible flows involving strong discontinuities, such as strong shock or detonation waves produced by condensed explosives
governed by the Lee-tarver reaction model investigated as a representative extreme application.
 The proposed algorithm adaptively identifies the local discontinuity propagation direction via physical variable gradients, projects the multidimensional flow state through nodal geometric angle weighting, and solves a quasi-one-dimensional (Q1D) HLLC approximate Riemann problem. Guided by the second-order derivative smooth factor, it dynamically blends this Q1D solver with the classical simple arithmetic mean method. Specifically, it activates the Q1D Riemann solver across strong discontinuities---such as shock waves and detonation fronts---to suppress non-physical pressure overshoots and capture sharp fronts, while retaining the simple arithmetic mean method in smooth-flow regions to ensure high-order accuracy.

A series of representative numerical experiments, covering both ideal-gas strong-discontinuity dynamics and condensed explosive detonations, has demonstrated the effectiveness of the proposed algorithm:
\begin{enumerate}
   \item \textbf{Ideal-gas strong-discontinuity benchmarks:} In the Saltzman problem on highly skewed meshes, the $L_1$ density errors of the proposed algorithm are markedly lower than those of the least-squares method, achieving a 
       convergence rate of 0.97, which is comparable to that of the simple arithmetic mean method. In the Sedov blast problem, when combined with the second-order scheme, the algorithm accurately preserves circular symmetry under severe mesh deformations without introducing non-physical distortions, yielding a post-shock peak density that closely approaches the analytical solution.

    \item \textbf{Representative condensed explosive detonation tests:} In the one-dimensional steady detonation simulation, the proposed algorithm eliminates the non-physical pressure overshoot at the von Neumann (VN) peak induced by the conventional simple arithmetic mean method, 
        and converges
        steadily toward the exact theoretical solution under grid refinement; in the outward-propagating circular detonation simulation, the algorithm accurately captures the steep detonation front transition zone while maintaining circular symmetry in multidimensional diverging flows.

    \item \textbf{Complex wave interactions:} In the collision of two outward-propagating circular detonations, the algorithm successfully captures the entire physical evolution---from wave collision and Mach stem formation to the eventual development of a planar detonation wave. The second-order scheme exhibits low numerical dissipation, resolving fine structural details across the interacting wave systems.
\end{enumerate}

In summary, the proposed algorithm effectively suppresses non-physical pressure overshoots across strong discontinuities, providing a robust, convergent, and accurate nodal velocity solver for general two-dimensional strong-discontinuity flows, including complex condensed explosive simulations.

\appendix
\section{Left-Right Zone Angular Partitioning Based on Relative Polar Angle Scanning}\label{app:A-relative_polar_angle_scanning}

As shown in Fig.~\ref{fig:4.1-shock_tangent_partitioning}, let the grid node whose velocity is to be determined be denoted by $M = (x_i, y_j)$, and let the four surrounding connected control volumes be denoted sequentially by $I_1, I_2, I_3, I_4$. The  outer vertices surrounding node $M$ are defined in counterclockwise order as
$$
\begin{aligned}
    \mathbf{x}_1&=(x_{i-1}, y_j),\quad &\mathbf{x}_2&=(x_{i-1}, y_{j-1}),\\
    \mathbf{x}_3&=(x_i, y_{j-1}),\quad &\mathbf{x}_4&=(x_{i+1}, y_{j-1}),\\
    \mathbf{x}_5&=(x_{i+1}, y_j),\quad &\mathbf{x}_6&=(x_{i+1}, y_{j+1}),\\
    \mathbf{x}_7&=(x_i, y_{j+1}),\quad &\mathbf{x}_8&=(x_{i-1}, y_{j+1}).
\end{aligned}
$$
We define $\mathbf{x}_9 = \mathbf{x}_1$. Each cell $I_r$ ($r=1,2,3,4$) is subtended at node $M$ by rays $\overrightarrow{M\mathbf{x}_{2r-1}}$ and $\overrightarrow{M\mathbf{x}_{2r+1}}$, with the corresponding interior angle denoted by $\alpha_r$.

This paper employs an angle-partitioning strategy based on relative polar angle scanning, which maps the two-dimensional cutting problem onto overlapping intervals of relative polar angles so as to guarantee computational accuracy.

The detailed procedure of this strategy is described as follows:

\begin{description}

  \item [Step 1]: Reference polar angle and half-plane definition

Given the unit normal vector of the shock $\mathbf{n} = (n_x, n_y)$, and the orthogonal unit tangential vector $\bm{\tau} = (-n_y, n_x)$, and taking node $M$ as the origin, the line passing through $M$ along the $\bm{\tau}$ direction divides the surrounding space into two half-planes: the side pointed to by $\mathbf{n}$ is  defined as the right zone (Right Zone, $+$), and the opposite side is the left zone (Left Zone, $-$). The reference polar angle of the tangential vector $\bm{\tau}$ in the global Cartesian coordinate system is given by
$$
\theta_\tau = \operatorname{atan2}(n_x, -n_y) \in [-\pi, \pi].
$$

\vspace{1mm}
  \item [Step 2]:  Relative polar angle mapping of nodes

The absolute polar angles of the rays from node $M$ to each outer vertex $\mathbf{x}_k = (x_k, y_k)$ ($k=1,\dots,8$) are computed as
$$
\theta_k = \operatorname{atan2}(y_k - y_j, x_k - x_i) \in [-\pi, \pi].
$$

To eliminate the influence of the global coordinate orientation, the absolute polar angle $\theta_k$ is mapped to a normalized angle $\phi_k \in [-\pi, \pi]$ relative to the tangent direction $\bm{\tau}$:
$$
\phi_k = \operatorname{atan2}\left(\sin(\theta_k - \theta_\tau), \cos(\theta_k - \theta_\tau)\right).
$$
In the mapped relative polar angle space, the spatial left-right partition
reduces naturally to the following:
\begin{itemize}
    \item Right half-plane ($+$): $\phi \in [-\pi, 0]$;
    \item Left half-plane ($-$): $\phi \in [0, \pi]$.
\end{itemize}

\vspace{1mm}
 \item [Step 3]: Monotonic extension of cell angular intervals

For cell $I_r$ ($r=1,2,3,4$), the bounding rays correspond to relative polar angles $\phi_{\text{start}} = \phi_{2r-1}$ and $\phi_{\text{end}} = \phi_{2r+1}$. To ensure that the angle increases monotonically when sweeping across the cell in the counterclockwise direction, an unwrapping correction is applied to the termination angle for cells that cross the branch cut (the $\pm\pi$ boundary):
$$
\phi_{\text{end}}' =
\begin{cases}
\phi_{\text{end}} + 2\pi, & \text{if } \phi_{\text{end}} < \phi_{\text{start}}, \\
\phi_{\text{end}}, & \text{otherwise}.
\end{cases}
$$
The extended continuous one-dimensional interval $[\phi_{\text{start}}, \phi_{\text{end}}']$ represents the angular span of cell $I_r$ at node $M$,  and satisfies the total interior angle $\alpha_r = \phi_{\text{end}}' - \phi_{\text{start}}$.

\vspace{1mm}
  \item [Step 4]: One-dimensional interval intersection and angle decomposition

The overlap length between two arbitrary closed intervals $[A, B]$ and $[C, D]$ are defined as
$$
\operatorname{Overlap}([A, B], [C, D]) = \max\left(0, \min(B, D) - \max(A, C)\right).
$$

Accounting for periodic extension, the intervals corresponding to the right and left half-planes on the unwrapped polar angle domain are represented by $[-\pi, 0] \cup [\pi, 2\pi]$ and $[0, \pi] \cup [2\pi, 3\pi]$, respectively. By computing the intersection length between the cell interval $[\phi_{\text{start}}, \phi_{\text{end}}']$ and these half-plane intervals, the partitioned angles $\alpha_r^+$ and $\alpha_r^-$ of cell $I_r$ in the right and left zones are evaluated directly as:
$$
\begin{aligned}
\alpha_r^+ &= \operatorname{Overlap}([\phi_{\text{start}}, \phi_{\text{end}}'], [-\pi, 0]) + \operatorname{Overlap}([\phi_{\text{start}}, \phi_{\text{end}}'], [\pi, 2\pi]), \\
\alpha_r^- &= \operatorname{Overlap}([\phi_{\text{start}}, \phi_{\text{end}}'], [0, \pi]) + \operatorname{Overlap}([\phi_{\text{start}}, \phi_{\text{end}}'], [2\pi, 3\pi]).
\end{aligned}
$$
This geometric decomposition strictly preserves the geometric compatibility conditions:
$$
\alpha_r^+ + \alpha_r^- = \alpha_r, \quad \sum_{r=1}^4 \left(\alpha_r^+ + \alpha_r^-\right) = 2\pi.
$$
A schematic of the 1D unwrapped relative polar angle domain partitioning and the interval intersections is illustrated in Fig.~\ref{fig:A.1-1D_angle_interval_intersection}.

\begin{figure}
    \centering
    \includegraphics[width=1\textwidth]{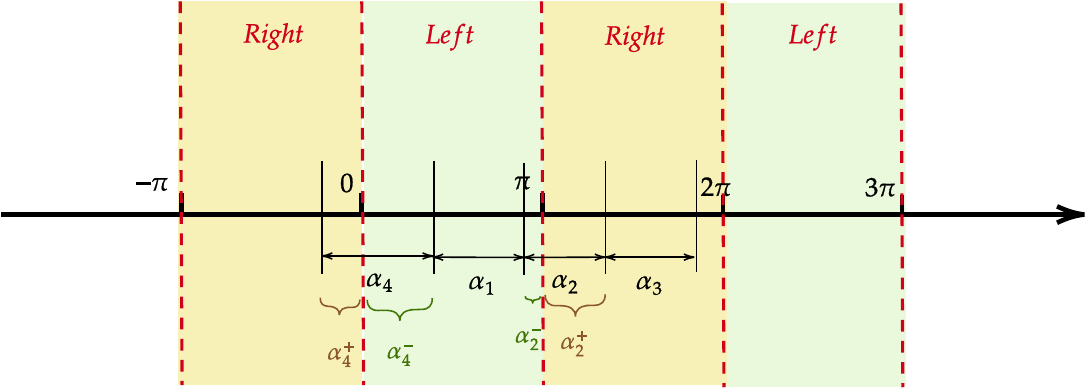}
    \caption{Schematic of 1D angle interval intersection and decomposition based on relative polar angle scanning. The unwrapped relative polar angle axis is periodically partitioned into the right half-plane intervals ($[-\pi, 0] \cup [\pi, 2\pi]$) and the left half-plane intervals ($[0, \pi] \cup [2\pi, 3\pi]$); the interior angle of a cell is adaptively decomposed into $\alpha_r^+$ and $\alpha_r^-$ via one-dimensional overlap interval calculation.}
    \label{fig:A.1-1D_angle_interval_intersection}
\end{figure}

\end{description}

\section*{Acknowledgements}
This work was supported by NSFC (Grant No. 12072043 and 12472286).

\section*{Declaration of Competing Interest}
The authors declare that they have no known competing financial interests or personal relationships
that could have appeared to influence the work reported in this paper.

\bibliographystyle{elsarticle-num}
\bibliography{cas-refs}

@article{VonNeumann1950,
  author  = {{Von Neumann}, J. and Richtmyer, R. D.},
  title   = {A method for the numerical calculation of hydrodynamic shocks},
  journal = {Journal of Applied Physics},
  volume  = {21},
  number  = {3},
  pages   = {232--237},
  year    = {1950}
}

@article{Wilkins1964,
  author  = {Wilkins, M. L.},
  title   = {Calculation of elastic-plastic flow},
  journal = {Methods in Computational Physics},
  volume  = {3},
  pages   = {211--263},
  year    = {1964}
}

@article{Caramana1998b,
  author  = {Caramana, E. J. and Shashkov, M. J.},
  title   = {Elimination of artificial grid distortion and hourglass-type motions by means of {Lagrangian} subzonal masses and pressures},
  journal = {Journal of Computational Physics},
  volume  = {142},
  number  = {2},
  pages   = {521--561},
  year    = {1998}
}

@article{Caramana1998a,
  author  = {Caramana, E. J. and Burton, D. E. and Shashkov, M. J. and Whalen, P. P.},
  title   = {The construction of compatible hydrodynamics algorithms utilizing conservation of total energy},
  journal = {Journal of Computational Physics},
  volume  = {146},
  number  = {1},
  pages   = {227--262},
  year    = {1998}
}

@article{Caramana1998c,
  author  = {Caramana, E. J. and Shashkov, M. J. and Whalen, P. P.},
  title   = {Formulations of artificial viscosity for multidimensional shock wave computations},
  journal = {Journal of Computational Physics},
  volume  = {144},
  number  = {1},
  pages   = {70--97},
  year    = {1998}
}

@article{Campbell2001,
  author  = {Campbell, J. C. and Shashkov, M. J.},
  title   = {A tensor artificial viscosity using a mimetic finite difference algorithm},
  journal = {Journal of Computational Physics},
  volume  = {172},
  number  = {2},
  pages   = {739--765},
  year    = {2001}
}

@book{Godunov1979,
  author    = {Godunov, S. K. and Zabrodine, A. and Ivanov, M. and Kraiko, A. and Prokopov, G.},
  title     = {R{\'e}solution num{\'e}rique des probl{\`e}mes multidimensionnels de la dynamique des gaz},
  publisher = {Mir},
  address   = {Moscow},
  year      = {1979}
}

@article{Dukowicz1989,
  author  = {Dukowicz, J. K. and Cline, M. C. and Addessio, F. S.},
  title   = {A general topology {Godunov} method},
  journal = {Journal of Computational Physics},
  volume  = {82},
  number  = {1},
  pages   = {29--63},
  year    = {1989}
}

@article{Benson1992,
  author  = {Benson, D. J.},
  title   = {Computational methods in {Lagrangian} and {Eulerian} hydrocodes},
  journal = {Computer Methods in Applied Mechanics and Engineering},
  volume  = {99},
  number  = {2--3},
  pages   = {235--394},
  year    = {1992}
}

@article{Dukowicz1992,
  author  = {Dukowicz, J. K. and Meltz, B. J. A.},
  title   = {Vorticity errors in multidimensional {Lagrangian} codes},
  journal = {Journal of Computational Physics},
  volume  = {99},
  number  = {1},
  pages   = {115--134},
  year    = {1992}
}

@article{Despres2005,
  author  = {Despr{\'e}s, B. and Mazeran, C.},
  title   = {Lagrangian gas dynamics in two dimensions and {Lagrangian} systems},
  journal = {Archive for Rational Mechanics and Analysis},
  volume  = {178},
  number  = {3},
  pages   = {327--372},
  year    = {1905}
}

@article{maire2007cell,
  author  = {Maire, P.-H. and Abgrall, R. and Breil, J. and Ovadia, J.},
  title   = {A cell-centered {Lagrangian} scheme for two-dimensional compressible flow problems},
  journal = {SIAM Journal on Scientific Computing},
  volume  = {29},
  number  = {4},
  pages   = {1781--1824},
  year    = {2007}
}

@article{maire2009high,
  author  = {Maire, P.-H.},
  title   = {A high-order cell-centered {Lagrangian} scheme for compressible fluid flows in two-dimensional geometry},
  journal = {Journal of Computational Physics},
  volume  = {228},
  number  = {7},
  pages   = {2391--2425},
  year    = {2009}
}

@article{cheng2007high,
  author  = {Cheng, J. and Shu, C.-W.},
  title   = {A high order {ENO} conservative {Lagrangian} scheme for the compressible {Euler} equations},
  journal = {Journal of Computational Physics},
  volume  = {227},
  number  = {2},
  pages   = {1567--1596},
  year    = {2007}
}

@article{cheng2014positivity,
  author  = {Cheng, J. and Shu, C.-W.},
  title   = {Positivity-preserving {Lagrangian} scheme for multi-material compressible flow},
  journal = {Journal of Computational Physics},
  volume  = {257},
  pages   = {143--168},
  year    = {2014}
}

@article{tarver1980phenomenological,
  author  = {Lee, E. L. and Tarver, C. M.},
  title   = {Phenomenological model of shock initiation in heterogeneous explosives},
  journal = {Physics of Fluids},
  volume  = {23},
  number  = {12},
  pages   = {2362--2372},
  year    = {1980}
}

@article{leveque1997wave,
  author  = {LeVeque, Randall J.},
  title   = {Wave propagation algorithms for multidimensional hyperbolic systems},
  journal = {Journal of Computational Physics},
  volume  = {131},
  number  = {2},
  pages   = {327--353},
  year    = {1997}
}

@article{balsara2010multidimensional,
  author  = {Balsara, Dinshaw S.},
  title   = {Multidimensional {HLLE} {Riemann} solver: Application to {Euler} and magnetohydrodynamic flows},
  journal = {Journal of Computational Physics},
  volume  = {229},
  number  = {6},
  pages   = {1970--1993},
  year    = {2010}
}

@article{balsara2012two,
  author  = {Balsara, Dinshaw S.},
  title   = {A two-dimensional {HLLC} {Riemann} solver for conservation laws: Application to {Euler} and magnetohydrodynamic flows},
  journal = {Journal of Computational Physics},
  volume  = {231},
  number  = {22},
  pages   = {7476--7503},
  year    = {2012}
}

@article{balsara2014multidimensional,
  author  = {Balsara, Dinshaw S. and Dumbser, Michael and Abgrall, R{\'e}mi},
  title   = {Multidimensional {HLLC} {Riemann} solver for unstructured meshes with applications to {Euler} and {MHD} flows},
  journal = {Computer Methods in Applied Mechanics and Engineering},
  volume  = {273},
  pages   = {210--245},
  year    = {2014}
}

@article{cheng2026second,
  author  = {Cheng, J.-B. and Jiang, S.},
  title   = {A second-order cell-centered {Lagrangian} scheme for two-dimensional detonation problems in condensed explosives},
  journal = {Computers \& Fluids},
  year    = {2026},
  note    = {In press}
}

@book{sedov1959similarity,
  author    = {Sedov, L. I.},
  title     = {Similarity and Dimensional Methods in Mechanics},
  publisher = {Academic Press},
  address   = {New York},
  year      = {1959}
}

@misc{Tarver2002,
  author    = {Tarver, C. M. and McGuire, E. M.},
  title     = {Reactive flow modeling of the interaction of {TATB} detonation waves with inert materials},
  howpublished = {The 12th International Detonation Symposium, San Diego, California, August 11--16},
  year      = {2002}
}

\end{document}